\RequirePackage{xr-hyper}
\documentclass[pdflatex,sn-mathphys-num]{sn-jnl}
\usepackage{graphicx}%
\usepackage{amsmath,amssymb,amsfonts}%

\usepackage{mathtools}%
\usepackage{mathrsfs}%
\usepackage[title]{appendix}%
\usepackage{xcolor}%
\usepackage{textcomp}%
\usepackage{booktabs}%
\usepackage{longtable}%
\usepackage{array}%
\usepackage{enumitem}%
\usepackage{tikz}%
\usepackage{pgfplots}%
\pgfplotsset{compat=1.17}%
\let\orcidlogo\relax
\usepackage{orcidlink}%
\usetikzlibrary{arrows.meta,calc,positioning}%
\usepackage[nameinlink,capitalise]{cleveref}%

\newcommand{\R}{\mathbb{R}}
\newcommand{\Z}{\mathbb{Z}}
\newcommand{\tr}{\operatorname{tr}}
\newcommand{\one}{\mathbf{1}}
\newcommand{\FP}{\mathrm{FP}}
\newcommand{\eps}{\varepsilon}

\newcommand{\abs}[1]{\lvert #1\rvert}

\newcommand{\hp}{\hat p}

\makeatletter
\patchcmd{\@maketitle}{Corresponding author(s). E-mail(s): \corrauthemail}{Corresponding author: Elshad Allahyarov, e-mail: \href{mailto:elshad.allakhyarov@case.edu}{elshad.allakhyarov@case.edu}}{}{\PackageWarning{patch}{corresponding-author patch failed}}
\makeatother
\newcommand{\modb}[1]{#1}

\newcommand{\ylw}[1]{}
\definecolor{issred}{RGB}{215,0,0}\definecolor{fixgreen}{RGB}{0,128,40}
\newcounter{rflagc}

\definecolor{gdelcolor}{RGB}{0,140,60}

\newcommand{\xferout}[1]{}
\definecolor{auditred}{RGB}{215,0,0}
\definecolor{auditgreen}{RGB}{0,128,40}
\definecolor{auditblue}{RGB}{0,70,180}
\definecolor{audityellow}{RGB}{180,130,0}

\definecolor{sigreen}{RGB}{0,140,60}
\newcommand{\SIkeep}[1]{#1}
\newcommand{\SIon}{\begingroup\color{sigreen}\let\modb\SIkeep}

\newcommand{\SIfloat}{\color{sigreen}\let\modb\SIkeep}
\makeatletter
\newcommand{\xralias}[2]{\expandafter\let\csname r@#1\expandafter\endcsname\csname r@#2\endcsname\expandafter\let\csname r@#1@cref\expandafter\endcsname\csname r@#2@cref\endcsname}
\makeatother

\newcommand{\uiss}[2]{}
\newcommand{\ufix}[1]{}
\newcommand{\udel}[1]{}

\newcommand{\rissue}[2]{}
\newcommand{\gfix}[1]{}

\AtBeginDocument{}
\AtBeginDocument{\let\origeqref\eqref\renewcommand{\eqref}[1]{Eq.~\origeqref{#1}}}
\begin{document}

\title[\texorpdfstring{Birefringent gravitons in Lorentzian Regge calculus on the Kuhn lattice}{Birefringent gravitons in Lorentzian Regge calculus on the Kuhn lattice}]{\texorpdfstring{Birefringent gravitons in Lorentzian Regge calculus on the Kuhn lattice}{Birefringent gravitons in Lorentzian Regge calculus on the Kuhn lattice}}

\author[1]{\fnm{Jonathan} \sur{Washburn}\,\orcidlinkc{0009-0001-8868-7497}}

\author*[1,2,3,4]{\fnm{Elshad} \sur{Allahyarov}\,\orcidlinkc{0000-0001-7212-4713}}\email{elshad.allakhyarov@case.edu}

\affil[1]{\orgname{Recognition Physics Institute}, \orgaddress{\city{Austin}, \state{Texas} \postcode{78701}, \country{USA}}}

\affil[2]{\orgdiv{Department of Physics}, \orgname{Case Western Reserve University}, \orgaddress{\city{Cleveland}, \state{Ohio}, \country{USA}}}

\affil[3]{\orgdiv{Institut f\"ur Theoretische Physik II: Weiche Materie}, \orgname{Heinrich-Heine-Universit\"at D\"usseldorf}, \orgaddress{\street{Universit\"atsstra{\ss}e~1}, \postcode{40225} \city{D\"usseldorf}, \country{Germany}}}

\affil[4]{\orgdiv{Theoretical Department}, \orgname{Joint Institute for High Temperatures, Russian Academy of Sciences (IVTAN)}, \orgaddress{\street{13/19 Izhorskaya Street}, \city{Moscow} \postcode{125412}, \country{Russia}}}

\abstract{We derive the gravitational-wave dispersion of Lorentzian Regge calculus on the Kuhn triangulation of the hypercubic lattice. We consider the flat backgrounds $g_\kappa$ with $\kappa>\tfrac12$, on which every triangle is timelike. At long wavelength the graviton travels on the light cone of $g_\kappa$. We obtain the first correction, of relative order $(k\lambda)^2$, in closed form for every direction, both polarizations and every $\kappa$. Here $\lambda$ is the lattice spacing. The speed depends on the direction and contains a term odd in it. It differs between the two linear polarizations, while circular birefringence is absent at this order. On the face axes one polarization lies outside the cone and the other inside it. The length coefficients diverge as $\kappa\to\tfrac12$. The area Regge action has a closed form with the same tetrahedral structure. It stays finite as $\kappa\to\tfrac12$, and at $\kappa=1$ its birefringence is $35$ times smaller. In every direction the length graviton is slower than the area graviton, which is slower than a massless finite-element scalar. The corrections are dimension-six operators of the Standard-Model Extension. Gravitational-wave data exclude only spacings above about $0.1$\,mm. The coupled Regge--scalar action reproduces the continuum stress-tensor coupling. Under stated classical assumptions, gravitational Cherenkov radiation and cosmic-ray propagation limit the spacing to about the Planck length. At $\kappa=1$ propagation gives $\lambda<0.65\,\ell_{\mathrm P}$. Dimension-four radiative corrections, if present, would dominate these estimates. The discrete Ward identity remains open, and therefore the limits apply to the continuum-vertex model. The closed forms are exact benchmarks for numerical simplicial quantum gravity.}

\maketitle

\section{Introduction}\label{sec:intro}

Gravitational waves are now observed directly. The observations test whether they travel at the speed of light at every frequency, in every direction and in both polarizations \cite{Abbott2016,TestsGRGWTC3,Yunes2025}. General relativity predicts that they do. Consider a spacetime that is built as a regular lattice from elements of a finite size. Such a spacetime departs from this property by a correction. The correction grows as a power of the ratio of the lattice spacing to the wavelength. Which power appears is fixed by the symmetries of the lattice. We state this with the first question below. However, the size of the correction and its dependence on frequency, direction and polarization depend on the model of spacetime. They have to be computed in that model. In this paper we carry out that computation for Regge calculus. Regge calculus is the formulation of general relativity in which spacetime is built from flat blocks \cite{Regge1961}. We consider a regular lattice of blocks in a spacetime with one time direction. Regge calculus is the classical theory on which the simplicial approaches to quantum gravity are based. The waves computed here are those of one regular triangulation of that theory. This calculation does not show that approaches which sum over irregular geometries reproduce these waves. We then ask whether observations limit the spacing of such a lattice. In this section we introduce the notions used below and state the two questions of the paper.

\subsection[Regge calculus]{Regge calculus} General relativity describes gravity as the curvature of spacetime \cite{Einstein1915,Einstein1916AdP,MTW1973,Wald1984}. Its equations are Einstein's equations. They relate this curvature to the energy and momentum of matter and thereby determine the metric. The metric is the field from which all lengths and times are computed. Regge calculus approximates the curved spacetime by a piecewise flat one. The piecewise flat spacetime consists of flat building blocks glued together along their boundaries \cite{Regge1961}. The blocks are four-dimensional simplices. A simplex is the counterpart in four dimensions of the triangle in two dimensions and of the tetrahedron in three. A block has five corners. Every two corners are joined by an edge, every three span a triangle, and every four span a tetrahedron. Therefore, a block has ten edges, ten triangles and five tetrahedra \cite{Coxeter1973}. The five tetrahedra form the boundary of the block. Each triangle of the block belongs to exactly two of them. The metric inside each block is flat. Hence the geometry of a block is determined completely by the lengths of its ten edges. These lengths are the only variables of the theory. They determine the metric of the piecewise flat spacetime. Two adjacent blocks share a tetrahedron. Any two blocks that share a tetrahedron form together a region of flat spacetime. Therefore, there is no curvature inside the blocks or on the shared tetrahedra. The curvature is concentrated on the triangles. A triangle is shared by three or more blocks. These blocks are arranged in a closed cycle around it. Each of these blocks has an angle at the shared triangle, called the dihedral angle. It is the angle between the two tetrahedra of the block that contain the triangle. The sum of the dihedral angles of the blocks around a triangle need not equal $2\pi$. The deficit angle of the triangle is $2\pi$ minus this sum. It is the angle by which a vector is rotated when it is carried once around the triangle. This angle is the curvature concentrated on that triangle \cite{Regge1961,WilliamsTuckey1992}. When all deficit angles vanish, the spacetime that consists of the blocks is flat.

\subsection[Regge's action]{Regge's action} In physics the equations of a theory are commonly obtained from an action. The action is a number assigned to every configuration of the variables of the theory. The equations state that the action is stationary. This means that its change vanishes to first order in any variation of the variables \cite{LandauLifshitz1975}. In general relativity the variables are the components of the metric. The action is the Einstein--Hilbert action \cite{Hilbert1915,Einstein1916}. It is the integral over spacetime of the scalar curvature $R$, divided by $16\pi G$. Here $G$ is Newton's constant. The scalar curvature is a number at each point of spacetime. It is computed from the metric and measures the curvature at that point. In the absence of matter, Einstein's equations state that the Einstein--Hilbert action is stationary \cite{Hilbert1915,LandauLifshitz1975}. In Regge calculus the variables are the edge lengths, and the action is Regge's action. Regge's action is the sum over all triangles of the area of the triangle times its deficit angle \cite{Regge1961,Christiansen2024}. The two actions are related as follows. We consider a region that contains one triangle and no part of any other. The integral of the scalar curvature over this region equals twice the area of the triangle times its deficit angle \cite{Regge1961}. Therefore, Regge's action is half the integral of the scalar curvature over the spacetime built from the blocks. This half integral is $8\pi G$ times the Einstein--Hilbert action of that spacetime \cite{FriedbergLee1984,CheegerMullerSchrader1984}. The equations of Regge calculus state that Regge's action is stationary with respect to the edge lengths. The edge lengths that satisfy these equations are the solutions.

\subsection[Lorentzian and Euclidean geometry]{Lorentzian and Euclidean geometry} Physical spacetime is four-dimensional, with three directions of space and one of time. Two events that are separated by the distances $\Delta x$, $\Delta y$ and $\Delta z$ in space and by the time $\Delta t$ have the interval
\begin{equation}\label{eq:interval}
\Delta s^2=\Delta x^2+\Delta y^2+\Delta z^2-c^2\Delta t^2,
\end{equation}
where $c$ is the speed of light. The interval is the counterpart, for two events, of the squared distance between two points of space. It has the same value for all observers in uniform motion \cite{Minkowski1909,LandauLifshitz1975}. Spacetime is called Lorentzian because the time term in the interval has the sign opposite to that of the space terms. The events whose interval from a given event vanishes form the light cone of that event. In a Lorentzian spacetime Einstein's equations in empty space have solutions that are waves. A wave whose speed equals $c$ is said to travel on the light cone. A faster wave is said to travel outside the cone, or to be faster than the cone. A slower wave is said to travel inside the cone. A direction in spacetime is called timelike if the interval along it is negative. An object slower than light can travel along such a direction \cite{MTW1973}. A triangle is called timelike if its plane contains such a direction. The squared length of an edge of a block is the interval between its two ends. It can be positive, zero or negative. Regge's action for blocks whose squared edge lengths are intervals of a Lorentzian spacetime is called the Lorentzian Regge action. It is a real number when every triangle is timelike \cite{Sorkin1975}. Much of the published work on Regge calculus uses a Euclidean geometry instead \cite{RocekWilliams1981,WilliamsTuckey1992,Hamber2009}. A Euclidean geometry is also four-dimensional. However, the time term of the interval has the plus sign, and time becomes a fourth direction of space. In a Euclidean geometry the interval vanishes only between coincident events. Therefore, a Euclidean lattice has no light cones. The propagation of gravitational waves has to be studied with the Lorentzian Regge action. The values recorded below at $\kappa=0$ are the analytic continuation of the coefficients through $\sqrt{4\kappa-1}=i\sqrt{1-4\kappa}$. They do not give the frequencies of a wave on a Euclidean lattice.

\subsection[Regge's action in quantum gravity]{Regge's action in quantum gravity} Regge's action is of interest beyond classical gravity, because it is the common basis of the simplicial approaches to quantum gravity. These approaches attempt to build a quantum theory of gravity from such blocks. In a quantum theory every configuration of the variables contributes to a sum over configurations. Its contribution carries a complex factor determined by the action of the configuration \cite{Feynman1948}. The approaches differ in the configurations over which they sum. Causal dynamical triangulations sum over the ways of gluing blocks of fixed edge lengths \cite{Loll2020,Ambjorn2024}. Effective spin foams sum over the areas of the triangles, weighted by the area Regge action. This action has the form of Regge's action with the areas as variables \cite{AsanteDittrichHaggard2020,AsanteDittrichHaggard2021,AsanteDittrichPaduaArguelles2021}. Lattice Regge calculus sums over the edge lengths \cite{Hamber2009}. In Lorentzian effective spin foams the limit in which quantum effects vanish is governed by the Lorentzian Regge action. The same holds in simplicial quantum cosmology. It applies this method to models of the universe with finitely many edge lengths as variables \cite{AsanteDittrichPaduaArguelles2021,DittrichGielenSchander2022,JercherSteinhaus2024}. In this paper we compute the waves of that classical action on one regular triangulation. We do not show that a path sum over irregular geometries reproduces them.

\subsection[Gravitational waves in Regge calculus]{Gravitational waves in Regge calculus} In general relativity a gravitational wave is described as follows. The metric of flat spacetime is the Minkowski metric $\eta$ \cite{Minkowski1909}. In the coordinates $(x,y,z,ct)$ it is the diagonal matrix with the entries $1,1,1,-1$. It gives the interval $\Delta s^2$ stated above. We write the metric $g$ as the sum $g=\eta+h$ of the Minkowski metric and a field $h$. The components of this field are much smaller than one. The field $h$ is called the metric perturbation. Einstein's equations are equations for the metric $g$. We insert $g=\eta+h$ into them and keep only the terms of first power in $h$. Einstein's equations then become linear equations for $h$. This means that the sum of two solutions is again a solution \cite{MTW1973,Wald1984}. In empty space the solutions of these linear equations are waves of $h$. These waves are the gravitational waves \cite{Einstein1916GW,Einstein1918}. They have two polarizations. The polarizations are two linearly independent forms of $h$ in the plane perpendicular to the direction of propagation. The waves travel at the speed of light, whatever their wavelength and direction \cite{Einstein1918,MTW1973}. Regge calculus is treated in the same way, with the edge lengths in the place of the metric. We write the squared length of each edge as the sum of two terms. The first is its value when the blocks form a flat spacetime, and the second is a small change $u$. The changes $u$ of all edges together are the variables that correspond to the metric perturbation $h$. They may be produced by matter or given as an initial condition. We do not consider their origin and study only how they propagate. The equations of Regge calculus are equations for the edge lengths. When only the terms of first power in $u$ are kept, they become linear equations for $u$. These linear equations follow from the part of Regge's action that is of second power in $u$. We call this part the quadratic action \cite{RocekWilliams1981,BarrettWilliams1988}. Their solutions are the gravitational waves of Regge calculus.

\subsection[Lattices and the dispersion relation]{Lattices and the dispersion relation} We take the flat arrangement of the blocks to be a lattice. This means that the arrangement is unchanged by a set of translations. The lattice spacing $\lambda$ is the unit of length of the lattice. All edge lengths are fixed multiples of it. There are two reasons for this choice. First, because of the translations the solutions of the linear equations are plane waves \cite{Bloch1929,Brillouin1946}. The crests of a plane wave are parallel planes, and each plane wave has one wavelength and one direction of propagation. For each plane wave the linear equations give a frequency. The relation between the frequency and the wavelength, direction and polarization of the wave is the dispersion relation. It determines the speed of the wave \cite{Brillouin1946}. On an irregular arrangement of blocks plane waves are not solutions. A dispersion relation then cannot be defined in this way. Second, the linearized Regge action and the area Regge action have been analysed on regular lattices \cite{RocekWilliams1981,Dittrich2024}. Our results can therefore be compared with these analyses. In a quantum theory the energy of a wave of frequency $\omega$ is an integer multiple of the quantum $\hbar\omega$. The quanta of gravitational waves are called gravitons \cite{FierzPauli1939,FeynmanGravitation1995}. We treat the classical action only. Following the usage of \cite{Dittrich2024}, we call the plane-wave solutions that become the gravitational waves of general relativity at long wavelength the graviton.

\subsection[Leading order and lattice corrections]{Leading order and lattice corrections} On a lattice of spacing $\lambda$ the result of general relativity can hold only for wavelengths much longer than $\lambda$. A wave whose wavelength is comparable with $\lambda$ obeys equations that depend on the arrangement of the individual blocks. The wave number $k$ of a wave is $2\pi$ divided by its wavelength. The difference between the speed of the wave and the speed of light is expected to grow as a power of $k\lambda$ \cite{Symanzik1983,GattringerLang2010}. We call the limit $k\lambda\to0$ the leading order, and the differences from it the lattice corrections. For the gravitons of Regge's action, published results exist at leading order and on Euclidean lattices. The hypercubic lattice consists of four-dimensional cubes. Each cube is cut into simplices. On this lattice, at wavelengths much longer than the spacing, the linear equations for the changes $u$ of the squared edge lengths become those of general relativity for the metric perturbation $h$ \cite{RocekWilliams1981}. The area Regge action gives the same equations at leading order. Beyond leading order it gives a different dispersion relation \cite{Dittrich2024,DittrichKogios2023,BorissovaDittrich2023}.

\subsection[Tests by observation]{Tests by observation} Observations test the speed of gravitational waves in two ways \cite{Abbott2016,TestsGRGWTC3,Yunes2025}. The first compares gravitational waves with light. The gravitational waves GW170817 came from a merger of two neutron stars, and the gamma rays GRB~170817A came from the same event. They arrived within two seconds of each other after travelling for about $130$ million years \cite{GW170817GRB}. Therefore, the speeds of gravity and light agree to within about the ratio of these two times. This holds up to the unknown delay between the two emissions. The second uses the gravitational waves alone. The catalogues of detected signals limit a dependence of the speed on the frequency or on the polarization \cite{Mirshekari2012,TestsGRGWTC3,Ray2024,Zhu2024,Mahapatra2025,Baka2026}. A dependence of the speed on the polarization is called birefringence, as for light in a crystal \cite{BornWolf1999}.

\subsection[Lorentz invariance and its violation]{Lorentz invariance and its violation} Lorentz invariance is the principle of relativity. It states that the laws of physics do not depend on the direction or on the uniform motion of the observer \cite{Mattingly2005}. For a massless wave, a speed that depends on the frequency, the polarization or the direction would violate it. For the waves of a field with a mass, however, the speed depends on the frequency without any such violation \cite{Will1998}. A regular lattice violates Lorentz invariance at wavelengths comparable to its spacing \cite{GattringerLang2010}. It singles out the directions of its edges and diagonals. It also singles out the observer at rest relative to it. Such violations are catalogued by the gravitational Standard-Model Extension. It is a classification of all terms in the action of gravity that violate Lorentz invariance \cite{KosteleckyMewes2016}. Each violation is described by a term added to the action of general relativity for small perturbations of the metric. Such a term is called a Lorentz-violating operator, and observations constrain its coefficients \cite{Kostelecky2004,KosteleckyRussell2011}. The operators are classified by their dependence on the direction of propagation and by their mass dimension $d$. The mass dimension is the power of energy that gives the unit of the operator when $\hbar=c=1$. An operator of dimension $d$ changes the speed of a wave by a relative amount proportional to the power $d-4$ of its frequency \cite{KosteleckyMewes2016}. The change is the same at all frequencies for $d=4$ and grows as the square of the frequency for $d=6$. The first lattice corrections derived below are proportional to $(k\lambda)^2$. We call this the relative order $(k\lambda)^2$. Therefore, these corrections correspond to operators of dimension six. SI \cref{SI-si:related} summarizes other discrete descriptions of spacetime for which a modified dispersion has been proposed. It also summarizes further related work.

\subsection[Open questions]{Open questions} We address two questions here. First, what is the first correction to the speed of a gravitational wave on a regular Lorentzian lattice of simplices, at relative order $(k\lambda)^2$, while the wavelength is long compared with the spacing? Two features of the answer are fixed by symmetry. The wave covector combines the frequency and the wave vector of a plane wave. We consider a regular lattice that is symmetric under the reversal $x\mapsto-x$ of all coordinates. On such a lattice the action is even in the wave covector (\cref{sec:setting}). The first correction is therefore of relative order $(k\lambda)^2$ \cite{GattringerLang2010}. The circular birefringence is the difference of speed between the two senses of circular polarization. It vanishes when that reversal is a symmetry and the action is real (\cref{sec:properties}). Two further features are allowed by those symmetries. The absence of spatial inversion allows a term odd in the direction of propagation. A symmetry that leaves the two polarizations independent allows a linear birefringence. This is a difference of speed between the two linear polarizations. The coefficients of the corrections and their dependence on direction and polarization do not follow from symmetry. To our knowledge, explicit closed-form expressions for them have not been obtained on any Lorentzian lattice of simplices. At wavelengths comparable to the spacing, the frequencies at finite wave number are known only numerically. They are known along the face and threefold axes at $\kappa=1$ and $\kappa=2$. Those axes and the parameter $\kappa$ are defined in \cref{sec:setting}. These cases are recorded in \cref{sec:limits}.

Second, can such a lattice be tested by observation? The lattice corrections to the propagation of gravitational waves are of the order of the squared ratio of the spacing to the wavelength. The Planck length is the length at which quantum effects of gravity are expected to become important. For a spacing of the order of the Planck length, the corrections cannot be measured by any existing gravitational-wave detector \cite{KosteleckyRussell2011,Hossenfelder2013}. A comparison with light assumes that photons travel on the cone of the background. A second test places matter on the lattice. A third question is treated in a companion paper submitted to Eur.\ Phys.\ J.\ C \cite{PaperII}. It asks which functions of the area may weight the deficit angle and still keep a flat lattice as a solution. The dispersion relation of this paper does not use that result.

\subsection[This work]{This work} We answer the two questions on one lattice. It is the Kuhn triangulation of the hypercubic lattice with the flat backgrounds $g_\kappa$, $\kappa>\tfrac12$, defined in \cref{sec:setting}. The closed forms cover every such background. The rest of the paper is organized as follows. \Cref{sec:setting} defines the lattice, the hinge action and the Bloch Hessian. It also shows that the field equations admit the whole family. \Cref{sec:dispersion} derives the first dispersive correction of the length Regge graviton and proves its closed form. \Cref{sec:area} derives the exact dispersion of the area Regge action for every direction and every $\kappa>\tfrac12$. It explains from the symmetry of the Weyl tensor why both actions have the same tetrahedral form. It also compares the two actions. \Cref{sec:cherenkov} proves that, in every direction, the length graviton is slower than the area graviton and the area graviton is slower than the finite-element scalar. It derives the coupling of the scalar to the graviton from the coupled Regge--scalar action. It then derives the resulting Cherenkov rate in the continuum-vertex model. The discrete Ward identity remains open. Therefore, this rate is not proved to be a lower bound for every gauge representative. The section then gives conditional estimates for ultra-high-energy cosmic rays under the assumptions of \cref{tab:status}. \Cref{sec:discussion} discusses the reach of gravitational-wave observations. The comparison with light is made in \cref{sec:obsstatus}. The section then gives the signature of the dispersion relation. It separates the features fixed by symmetry from those special to this lattice, discusses the relevance for simplicial quantum gravity, and lists what remains open. \Cref{sec:conclusions} summarizes the answers. Sections, equations, figures and tables numbered with the prefix S are in the supplementary information (SI). The notation is listed in SI \cref{SI-app:nomenclature}.

\section{Lattice, hinge actions and Bloch Hessian}\label{sec:setting}

In this section we set up the Regge calculus of \cref{sec:intro} on a regular lattice. The action sums over all triangles a weight times the deficit angle. We define the quantities from which the speed of gravitational waves is computed in \cref{sec:dispersion}. 

\subsection[Lattice and backgrounds]{Lattice and backgrounds} The vertices of the lattice are the points at which its edges meet. They are the points $x=(x_0,x_1,x_2,x_3)$ of $\Z^4$. Each vertex is therefore a quadruple of integers. A unit cell is the four-dimensional cube with one corner at $x$. Its four edges from that corner are the coordinate steps $e_0,\dots,e_3$. These steps are the unit vectors along the axes. Each unit cell is cut into the $24$ simplices of the Kuhn (Freudenthal) triangulation \cite{Freudenthal1942,Kuhn1960}. We consider a path from $x$ to $x+\one$ that steps once along each axis, in one of the $4!=24$ orders. The vertices of a simplex are the five corners that such a path visits (\cref{fig:kuhn}). Every edge of the lattice joins $x$ to $x+d$ with a step $d\in\{0,1\}^4\setminus\{0\}$ of $n_d=\sum_ad_a$ unit steps. The fifteen steps join a vertex to the other corners of its unit cell. They are four single steps $e_a$, six double steps such as $e_0+e_1$, four triple steps such as $e_0+e_1+e_2$, and the main diagonal $\one=e_0+e_1+e_2+e_3$. We assign to every edge the squared length $d^{\top}gd$ for a constant symmetric matrix $g$. This assignment makes all deficit angles vanish. The whole lattice is then a flat spacetime with metric $g$ \cite{RocekWilliams1981}.

The same objects admit a second naming, recorded in SI \cref{SI-si:ledger}. A vertex is called a record, a coordinate axis a counter, a forward step $e_a$ a posting, a backward step $-e_a$ a credit, and the main diagonal $\one$ a tick. Under that naming the sum over triangles of area times deficit angle is still Regge's action. The two namings describe the same lattice and the same action. The dispersion relations and the estimates of this paper do not use the second naming.

The backgrounds of this paper are the following flat configurations. The flat configuration of parameter $\kappa$ assigns the squared lengths
\begin{equation}\label{eq:flat}
\ell^\kappa(d)=d^{\top}g_\kappa d=n_d(1-\kappa n_d),\qquad g_\kappa=I-\kappa\one\one^{\top},\qquad \one=(1,1,1,1).
\end{equation}
For $\kappa>\tfrac14$ the metric $g_\kappa$ is Lorentzian. It has one negative and three positive eigenvalues. Its time direction is $\one$. The three-dimensional space of vectors orthogonal to $\one$ is denoted by $\one^\perp$. The metric is the identity on this space. Timelike, null and spacelike vectors have negative, vanishing and positive squared length. For $\kappa>\tfrac12$, every step with $n_d\ge2$ is timelike by \eqref{eq:flat}. Every flat triangle is then timelike as well.

For $\tfrac14<\kappa\le\tfrac12$ the class A triangles, defined below, are null or spacelike. Their dihedral angles then become complex. In this case the Lorentzian Regge action requires a treatment of such angles \cite{Sorkin1975,AsanteDittrichPaduaArguelles2021,JercherSteinhaus2024}. We restrict to $\kappa>\tfrac12$, where all angles are real. The coefficients of the expansion of \cref{sec:dispersion} also diverge as $\kappa\to\tfrac12$ (\cref{sec:properties}).

The backgrounds are inequivalent. No rescaling or symmetry of the lattice relates two values of $\kappa>\tfrac12$ (see SI \cref{SI-si:ineq}). Therefore, the parameter $\kappa$ is a physical modulus of the flat lattice. It fixes the ratios of the squared edge lengths. It is not a choice of coordinates. The equations do not determine it, because the flat lattice is a solution for every $\kappa$. Up to the overall scale these flat configurations form a nine-parameter family. The backgrounds $g_\kappa$ are its one-parameter subfamily that is invariant under the permutations of the axes. A constant metric that is not a multiple of some $g_\kappa$ is not invariant under these permutations. SI \cref{SI-sec:strained} gives the changes of the coefficients of the graviton on such a metric.

Plane waves on the lattice are described as follows. A covector $k$ is a set of four numbers $k_a$ that is contracted with a lattice vector as $k\cdot x=\sum_ak_ax_a$. The wave covector $k$ of a plane wave $e^{ik\cdot x}$ consists of two parts. The part along $\one$ gives the frequency $\omega$. The part $q$ orthogonal to $\one$ is the spatial wave covector. It is written as
\begin{equation}\label{eq:restframe}
k=\tfrac12\sqrt{4\kappa-1}\;\omega\,\one+q,\qquad q\cdot\one=0,\qquad k^{\top}g_\kappa^{-1}k=\abs q^2-\omega^2,
\end{equation}
where $\omega$ is the frequency measured by an observer whose worldline is parallel to $\one$, and $q$ is the spatial wave covector. We call the frame of this observer the rest frame of the lattice. For $\kappa>\tfrac12$ every tetrahedron of the triangulation contains a timelike edge. We checked the five tetrahedra of each of the $24$ simplices at $\kappa=\tfrac34$, $1$ and $2$ (\texttt{t13\_fd\_action.py}). None of them has six edges that are all spacelike or null. Therefore, the lattice supplies no spacelike slice. The vector $\one$ is the timelike eigenvector of $g_\kappa$. The frequency $\omega$ in \eqref{eq:restframe} is measured by an observer whose worldline is parallel to $\one$. Evolution along $\one$ means reading the symbol as an equation for that frequency. It is not a Cauchy evolution from one spacelike lattice hypersurface to the next. We take $\omega$ and $q$ in inverse length. Then $\omega\lambda$ and $\abs q\lambda$ are dimensionless. The Bloch Hessian depends on the dimensionless covector $k\lambda$. In formulas evaluated in lattice units, $\lambda=1$, we write it as $k$. \subsection[Frame and symmetry]{Frame and symmetry} 
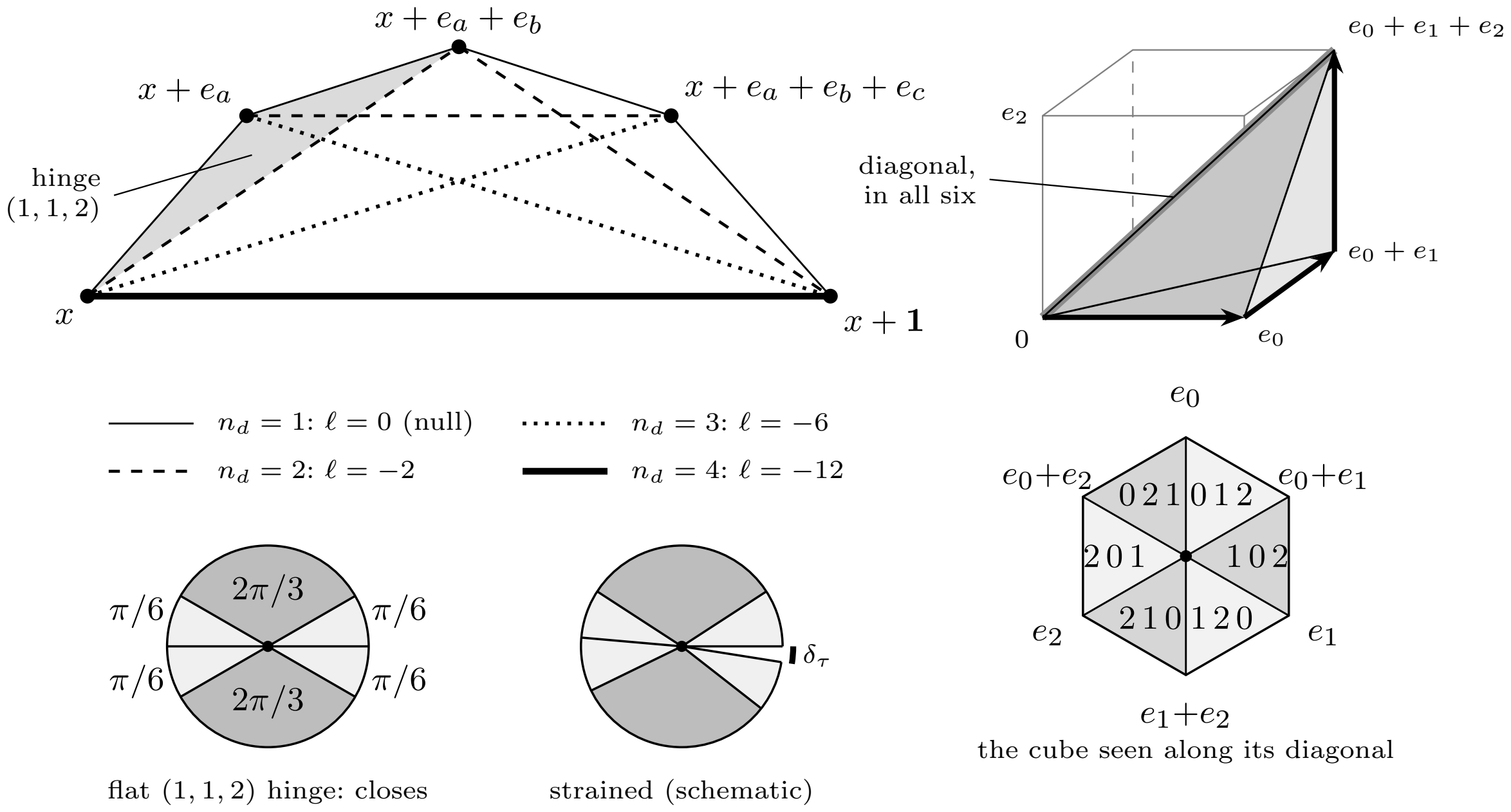
\begin{figure*}[t]
\centering
\resizebox{\textwidth}{!}{%
\begin{tikzpicture}[scale=1.0,
 v/.style={circle, fill=black, inner sep=1.4pt},
 e1/.style={black, line width=0.5pt},
 e2/.style={black, line width=0.8pt, dashed},
 e3/.style={black, line width=1.0pt, dotted},
 e4/.style={black, line width=1.8pt}]
\coordinate (v0) at (0,0);
\coordinate (v1) at (1.5,1.7);
\coordinate (v2) at (3.5,2.35);
\coordinate (v3) at (5.5,1.7);
\coordinate (v4) at (7.0,0);
\fill[black!14] (v0) -- (v1) -- (v2) -- cycle;
\draw[e1] (v0) -- (v1); \draw[e1] (v1) -- (v2); \draw[e1] (v2) -- (v3); \draw[e1] (v3) -- (v4);
\draw[e2] (v0) -- (v2); \draw[e2] (v1) -- (v3); \draw[e2] (v2) -- (v4);
\draw[e3] (v0) -- (v3); \draw[e3] (v1) -- (v4);
\draw[e4] (v0) -- (v4);
\foreach \i in {0,...,4} { \node[v] at (v\i) {}; }
\node[below left, font=\small] at (v0) {$x$};
\node[above left, font=\small] at (v1) {$x+e_{a}$};
\node[above, font=\small] at (v2) {$x+e_{a}+e_{b}$};
\node[above right, font=\small] at (v3) {$x+e_{a}+e_{b}+e_{c}$};
\node[below right, font=\small] at (v4) {$x+\one$};
\node[font=\footnotesize, anchor=east, align=right] (hl) at (0.25,0.95) {hinge\\ $(1,1,2)$};
\draw[line width=0.4pt] (hl.east) -- (1.55,1.33);
\begin{scope}[shift={(0.2,-1.2)}]
\draw[e1] (0,0) -- (0.8,0); \node[right, font=\footnotesize] at (0.9,0) {$n_d=1$: $\ell=0$ (null)};
\draw[e2] (0,-0.45) -- (0.8,-0.45); \node[right, font=\footnotesize] at (0.9,-0.45) {$n_d=2$: $\ell=-2$};
\draw[e3] (3.9,0) -- (4.7,0); \node[right, font=\footnotesize] at (4.8,0) {$n_d=3$: $\ell=-6$};
\draw[e4] (3.9,-0.45) -- (4.7,-0.45); \node[right, font=\footnotesize] at (4.8,-0.45) {$n_d=4$: $\ell=-12$};
\end{scope}
\begin{scope}[shift={(9.0,-0.2)}, x={(1.9cm,0cm)}, y={(0.85cm,0.62cm)}, z={(0cm,1.9cm)}]
\coordinate (c000) at (0,0,0); \coordinate (c100) at (1,0,0); \coordinate (c010) at (0,1,0); \coordinate (c001) at (0,0,1);
\coordinate (c110) at (1,1,0); \coordinate (c101) at (1,0,1); \coordinate (c011) at (0,1,1); \coordinate (c111) at (1,1,1);
\draw[gray, dashed, line width=0.4pt] (c000) -- (c010) -- (c110); \draw[gray, dashed, line width=0.4pt] (c010) -- (c011);
\draw[gray, line width=0.4pt] (c000) -- (c100) -- (c110) -- (c111) -- (c011) -- (c001) -- cycle;
\draw[gray, line width=0.4pt] (c100) -- (c101) -- (c111); \draw[gray, line width=0.4pt] (c001) -- (c101);
\fill[black!22] (c000) -- (c100) -- (c111) -- cycle;
\fill[black!10] (c100) -- (c110) -- (c111) -- cycle;
\draw[black!45, line width=2.4pt] (c000) -- (c111);
\draw[black, line width=0.5pt] (c000) -- (c110); \draw[black, line width=0.5pt] (c000) -- (c111); \draw[black, line width=0.5pt] (c100) -- (c111);
\draw[black, line width=1.4pt, -{Stealth[length=2.2mm]}] (c000) -- (c100);
\draw[black, line width=1.4pt, -{Stealth[length=2.2mm]}] (c100) -- (c110);
\draw[black, line width=1.4pt, -{Stealth[length=2.2mm]}] (c110) -- (c111);
\node[below left, font=\footnotesize] at (c000) {$0$};
\node[below right, font=\footnotesize] at (c100) {$e_0$};
\node[right, font=\footnotesize] at (c110) {$e_0+e_1$};
\node[above right, font=\footnotesize] at (c111) {$e_0+e_1+e_2$};

\node[left, font=\footnotesize] at (c001) {$e_2$};
\node[font=\footnotesize, anchor=east, align=right] (dl) at ([xshift=-5mm,yshift=13mm]c000) {diagonal,\\ in all six};
\draw[line width=0.4pt] (dl.east) -- ($(c000)!0.45!(c111)$);
\end{scope}
\begin{scope}[shift={(10.35,-2.45)}]
\def\R{1.12}
\foreach \a/\lab [count=\i] in {60/{0\,1\,2}, 0/{1\,0\,2}, -60/{1\,2\,0}, -120/{2\,1\,0}, 180/{2\,0\,1}, 120/{0\,2\,1}} {
 \pgfmathtruncatemacro\shade{mod(\i,2)==0? 16: 5}
 \fill[black!\shade] (0,0) -- ({\a-30}:\R) -- ({\a+30}:\R) -- cycle;
 \node[font=\scriptsize] at (\a:0.6*\R) {$\lab$};
}
\foreach \a/\lab in {90/{e_0}, 30/{e_0{+}e_1}, -30/{e_1}, -90/{e_1{+}e_2}, -150/{e_2}, 150/{e_0{+}e_2}} {
 \draw[line width=0.5pt] (0,0) -- (\a:\R); \node[font=\scriptsize] at (\a:\R+0.38) {$\lab$}; }
\draw[line width=0.6pt] (90:\R) -- (30:\R) -- (-30:\R) -- (-90:\R) -- (-150:\R) -- (150:\R) -- cycle;
\fill (0,0) circle (1.6pt);
\node[font=\footnotesize] at (0,-\R-0.72) {the cube seen along its diagonal};
\end{scope}
\begin{scope}[shift={(1.7,-3.3)}, font=\scriptsize]
\def\R{0.95}
\foreach \s/\e/\g in {0/30/6, 30/150/26, 150/180/6, 180/210/6, 210/330/26, 330/360/6} {
 \fill[black!\g] (0,0) -- (\s:\R) arc[start angle=\s, end angle=\e, radius=\R] -- cycle; }
\foreach \a in {0,30,150,180,210,330} \draw[line width=0.6pt] (0,0) -- (\a:\R);
\draw[line width=0.6pt] (0,0) circle (\R);
\fill (0,0) circle (1.5pt);
\node at (90:0.55*\R) {$2\pi/3$}; \node at (270:0.55*\R) {$2\pi/3$};
\foreach \a in {15,165,195,345} { \node at (\a:\R+0.33) {$\pi/6$}; }
\node[font=\footnotesize] at (0,-\R-0.42) {flat $(1,1,2)$ hinge: closes};
\end{scope}
\begin{scope}[shift={(5.6,-3.3)}]
\def\R{0.95}
\foreach \s/\e/\g in {0/33/6, 33/147/26, 147/175/6, 175/206/6, 206/322/26, 322/351/6} {
 \fill[black!\g] (0,0) -- (\s:\R) arc[start angle=\s, end angle=\e, radius=\R] -- cycle; }
\foreach \a in {0,33,147,175,206,322,351} \draw[line width=0.6pt] (0,0) -- (\a:\R);
\draw[line width=0.6pt] (0:\R) arc[start angle=0, end angle=351, radius=\R];
\draw[line width=1.6pt] (351:\R+0.1) arc[start angle=351, end angle=360, radius=\R+0.1];
\node[anchor=west, inner sep=1pt, font=\footnotesize] at (355.5:\R+0.15) {$\delta_{\tau}$};
\fill (0,0) circle (1.5pt);
\node[font=\footnotesize] at (0,-\R-0.42) {strained (schematic)};
\end{scope}
\end{tikzpicture}}
\caption{The $\kappa=1$ Kuhn lattice. Top left: one simplex (schematic). Its edges are styled by the number $n_d$ of unit steps they contain, and their flat squared length is $\ell=n_d(1-n_d)$. Shaded: a $(1,1,2)$ hinge of area $\tfrac12$. Right: a three-dimensional cell cut into six tetrahedra around its diagonal from $0$ to $e_0+e_1+e_2$. Each tetrahedron is labelled by the order in which the axes $e_0$, $e_1$, $e_2$ are stepped along its path from $0$ to $e_0+e_1+e_2$. Bold: the path $0\to e_0\to e_0+e_1\to e_0+e_1+e_2$ of the tetrahedron $012$. Bottom: the simplices around a hinge, each drawn as one wedge in the plane normal to the hinge. The simplices around a flat $(1,1,2)$ hinge close up. Around a strained hinge they leave the deficit angle $\delta_{\tau}$, which is weighted by $A_{\tau}$ in the Regge action}
\label{fig:kuhn}
\end{figure*}

Directions in $\one^\perp$ are described in the orthonormal face frame
\begin{equation}\label{eq:faceframe}
\hp_1=\tfrac12(1,1,-1,-1),\qquad \hp_2=\tfrac12(1,-1,1,-1),\qquad \hp_3=\tfrac12(1,-1,-1,1),
\end{equation}
named after the face diagonals $e_a+e_b$ of the unit hypercube. The projections of these diagonals onto $\one^\perp$ are $\pm\hp_a$. The projections $\hat e_a$ of the four coordinate steps onto $\one^\perp$ point to the vertices of a regular tetrahedron. The triple steps $\one-e_a$ project to the opposite directions $-\hat e_a$. The double steps project to the face axes $\pm\hp_a$. The lattice group $\mathcal G$ consists of the symmetries of the triangulation that keep a vertex fixed and preserve $g_\kappa$. It is generated by the $24$ permutations of the axes and the reversal $x\mapsto-x$. The permutations act on $\one^\perp$ as the tetrahedral group $T_d$. This is the symmetry group of a regular tetrahedron \cite{Coxeter1973}. The reversal maps $(\omega,q)$ to $(-\omega,-q)$ and commutes with the permutations. Hence $\mathcal G$ has $48$ elements. The group $\mathcal G$ contains rotations by $2\pi/3$ about each $\hat e_a$. We call $\pm\hat e_a$ the threefold axes. The six directions $(\hp_a\pm\hp_b)/\sqrt2$, $a\ne b$, are the normalized differences $(e_a-e_b)/\sqrt2$ of the coordinate steps. In the face frame they point to the midpoints of the edges of a cube. The products of the reversal $x\mapsto-x$ with the reflections of $T_d$ are the rotations by $\pi$ about these directions. We call these directions the twofold axes. The lattice has four threefold axes $\pm\hat e_a$, three face axes $\pm\hp_a$ and six twofold axes. Spatial inversion is the map $q\mapsto-q$ at fixed $\omega$. It is not an element of $\mathcal G$. Therefore, no symmetry of the lattice relates a wave to the one travelling in the opposite direction. At $\kappa=1$ every coordinate step is null, $\ell^1(e_a)=0$, and every other step is timelike. All flat dihedral angles are then multiples of $\pi/6$ (see SI \cref{SI-app:hinges}). \Cref{fig:kuhn} shows a simplex, a three-dimensional section of a cell and the hinges.

\subsection[Hinge actions]{Hinge actions} The hinges are the triangles. The curvature is concentrated on them. For a function $\varphi$ of the area we consider
\begin{equation}\label{eq:hingeaction}
S_\varphi=\sum_{\tau}\varphi(A_{\tau})\,\delta_{\tau},\qquad \delta_{\tau}=2\pi-\sum_{\sigma\ni \tau}\theta_{\tau,\sigma},
\end{equation}
where $\theta_{\tau,\sigma}$ is the dihedral angle of the simplex $\sigma$ at $\tau$. Regge's action has the weight $\varphi(A)=A$ \cite{Regge1961}. In this paper we use that weight. The companion paper \cite{PaperII} asks which other functions of the area may weight the deficit angle and still keep a flat lattice as a solution. For timelike hinges the normal planes are spacelike. The angles are then real, and so is the action \cite{Sorkin1975}. An action invariant under $\mathcal G$ may use a different function on each orbit of hinges under $\mathcal G$. A triangle $x,x+a,x+a+b$ has type $(n_a,n_b,n_{a+b})$. There are four orbits. Class A consists of the triangles of type $(1,1,2)$, and class B of the types $(1,2,3)$ and $(2,1,3)$. Class C consists of the types $(1,3,4)$ and $(3,1,4)$, and class D of the type $(2,2,4)$. We denote by $a_c$ the flat area of class $c$. We consider a timelike triangle with edge vectors $u$ and $v$. Its Gram determinant $g_\kappa(u,u)\,g_\kappa(v,v)-g_\kappa(u,v)^2$ is negative. The area is half the square root of the absolute value of this determinant \cite{Sorkin1975,SuarezPeiro2000}. The flat squared areas of the classes A, B, C and D are $\tfrac14(2\kappa-1)$, $\tfrac12(3\kappa-1)$, $\tfrac34(4\kappa-1)$ and $4\kappa-1$. They are distinct for every $\kappa>\tfrac12$.

\subsection[Bloch Hessian]{Bloch Hessian} An edge field $u$ assigns to each edge $(x,x+d)$ a variation $u(x,d)$ of its squared length. At a flat configuration all $\delta_{\tau}$ vanish. The second variation of \eqref{eq:hingeaction} is its term of second order in $u$. It reads \cite{RocekWilliams1981,DittrichFreidelSpeziale2007}
\begin{equation}\label{eq:second}
D^2S_\varphi[u,u]=\sum_{\tau}\bigl[\varphi(a_{\tau})\,d^2\delta_{\tau}[u,u]+2\varphi'(a_{\tau})\,dA_{\tau}[u]\,d\delta_{\tau}[u]\bigr],
\end{equation}
which depends on $\varphi$ only through the numbers $p_{0c}=\varphi(a_c)/a_c$ and $p_{1c}=\varphi'(a_c)$. Here $dA_{\tau}[u]$ and $d\delta_{\tau}[u]$ are the first variations of the area and the deficit angle of hinge $\tau$ along the edge field $u$. The second variation of the deficit angle is $d^2\delta_{\tau}[u,u]$, and $a_{\tau}=a_c$ for a hinge of class $c$. Regge's weight has $p_{0c}=p_{1c}=1$. Schl\"afli's identity is a geometric identity for the angles of a flat simplex \cite{Schlafli1858,Regge1961,SuarezPeiro2000}. It states
\begin{equation}\label{eq:schlafli}
\sum_{\tau}A_{\tau}\,d\delta_{\tau}=0,
\end{equation}
Differentiating it once more shows that the second variation for Regge's weight reduces to
\begin{equation}\label{eq:reggesecond}
D^2S_\varphi[u,u]=\sum_{\tau} dA_{\tau}[u]\,d\delta_{\tau}[u].
\end{equation} For the edge field
\begin{equation}\label{eq:edgefield}
u(x,d)=\operatorname{Re}\bigl(U_de^{ik\cdot(x+d/2)}\bigr),\qquad U\in\mathbb C^{15},
\end{equation}
with one component $U_d$ for each of the fifteen steps $d$ and the phase taken at the midpoint of the edge. For this field the second variation \eqref{eq:second} per vertex is $\tfrac12U^{\dagger}K(k)U$. This defines the Bloch Hessian $K(k)$ \cite{Bloch1929}. It is the $15\times15$ matrix of the quadratic action on edge fields of wave covector $k$. We consider a vertex displacement $x\mapsto x+\eps\operatorname{Re}(\Xi e^{ik\cdot x})$ with amplitude $\Xi\in\mathbb C^4$. At first order in $\eps$ it produces the edge field $\Gamma(k)\Xi$. The $15\times4$ matrix $\Gamma(k)$ maps displacement amplitudes to edge fields. Its components are
\begin{equation}\label{eq:gammacomponents}
\bigl(\Gamma(k)\Xi\bigr)_d=4i\sin(\tfrac12k\cdot d)\,d^{\top}g_\kappa\Xi.
\end{equation} For the Regge action these are exact zero modes (null vectors of $K$) \cite{RocekWilliams1981,DittrichFreidelSpeziale2007,BahrDittrich2009a}:
\begin{equation}\label{eq:zeromode}
K(k)\Gamma(k)\Xi=0.
\end{equation} \subsection[Metric strains and the effective form]{Metric strains and the effective form}\label{sec:strains} A symmetric strain $h$ is a constant symmetric matrix that is added to the metric. It defines the metric vector $V(h)_d=d^{\top}hd$. The metric vectors span a ten-dimensional subspace of the fifteen-dimensional space of the amplitudes $U$. We denote by $W$ any complement of this subspace. Its directions are the non-metric edge variations. Eliminating the non-metric directions gives the effective form of the metric strains,
\begin{equation}\label{eq:schur}
Q(h;k)=V^{\top}KV-V^{\top}KW\,(W^{\top}KW)^{-1}\,W^{\top}KV,
\end{equation}
evaluated on $V=V(h)$. This form is a Schur complement \cite{Schur1917,HornJohnson2013}. It is the matrix that remains when the variables $W$ are eliminated by means of their own equations. The frequencies derived below do not depend on the choice of $W$, because $Q$ and $K$ have the same null vectors whenever $W^{\top}KW$ is invertible (SI \cref{SI-si:schur}). At $k=0$ the block $W^{\top}K(0)W$ is invertible for every $\kappa>\tfrac12$. Its eigenvalues are given in SI \cref{SI-app:code}, and they vanish only at $\kappa=\tfrac12$ and $\kappa=0$. It is therefore invertible for all sufficiently small $k$. The reversal $x\mapsto-x$ maps the edge field of amplitude $U$ and covector $k$ to the edge field of amplitude $U$ and covector $-k$. It is a symmetry of every hinge action. Therefore, $K(-k)=K(k)$. Hence
\begin{equation}\label{eq:qexpand}
Q=Q_0+Q_2+Q_4+O(k^6),
\end{equation}
with $Q_n$ homogeneous of degree $n$ in $k$.

\subsection[Leading order]{Leading order} For the Regge action the constant strains are zero modes of $K(0)$, $K(0)V=0$. Thus, $Q_0=0$. Since $K(k)$ is also even in $k$, each factor $W^{\top}KV$ in \eqref{eq:schur} is of order $k^2$. As a consequence, the second term of \eqref{eq:schur} is of order $k^4$. Hence
\begin{equation}\label{eq:q2form}
Q_2=V^{\top}K_2V.
\end{equation}
The linearized Einstein--Hilbert action is the Einstein--Hilbert action to second order in a small strain \cite{Hilbert1915,Einstein1916}. The leading term is the linearized Einstein--Hilbert action of the background,
\begin{equation}\label{eq:leading}
Q_2(h;k)=-\tfrac14\sqrt{4\kappa-1}\;\FP_{g_\kappa}(h;k),
\end{equation}
where $\FP_{g_\kappa}$ is the Fierz--Pauli form \cite{FierzPauli1939} of $g_\kappa$. This form is the quadratic Lagrangian of linearized general relativity in momentum space on the metric $g_\kappa$ (SI \cref{SI-si:fpform}). For a metric $g$ and a covector $k$ that is not null it reads
\begin{equation}\label{eq:fpform}
\FP_g(h;k)=(k^{\top}g^{-1}k)\bigl[\tr(g^{-1}h_\perp g^{-1}h_\perp)-(\tr g^{-1}h_\perp)^2\bigr],
\end{equation}
where
\begin{equation}\label{eq:projector}
h_\perp=\Pi^{\top}h\Pi,\qquad \Pi=I-g^{-1}kk^{\top}/(k^{\top}g^{-1}k),
\end{equation}
is the part of the strain $h$ transverse to $k$. \Cref{eq:leading} holds identically in $\kappa$ for all strains and covectors (see SI \cref{SI-app:code}). The same form, $-\tfrac14\sqrt{\abs{\det g_\kappa}}\,\FP_{g_\kappa}$, holds on the Euclidean side $0\le\kappa<\tfrac14$. At $\kappa=0$ it is the result of Ro\v{c}ek and Williams for the hypercubic lattice \cite{RocekWilliams1981}. Our computation reproduces this result. The factor $\sqrt{4\kappa-1}=\sqrt{\abs{\det g_\kappa}}$ is the volume of a unit cell. A transverse-traceless polarization $H$ is a strain without components along the time axis or the wave covector and without trace \cite{MTW1973}. It satisfies $H\one=Hq=0$ and $\tr H=0$. On such a polarization $Q_2$ reduces to
\begin{equation}\label{eq:qtt}
Q_2=-\tfrac14\sqrt{4\kappa-1}\,(\abs q^2-\omega^2)\tr H^2.
\end{equation}
The two polarizations are two independent strains $H$ that satisfy these conditions. They form a basis of the two-dimensional transverse-traceless plane of $k$. Along the face axes they are the strains $H_+$ and $H_\times$ of \cref{sec:properties}. These two polarizations propagate on the light cone of $g_\kappa$. They form the lattice graviton. Its corrections are derived in \cref{sec:dispersion}.

\section{Graviton dispersion at order $(k\lambda)^2$}\label{sec:dispersion}

In this section we derive the frequencies of the graviton on the backgrounds $g_\kappa$ to relative order $(k\lambda)^2$. \Cref{sec:method} shows how they follow from the effective form \eqref{eq:schur} by perturbation theory about the light cone. \Cref{sec:result} states the result in closed form, and \cref{sec:properties} describes its birefringence, non-reciprocity and anisotropy. The closed form is proved in \cref{sec:closedform}. In \cref{sec:sme} we translate it into the coefficients of the Standard-Model Extension. \Cref{sec:area} compares this result with the area Regge action. 

\subsection{Perturbation theory on the light cone}\label{sec:method}

At long wavelength the graviton travels at the speed of light of the background (\cref{eq:leading}). Here we ask how its speed changes at the first order in $(\abs q\lambda)^2$. The next term of the expansion of the action in the wave covector is smaller than the leading term by a factor of order $(\abs q\lambda)^2$. First-order perturbation theory gives from this term the correction to the frequency. The frequencies of the graviton are the values of $\omega$ at which the effective form of the metric strains has a null vector that is not a vertex displacement. Near the light cone they follow from a perturbation expansion in $\abs q\lambda$. At leading order they lie on the light cone $\omega^2=\abs q^2$ of $g_\kappa$. On this cone every transverse-traceless strain is a zero mode of $Q_2$. The perturbation splits equal eigenvalues. Therefore, we use first-order degenerate perturbation theory \cite{Kato1966}. The strains of the vertex displacements do not contribute (SI \cref{SI-si:pert}). The two frequencies follow from the eigenvalues of the matrix
\begin{equation}\label{eq:Mmatrix}
M_{ab}(\hat q)=Q_4\bigl(H_a,H_b;\tfrac12\sqrt{4\kappa-1}\,\one+\hat q\bigr),\qquad \tr(H_aH_b)=\delta_{ab},
\end{equation}
on the transverse-traceless plane of the unit covector $\hat q$. Here $H_1$ and $H_2$ form an orthonormal basis of this plane. An eigenpolarization is an eigenvector of $M$. We use lattice units and evaluate $Q_4$ on the light cone. On an eigenpolarization with eigenvalue $\mu$, the condition $Q_2+Q_4=0$ then reads
\begin{equation}\label{eq:conecondition}
-\tfrac14\sqrt{4\kappa-1}(\abs q^2-\omega^2)+\abs q^4\mu=0.
\end{equation}
Restoring $\lambda$ gives
\begin{equation}\label{eq:shift}
\frac{\omega_\pm}{\abs q}=1+c_\pm\,\abs q^2\lambda^2+O(\abs q^4\lambda^4),\qquad c_\pm=-\frac{2\mu_\pm}{\sqrt{4\kappa-1}}.
\end{equation}
We consider the plane wave $e^{ik\cdot x}$ with $\omega>0$. This wave travels along $\hat n=-\hat q$, future-directed with respect to $\one$. Its phase $k\cdot x$ stays constant when the spatial position moves along $-\hat q$ as $\one\cdot x$ increases. Here $k$ is the covector of \eqref{eq:restframe}. We use $\hat n$ and its face-frame components $\hat n_a=\hat n\cdot\hp_a$. If $-\one$ is chosen instead of $\one$ as the future direction, the sign of the term $-a_1I_3$ of \cref{eq:dispersion} is reversed. The speed on the light cone of $g_\kappa$ is one. At this order, a positive coefficient $c$ means that the speed $\omega/\abs q$ exceeds one, and a negative coefficient means that it is smaller. We then call the wave faster or slower than the light cone.

\subsection{The dispersion relation}\label{sec:result}

\begin{figure*}[t]
\centering
\includegraphics[width=\textwidth]{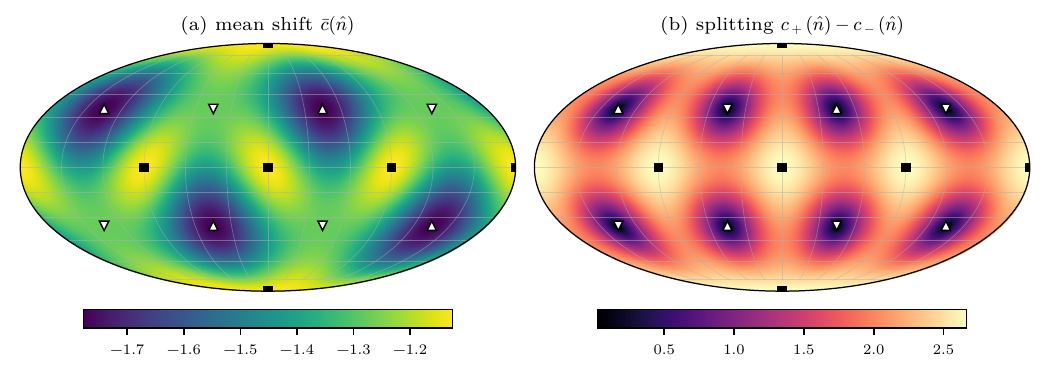}
\caption{Dispersion of the Regge graviton at $\kappa=1$ over the sphere of propagation directions $\hat n$. The map is the Mollweide equal-area projection of the sphere \cite{Snyder1987} in face-frame coordinates. (a) Mean shift $\bar c=\tfrac12(c_++c_-)$ of the coefficients of \cref{eq:dispersion} over the two polarizations. (b) Birefringent splitting $c_+-c_-$. Triangles: projected coordinate steps $\hat e_a$ (apex up) and their opposites $-\hat e_a$ (apex down). Squares: face axes $\pm\hp_a$. The mean is lowest along $\hat e_a$ and higher along $-\hat e_a$. This difference is the non-reciprocity. The mean is highest along the face axes. The splitting vanishes only at the eight threefold directions and is largest along the face axes}\label{fig:sphere}
\end{figure*}

\begin{figure}[t]
\centering
\includegraphics[width=0.55\textwidth]{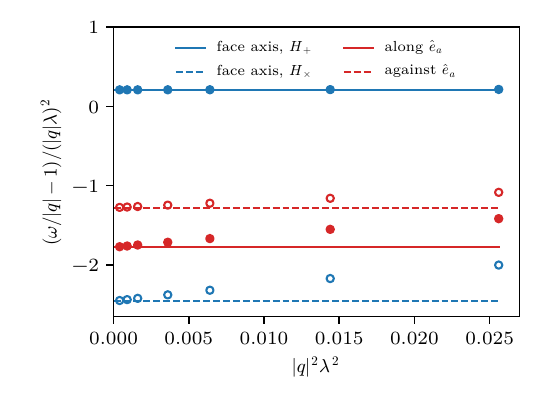}
\caption{Frequencies of the full Bloch Hessian at $\kappa=1$ at finite wave number (symbols) and the coefficients of \cref{eq:dispersion,eq:faceaxis} (lines). The curves are for both polarizations along a face axis and for both senses along a threefold axis, as named in the legend. Filled symbols belong to the solid lines and open symbols to the dashed lines}\label{fig:finitek}
\end{figure}

In this subsection we give the main result of the paper. These are the numbers $c_\pm$ of \cref{eq:shift} for every direction of propagation and every background. We carry out the perturbation theory of \cref{sec:method} with $\kappa$ kept as a symbol (SI \cref{SI-app:code}). We find that for every $\kappa>\tfrac12$ the two polarizations propagate with
\begin{equation}\label{eq:dispersion}
c_\pm(\hat n)=a_0-a_1\,I_3+a_2\,I_4\pm\tfrac12\,s\,\sqrt{(1+I_4)^2-48\,I_3^2},\qquad I_3=\hat n_1\hat n_2\hat n_3,\quad I_4=\sum_a\hat n_a^4,
\end{equation}
with the coefficients
\begin{equation}\label{eq:coeffs}
\begin{gathered}
a_0=-\frac{132\kappa^3-48\kappa^2-2\kappa+1}{48(2\kappa-1)},\qquad a_1=\tfrac14(4\kappa-1)^{3/2},\\
a_2=\frac{60\kappa^3-40\kappa^2+10\kappa-1}{48(2\kappa-1)},\qquad s=\frac{\kappa(3\kappa-1)(5\kappa-1)}{6(2\kappa-1)}.
\end{gathered}
\end{equation}
\Cref{tab:values} lists the values of the coefficients at $\kappa=1$ and $\kappa=2$. Since $s>0$ for every $\kappa>\tfrac12$, $c_+$ is the coefficient of the faster polarization in every direction in which the two speeds differ. The coefficients \eqref{eq:coeffs} hold in the range $\kappa>\tfrac12$, in which every triangle is timelike. The metric $g_\kappa$ is Lorentzian for all $\kappa>\tfrac14$. However, the class A hinges are timelike, with real dihedral angles, only for $\kappa>\tfrac12$ (\cref{sec:setting}). The Euclidean lattice $\kappa=0$ is obtained by the analytic continuation $\sqrt{4\kappa-1}=i\sqrt{1-4\kappa}$ (\cref{sec:properties}). Together with $\abs{\hat n}^2$, the polynomials $I_3$ and $I_4$ generate the invariants of $T_d$. This is a reflection group whose basic invariants have degrees $2$, $3$ and $4$ \cite{Chevalley1955}. Therefore, the symmetry of the lattice restricts the polarization average of the correction and the square of its splitting to functions of $I_3$ and $I_4$. It does not fix these functions. \Cref{sec:closedform} derives the four functions \eqref{eq:coeffs} and proves the form for every direction and every $\kappa>\tfrac12$. The construction of the Hessian is recorded in SI \cref{SI-app:code}. \Cref{fig:sphere} shows the polarization average $\bar c=\tfrac12(c_++c_-)$ and the difference $c_+-c_-$ over the sphere of directions at $\kappa=1$. The dependence on $\kappa$ along the symmetry axes is shown in \cref{fig:kappa}. The frequencies of the full Bloch Hessian at finite wave number converge to \cref{eq:dispersion} for $\abs q\lambda\to0$ (\cref{fig:finitek}).

\subsection[Birefringence, non-reciprocity and anisotropy]{Birefringence, non-reciprocity and anisotropy}\label{sec:properties}

The dispersion relation \eqref{eq:dispersion} has three features that are absent in a Lorentz-invariant theory. First, the two polarizations travel at different speeds. Second, waves travelling in opposite directions travel at different speeds. Third, the speed depends on the direction of propagation. The first three subsubsections below discuss these features, one in each. The remaining two describe the coefficients at the special values of $\kappa$ and the speeds relative to the light cone of $g_\kappa$.

\subsubsection[Birefringence]{Birefringence} Birefringence is the dependence of the speed on the polarization. We first show that the two eigenpolarizations of $M$, \cref{eq:Mmatrix}, are linear. Then we give the splitting of their speeds. Since the action is real, $K(-k)$ is the complex conjugate $\overline{K(k)}$ of $K(k)$. With $K(-k)=K(k)$ (\cref{sec:setting}), the Bloch Hessian is therefore real and symmetric. So is $M$, and its eigenvectors are real. As a result, the eigenpolarizations are linear. Circular birefringence is a difference of speed between the two senses of circular polarization. There is no such birefringence, even though the lattice group contains no spatial inversion. At this order the absence of spatial inversion affects only the polarization-independent term $-a_1I_3$ of \cref{eq:dispersion}. The splitting
\begin{equation}\label{eq:splitting}
c_+-c_-=s\sqrt{(1+I_4)^2-48I_3^2}
\end{equation}
vanishes along the eight threefold directions $\pm\hat e_a$. Along these directions a rotation by $2\pi/3$ in $\mathcal G$ acts on the two polarizations as a rotation by $4\pi/3$. Therefore, the two speeds are equal. These are the only directions in which the splitting vanishes. In order to show this, we set $u_a=\hat n_a^2$, so that $u_a\ge0$ and $\sum_au_a=1$. We denote $\sigma_2=\sum_{a<b}u_au_b$ and $\sigma_3=u_1u_2u_3$. Then $I_4=1-2\sigma_2$ and $I_3^2=\sigma_3$, and the expression under the square root is $4(1-\sigma_2)^2-48\sigma_3$. The sum $\sum_{a<b}(u_a-u_b)^2$ equals $2(1-3\sigma_2)$, so $\sigma_2\le\tfrac13$. The sum $(u_1u_2-u_2u_3)^2+(u_2u_3-u_3u_1)^2+(u_3u_1-u_1u_2)^2$ equals $2(\sigma_2^2-3\sigma_3)$, so $\sigma_3\le\sigma_2^2/3$. Therefore, $4(1-\sigma_2)^2-48\sigma_3\ge4(1-3\sigma_2)(1+\sigma_2)\ge0$. The lower bound is zero only at $u_a=\tfrac13$, which corresponds to the eight directions $\pm\hat e_a$. The splitting is largest along the face axes, where it equals $2s$. Along the twofold axes $(\hp_a\pm\hp_b)/\sqrt2$ of \cref{sec:setting} it equals $\tfrac32 s$. Along a face axis the eigenpolarizations are the strain $H_+$, which is diagonal in the face frame, and the off-diagonal strain $H_\times$, with
\begin{equation}\label{eq:faceaxis}
c(H_+)=\frac{(2\kappa-1)(6\kappa-1)}{24}>0,\qquad c(H_\times)=-\frac{96\kappa^3-36\kappa^2-2\kappa+1}{24(2\kappa-1)}.
\end{equation}
For every $\kappa>\tfrac12$ these coefficients have opposite signs. The coefficient $c(H_+)$ is positive, so $H_+$ lies outside the cone of $g_\kappa$. The numerator of $c(H_\times)$ is positive on this interval. Therefore, the minus sign in \eqref{eq:faceaxis} makes $c(H_\times)$ negative, and $H_\times$ lies inside the cone. At $\kappa=1$ the values are $+\tfrac{5}{24}$ and $-\tfrac{59}{24}$.
\Cref{tab:values} gives both values at $\kappa=1$ and $\kappa=2$. These values are the eigenvalues of $M$ on a face axis. \Cref{sec:closedform} computes them directly from $M$ and uses them to fix \cref{eq:coeffs}. Substituting a face axis into \cref{eq:dispersion} reproduces them. Direct evaluation of the Bloch Hessian along a face axis at $\kappa=1$ confirms these values ($c_+=\tfrac{5}{24}$, $c_-=-\tfrac{59}{24}$, $c_+-c_-=\tfrac83$). At $\kappa=0$ we continue the wave covector analytically inside the Euclidean symbol. This continuation gives equal speeds for the two polarizations instead (SI \cref{SI-si:euclid}).

\subsubsection[Non-reciprocity]{Non-reciprocity} The term $-a_1I_3$ of \cref{eq:dispersion} is odd under $\hat n\mapsto-\hat n$. Therefore, waves travelling in opposite directions have different speeds wherever $I_3\neq0$. This property is called non-reciprocity. Along the threefold axes, direct evaluation of the eigenvalues of $M$ gives
\begin{equation}\label{eq:nonrecip}
c(-\hat e_a)-c(\hat e_a)=\frac{(4\kappa-1)^{3/2}}{6\sqrt3},
\end{equation}
and \cref{sec:closedform} uses this value to fix $a_1$. On these axes $I_3=\pm1/(3\sqrt3)$, and the odd term contributes $2a_1/(3\sqrt3)$. For the coefficient $a_1$ of \cref{eq:coeffs} this contribution equals \eqref{eq:nonrecip}. Waves propagating along the projected coordinate steps are slower than those propagating against them. \Cref{fig:kappa}(b) shows this difference as a function of $\kappa$. \Cref{tab:values} gives the two values at $\kappa=1$ and $\kappa=2$. The cubic invariant $\hat n_1\hat n_2\hat n_3$ is invariant under $T_d$. However, it is odd under spatial inversion. It is allowed because the lattice group contains neither spatial inversion nor time reversal alone. The lattice group does contain the reversal of space and time together. This reversal maps the positive-frequency wave along $\hat n$ to the negative-frequency wave along $-\hat n$. The latter is the complex conjugate of the same real wave. Therefore, the reversal imposes no condition on the term.

\subsubsection[Anisotropy]{Anisotropy} The polarization average
\begin{equation}\label{eq:meanc}
\bar c=a_0-a_1I_3+a_2I_4
\end{equation}
depends on the direction also through the term $a_2I_4$. This term is of fourth degree in the direction and has the symmetry of a cube. Here $\tfrac13\le I_4\le1$, with the extremes on the threefold and the face axes. Since $a_2>0$ for every $\kappa>\tfrac12$, this term is largest along the face axes and smallest along the threefold axes. The two values of $\omega/\abs q$ differ by $\tfrac23a_2\abs q^2\lambda^2$. At $\kappa=1$ this difference is $\tfrac{29}{72}\abs q^2\lambda^2$ (\cref{fig:sphere}(a)). Along the threefold axes the odd term adds $\mp a_1/(3\sqrt3)$.

\subsubsection[Dependence on the background]{Dependence on the background} 
\begin{figure*}[t]
\centering
\includegraphics[width=\textwidth]{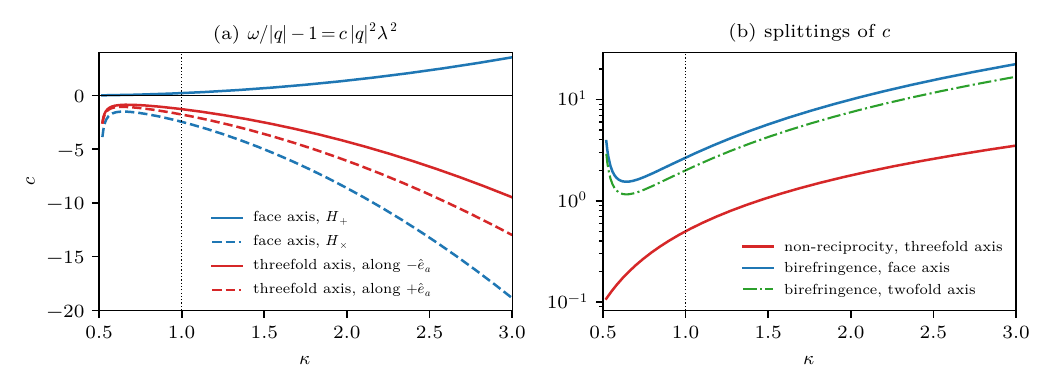}
\caption{Dependence of the dispersion of the Regge graviton on the background parameter $\kappa$. The dotted vertical line marks $\kappa=1$. At this value the coordinate steps are null. (a) The coefficient $c$ of \cref{eq:shift} as a function of $\kappa$. The curves show the two polarizations $H_+$ and $H_\times$ along a face axis (\cref{eq:faceaxis}) and the two senses $\hat n=\pm\hat e_a$ of a threefold axis. (b) Non-reciprocity along the threefold axes (\cref{eq:nonrecip}) and birefringent splitting along the face axes ($2s$) and the twofold axes ($\tfrac32s$). In both panels the legend names the axis, the sense and the polarization of each curve}\label{fig:kappa}
\end{figure*}

Three values of the background parameter are special. The coefficients diverge for $\kappa\to\tfrac12$. The value $\kappa=0$ is Euclidean. At $\kappa=1$ the lattice has further massless modes. We first give the average over the directions. The averages of $I_3$ and $I_4$ over the sphere are $0$ and $\tfrac35$. Therefore, the direction average of the mean shift $\bar c$ of \cref{fig:sphere} is $a_0+\tfrac35a_2$. The coefficients $a_0$, $a_2$ and $s$ of \cref{eq:coeffs} diverge as $(2\kappa-1)^{-1}$ for $\kappa\to\tfrac12$. \Cref{fig:kappa}(a) shows this growth along the face and threefold axes. This divergence is a property of the lattice. As the class A hinges become null, the block $W^{\top}K(0)W$ of \eqref{eq:schur} has a threefold eigenvalue proportional to $2\kappa-1$. This eigenvalue tends to zero (SI \cref{SI-app:code}). The expansion parameter of the dispersion relation is therefore $\abs q^2\lambda^2/(2\kappa-1)$. As a result, the closed forms describe the dispersion only for $\abs q^2\lambda^2\ll2\kappa-1$. The coefficient $c(H_+)$ vanishes in the same limit. The coefficients \eqref{eq:coeffs} can be continued to the Euclidean side with $\sqrt{4\kappa-1}=i\sqrt{1-4\kappa}$. At $\kappa=0$ they reproduce the expansion of the dispersion of the hypercubic lattice. The length Regge Hessian of this lattice is proportional to the lattice Laplacian \cite{RocekWilliams1981,Dittrich2024}. The continued coefficients also agree with direct evaluations at small $\kappa$ and on the tilted hypercubic lattices of \cite{Dittrich2024} (SI \cref{SI-si:euclid}). The axes of these lattices are tilted along the main diagonal. At $\kappa=1$, and at no other background examined, the lattice also has four gapless modes at corners of the Brillouin zone \cite{Brillouin1946}. These modes are additional waves of vanishing frequency. The Brillouin zone is the cell of independent wave covectors of the lattice. These modes make $\kappa=1$ the least suitable background for a continuum interpretation (SI \cref{SI-sec:corners}). 

\subsubsection[Light cone and causal structure]{Light cone and causal structure} All speeds are measured relative to the light cone of the background metric $g_\kappa$. Photons are not modelled here. Light itself travels on this cone only if photons propagate on it at long wavelength. The comparison of gravitational waves with light in \cref{sec:obsstatus} assumes this. For gravity alone, $g_\kappa$ is the background value of the same edge variables whose fluctuations are the graviton. Then only comparisons between directions and between polarizations are observable. These are the anisotropy, the splitting and the non-reciprocity. The phase velocity is the speed of the wave crests. At order $\abs q^2\lambda^2$ it is $1+c\,\abs q^2\lambda^2$. The group velocity is the speed of a wave packet \cite{Brillouin1946}. Its radial component is $1+3c\,\abs q^2\lambda^2$. Therefore, along the face axes $H_+$ is faster than the cone in both velocities, and $H_\times$ is slower in both. These statements concern the leading correction at small $k$. The causal structure of a lattice field determines which events can influence which. It is set by the largest group velocity of the field over the Brillouin zone. Therefore, the order $(k\lambda)^2$ alone does not decide whether $H_+$ or the scalar propagates outside the cone of $g_\kappa$ at all wavelengths. The real frequencies of the full Bloch Hessian at $\kappa=1$ and $2$, along the face axes and the threefold axes, are recorded in SI \cref{SI-si:bands}. At $\kappa=1$, $H_+$ along the face axes merges with a lattice mode at $\abs q\lambda\approx0.67$ and $\omega/\abs q\approx1.2$. A lattice mode is a wave that exists only on the lattice. At $\kappa=2$, the polarization $H_+$ along the face axes has no real frequency with $\omega<2\abs q$ beyond $\abs q\lambda\approx0.29$. The pair along the threefold axes has none beyond $\abs q\lambda\approx0.43$. The polarization $H_\times$ along the face axes remains real up to $\abs q\lambda=1$. The branch of the finite-element scalar ends at its band edge. The band edge is the wave number beyond which the scalar has no real frequency. At $\kappa=1$ the radial group velocity of $H_+$ along the face axes grows from $1$ to about $1.3$ at $\abs q\lambda=0.5$. It diverges where the branch merges. The group velocity of the scalar diverges at its band edge (SI \cref{SI-si:bands}). Where these velocities diverge, the real-frequency description of those branches has broken down. Such a divergence is not a signal speed. The spectrum over the rest of the Brillouin zone remains open (\cref{sec:limits}). \Cref{sec:cherenkov} shows that, at this order, a particle with the dispersion relation of the finite-element scalar is faster than both graviton polarizations (\cref{eq:gravmatter}). This includes $H_+$ along the face axes. The same section shows that this particle radiates gravitons.

\begin{table*}[t]
\caption{Coefficients at $\kappa=1$ and $\kappa=2$. The table lists the dispersion coefficients of the length Regge action (\cref{eq:coeffs}) and the area Regge action (\cref{eq:areacoeffs}), the face-axis coefficients $c(H_+)$ and $c(H_\times)$, and the threefold-axis coefficients $c(\pm\hat e_a)$. It also gives the dimension-six Standard-Model Extension coefficients (\cref{eq:sme}) in units of $\lambda^2$}\label{tab:values}
\centering\scriptsize\setlength{\tabcolsep}{2.1pt}\renewcommand{\arraystretch}{1.28}
\begin{tabular}{@{}lcccccccccccc@{}}
\toprule
$\kappa$, action & $a_0$ & $a_1$ & $a_2$ & $s$ & $c(H_+)$ & $c(H_\times)$ & $c(\hat e_a)$ & $c(-\hat e_a)$ & $k^{(6)}_{(I)00}$ & $\operatorname{Im}k^{(6)}_{(I)32}$ & $k^{(6)}_{(I)40}$ & $\abs{k^{(6)}_{(E)40}}$\\
\midrule
$1$, length & $-\tfrac{83}{48}$ & $\tfrac34\sqrt3$ & $\tfrac{29}{48}$ & $\tfrac43$ & $\tfrac5{24}$ & $-\tfrac{59}{24}$ & $-\tfrac{16}9$ & $-\tfrac{23}{18}$ & $4.8447$ & $0.3178$ & $-0.2856$ & $2.6363$\\[2pt]
$1$, area & $\tfrac{491}{336}$ & $-\tfrac{\sqrt3}{20}$ & $-\tfrac{5}{336}$ & $\tfrac{4}{105}$ & $\tfrac{1247}{840}$ & $\tfrac{169}{120}$ & $1.4730$ & $1.4397$ & $-5.1486$ & $-0.0212$ & $0.0070$ & $0.0753$\\[4pt]
$2$, length & $-\tfrac{287}{48}$ & $\tfrac74\sqrt7$ & $\tfrac{113}{48}$ & $5$ & $\tfrac{11}8$ & $-\tfrac{69}8$ & $-\tfrac{187+7\sqrt{21}}{36}$ & $-\tfrac{187-7\sqrt{21}}{36}$ & $16.188$ & $1.1326$ & $-1.1127$ & $9.886$\\[2pt]
$2$, area & $\tfrac{36931}{4752}$ & $-\tfrac{\sqrt7}{36}$ & $-\tfrac{269}{4752}$ & $\tfrac{35}{297}$ & $\tfrac{18611}{2376}$ & $\tfrac{547}{72}$ & $7.7670$ & $7.7387$ & $-27.429$ & $-0.0180$ & $0.0268$ & $0.2330$\\[2pt]
\botrule
\end{tabular}
\end{table*}

\subsection[Proof of the closed form]{Proof of the closed form}\label{sec:closedform}

In this subsection we prove \cref{eq:dispersion,eq:coeffs}. The matrix $M$ of \cref{eq:Mmatrix} was evaluated with $\kappa$ kept as a symbol. The derivatives of the areas and of the dihedral angles lie in the field generated by the radicals $\sqrt{2}$, $\sqrt{3}$, $\sqrt{2\kappa-1}$, $\sqrt{3\kappa-1}$ and $\sqrt{4\kappa-1}$ over the rational functions of $\kappa$. Every later step stays in that field (SI \cref{SI-app:code}). We evaluate the eigenvalues of $M$ directly on the face axes, the twofold axes and the threefold axes. This gives explicit functions of $\kappa$ (SI \cref{SI-app:code}). The face-axis eigenvalues are \eqref{eq:faceaxis}. On the threefold axes the two polarizations are equal, and the difference of the two senses is \eqref{eq:nonrecip}. Matching these eigenvalues to \cref{eq:dispersion} fixes the four functions \eqref{eq:coeffs}. For a general direction the trace of $M$ and its determinant are $T_d$-invariant polynomials on the sphere. The form $Q_4$ is homogeneous of degree four in the wave covector. On the light cone the covector in \cref{eq:Mmatrix} is affine in $\hat n$. The transverse-traceless condition is quadratic in $\hat n$. Therefore, the degree of the trace of $M$ is at most eight, and the degree of its determinant is at most sixteen. SI \cref{SI-app:code} records, in exact arithmetic, that these two quantities are polynomials. It also records the ranks of the evaluation matrices below. Every such polynomial is a polynomial in $I_3$ and $I_4$. The monomials $I_3^a I_4^b$ with $3a+4b\le 8$ are the six monomials $1$, $I_3$, $I_4$, $I_3^2$, $I_3 I_4$ and $I_4^2$. The same count with $3a+4b\le 16$ gives seventeen monomials. We used twenty rational directions. At those directions the matrices that evaluate the two spaces have ranks six and seventeen. We verified these ranks in exact arithmetic. The matrices contain no $\kappa$, so the ranks do not depend on $\kappa$ (SI \cref{SI-app:code}). At each of these directions the trace and the determinant agree with \cref{eq:dispersion} identically in $\kappa$. This was verified in exact symbolic arithmetic by the Bloch-Hessian scripts of Online Resource 1. It was cross-checked numerically with complex-step derivatives of the simplex areas and dihedral angles (SI \cref{SI-app:code}). A polynomial in either space that vanishes at these directions vanishes for every direction. Therefore, \cref{eq:dispersion} holds for every direction and every $\kappa>\tfrac12$. The argument uses the degree of the lattice expansion. It makes no use of the restriction to harmonics of spin weight four. This restriction is imposed by the Standard-Model Extension at dimension six.

\subsection{Standard-Model Extension coefficients}\label{sec:sme}

 Tests of the propagation of gravitational waves are analysed in the gravitational Standard-Model Extension (\cref{sec:intro}). It expands the dispersion relation in spherical harmonics of the direction of propagation. The general form of this expansion is that of \cite{KosteleckyMewes2016}. Its definitions are recalled in SI \cref{SI-si:sme}. In this subsection we write \cref{eq:dispersion} in that form. We then state the result in the form in which observational limits are published. In this way the coefficients that the lattice predicts can be compared with the measured ones. In the notation of \cite{KosteleckyMewes2016}, the frequency of a wave with wave number $\abs q$ is $\omega=\bigl(1-\varsigma^0\pm\sqrt{(\varsigma^1)^2+(\varsigma^2)^2+(\varsigma^3)^2}\bigr)\abs q$. Here $\varsigma^0$ is the polarization-independent shift, and $\varsigma^1$ and $\varsigma^2$ are the linear birefringence. The quantity $\varsigma^3$ collects the operators of odd dimension (SI \cref{SI-si:sme}). \Cref{eq:dispersion} has this form with $d=6$, $\varsigma^3=0$, $\hat{\mathbf p}=\hat n$ and $\hat{\mathbf r}=-\hat n$. We work in the rest frame of the lattice, with the polar axis along $\hp_3$ and the azimuth measured from $\hp_1$ towards $\hp_2$. In this frame we match
\begin{equation}\label{eq:matching}
\varsigma^0=-\lambda^2\omega^2\,\bar c,\qquad \abs{\varsigma}=\tfrac12s\lambda^2\omega^2\sqrt{(1+I_4)^2-48I_3^2},
\end{equation}
where $\bar c=\tfrac12(c_++c_-)$ is the polarization average. Expanding $I_3$ and $I_4$ in spherical harmonics (SI \cref{SI-si:sme}) gives the nonzero coefficients
\begin{equation}\label{eq:sme}
\begin{gathered}
k^{(6)}_{(I)00}=-2\sqrt\pi\,\bigl(a_0+\tfrac35a_2\bigr)\lambda^2,\qquad k^{(6)}_{(I)3,\pm2}=\pm i\sqrt{\tfrac{2\pi}{105}}\;a_1\lambda^2,\\
k^{(6)}_{(I)40}=-\tfrac{4\sqrt\pi}{15}\,a_2\lambda^2,\qquad k^{(6)}_{(I)4,\pm4}=\sqrt{\tfrac5{14}}\;k^{(6)}_{(I)40},\\
\abs{k^{(6)}_{(E)40}}=\tfrac23\sqrt{\tfrac{14\pi}5}\;s\lambda^2,\qquad k^{(6)}_{(E)4,\pm4}=\sqrt{\tfrac5{14}}\;k^{(6)}_{(E)40},\qquad k^{(6)}_{(B)jm}=0.
\end{gathered}
\end{equation}
 Thus, the lattice gives nonzero values to four kinds of coefficient. These are the isotropic coefficient $k^{(6)}_{(I)00}$, the odd harmonics $j=3$ that describe the non-reciprocity, the harmonics $j=4$ of the anisotropy, and the birefringent coefficients $k^{(6)}_{(E)4m}$. The coefficients $k^{(6)}_{(B)4m}$ vanish by symmetry. Only the modulus of $k^{(6)}_{(E)40}$ is given, because its sign depends on the convention that relates the polarization basis to the spin-weighted harmonics (SI \cref{SI-si:sme}). The birefringent part of \cref{eq:dispersion} is exactly the $T_d$-invariant combination of the $j=4$ harmonics of spin weight four. Constant metrics other than $g_\kappa$ populate further coefficients of the same order (see SI \cref{SI-si:sme,SI-sec:strained}). These coefficients refer to the rest frame and the orientation of the lattice. The action does not fix either of them. Measured coefficients are conventionally reported in the Sun-centred frame \cite{KosteleckyRussell2011}. The values of the lattice coefficients in this frame require both the rest frame and the orientation (SI \cref{SI-si:sme}).

\section[Exact dispersion of the area Regge action]{Exact dispersion of the area Regge action}\label{sec:area}

In this section we derive the exact first dispersive coefficient of the Lorentzian area Regge action for every direction and every $\kappa>\tfrac12$. We use the symmetry of the Weyl tensor to explain why the area and length actions have the same four-parameter form. We then compare the two actions exactly, including at small tilt on the Euclidean side.

\subsection[Symmetry lemma and exact closed form]{Symmetry lemma and exact closed form} The area Regge action takes as its variables the $50$ triangle areas per vertex in place of the $15$ edge lengths. It governs the semiclassical limit of Lorentzian effective spin foams (\cref{sec:sqg}). We use the squared-area perturbations $y_\tau=\tfrac12 d(A_\tau^2)=a_\tau\,dA_\tau$. We rescale the $50\times50$ Bloch Hessian by $\sqrt{4\kappa-1}$. This removes all irrationalities from the simplex Jacobian. On each reference simplex the $10\times10$ matrix $B=8\,\partial A^2/\partial\ell$ has the polynomial determinant $\det B=-16384\,\kappa(3\kappa-1)^2(4\kappa-1)^2$. It is therefore invertible for every $\kappa>\tfrac12$ and singular at the Euclidean value $\kappa=0$. Under the reversal $x\mapsto-x$ the $50$ triangle classes form $25$ swapped pairs, with no class fixed. Hence $K_{\mathrm A}(-k)=PK_{\mathrm A}(k)P^{\top}$. We choose a reversal-invariant $40$-dimensional complement $W_{\mathrm A}$ of the $10$ even area strains $V_{\mathrm A}$ induced by the metric. This complement consists of $25$ odd and $15$ even combinations. With this choice the metric form obtained by Schur elimination is even in $k$, $Q_{\mathrm A}(-k)=Q_{\mathrm A}(k)$. It therefore has no linear or cubic terms, and its eigenpolarizations are linear. The determinant of the non-metric block is $\det(W_{\mathrm A}^{\top}K_{\mathrm A,0}W_{\mathrm A})=C\,(2\kappa-1)^2(4\kappa+1)^2(28\kappa^2-6\kappa-1)^3/[\kappa^{23}(3\kappa-1)^{36}(4\kappa-1)]$ with $C>0$. This determinant is positive for all $\kappa>\tfrac12$. On flat backgrounds the chain rule $J(k)^{\dagger}K_{\mathrm A}(k)J(k)=K_{\mathrm L}(k)$ holds. It shows that the leading form $Q_{\mathrm A,2}$ equals \eqref{eq:leading} identically for every $\kappa>\tfrac12$ (SI \cref{SI-si:area}).

A symmetry lemma explains why the length and area actions have the same angular form. We consider any local quadratic lattice action of gravity that is invariant under vertex displacements and under the lattice group $\mathcal G$ of order $48$. On the ten-component Weyl tensor, $\mathcal G$ leaves exactly five quadratic forms invariant. This follows from the decomposition of the electric and magnetic Weyl tensors under $T_d$, $E\cong\mathbf{E}\oplus\mathbf{T}_2$ and $B\cong\mathbf{E}\oplus\mathbf{T}_1$ (SI \cref{SI-si:area}). One of the five forms is $C^2$, which vanishes on shell in four dimensions. At dimension six the remaining four give a transverse-traceless matrix whose trace lies in $\operatorname{span}\{1,I_3,I_4\}$. Its traceless part can only have the square-root splitting $\pm\tfrac12 s\sqrt{(1+I_4)^2-48I_3^2}$ of \cref{eq:dispersion} (SI \cref{SI-si:area}).

\begin{figure*}[t]
\centering
\includegraphics[width=\textwidth]{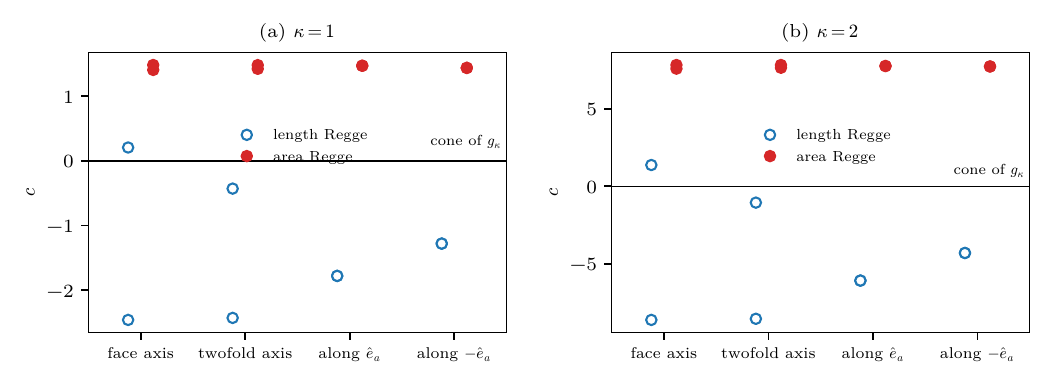}
\caption{First dispersive coefficients $c$ of $\omega/\abs q-1=c\,\abs q^2\lambda^2$ at $\kappa=1$ (a) and $\kappa=2$ (b). The coefficients are shown along the face and twofold axes for both polarizations and along the threefold axes in both senses. Open symbols: length Regge action, \cref{eq:dispersion,eq:coeffs}. Filled symbols: area Regge action, extrapolated from finite $\abs q$. They agree with the closed form \cref{eq:areadisp,eq:areacoeffs}. Points above $c=0$ lie outside the light cone of $g_\kappa$. The two panels use different vertical scales (\cref{sec:area})}\label{fig:area}
\end{figure*}

We carry out the fourth-order Schur reduction symbolically in $\mathbb Q(\kappa)[\sigma]$, with $\sigma^2=(4\kappa-1)\abs v^2$. The reduction is done at $20$ integer directions whose evaluation matrices have ranks six and seventeen. The residual vanishes identically in $\kappa$. No numerical interpolation is used. This proves the first dispersive coefficient of the Lorentzian area Regge graviton for every $\hat n\in S^2$ and every $\kappa>\tfrac12$:
\begin{equation}\label{eq:areadisp}
c^{\mathrm{A}}_\pm(\hat n)=a_0^{\mathrm{A}}-a_1^{\mathrm{A}}\,I_3+a_2^{\mathrm{A}}\,I_4\pm\tfrac12\,s^{\mathrm{A}}\,\sqrt{(1+I_4)^2-48\,I_3^2},
\end{equation}
with the exact coefficient functions
\begin{equation}\label{eq:areacoeffs}
\begin{gathered}
a_0^{\mathrm{A}}=\frac{13440\kappa^5-5968\kappa^4-452\kappa^3+356\kappa^2-10\kappa-1}{48\,(4\kappa+1)(28\kappa^2-6\kappa-1)},\qquad
a_1^{\mathrm{A}}=-\frac{\sqrt{4\kappa-1}}{4\,(4\kappa+1)},\\
a_2^{\mathrm{A}}=-\frac{240\kappa^4-188\kappa^3+20\kappa^2+2\kappa+1}{48\,(4\kappa+1)(28\kappa^2-6\kappa-1)},\qquad
s^{\mathrm{A}}=\frac{\kappa(3\kappa-1)(4\kappa-1)(5\kappa-1)}{6\,(4\kappa+1)(28\kappa^2-6\kappa-1)}.
\end{gathered}
\end{equation}
Along a face axis the eigenpolarizations are again $H_+$ (faster) and $H_\times$ (slower), with the coefficients
\begin{equation}\label{eq:areaface}
c^{\mathrm{A}}(H_\times)=\frac{240\kappa^3-68\kappa^2-4\kappa+1}{24(4\kappa+1)},\qquad
c^{\mathrm{A}}(H_+)=\frac{6720\kappa^5-2864\kappa^4-320\kappa^3+216\kappa^2-10\kappa-1}{24(4\kappa+1)(28\kappa^2-6\kappa-1)},
\end{equation}
where the factor $28\kappa^2-6\kappa-1$ cancels identically in $c^{\mathrm{A}}(H_\times)$. At $\kappa=1$, \cref{eq:areacoeffs,eq:areaface} give the face-axis coefficients $\tfrac{169}{120}\approx1.4083$ for $H_\times$ and $\tfrac{1247}{840}\approx1.4845$ for $H_+$. The twofold-axis coefficients are $1.4253$ and $1.4824$. The threefold-axis coefficients are $1.4730$ along $\hat e_a$ and $1.4397$ along $-\hat e_a$. At $\kappa=2$ the face-axis coefficients are $\tfrac{547}{72}\approx7.5972$ and $\tfrac{18611}{2376}\approx7.8329$. These values agree with the finite-$\abs q$ extrapolations of \cref{fig:area} (SI \cref{SI-si:area}). \Cref{tab:values} lists the length and area coefficients side by side. It also gives their dimension-six Standard-Model Extension coefficients from \cref{eq:sme}.

\subsection[Structural contrasts and exact full-sphere ordering]{Structural contrasts and exact full-sphere ordering} \Cref{eq:areadisp,eq:areacoeffs,eq:areaface} establish four exact contrasts between the area and length Regge actions:
\begin{enumerate}
\item \emph{Positivity and separation from the length graviton.} We set $y=2\kappa-1>0$ and use the bound $\abs{a_1^{\mathrm A}I_3}\le1/(24\sqrt6)<\tfrac1{20}$. The positivity of $c_-^{\mathrm A}$ then reduces to that of two polynomials of degree five in $y$ with positive coefficients. Therefore, $c_-^{\mathrm A}(\hat n)>0$ for every $\hat n\in S^2$ and every $\kappa>\tfrac12$ (SI \cref{SI-si:area}). As a consequence, at sufficiently small nonzero wave number both area polarizations propagate outside the light cone of $g_\kappa$ in every direction. Together with \cref{eq:coeffs}, this result shows that both area polarizations are faster than both length polarizations in every direction. The smallest gap occurs along the face axes:
\begin{equation}\label{eq:arealengthgap}
\min_{\hat n\in S^2}\bigl(c_-^{\mathrm A}(\hat n)-c_+(\hat n)\bigr)=c^{\mathrm A}(H_\times)-c(H_+)=\frac{2\kappa^2(4\kappa-1)}{4\kappa+1}>0,
\end{equation}
which equals $\tfrac65$ at $\kappa=1$ and $\tfrac{56}{9}$ at $\kappa=2$ (SI \cref{SI-si:area}).
\item \emph{Ratios of the birefringence and non-reciprocity coefficients.} Dividing \cref{eq:coeffs} by \cref{eq:areacoeffs} gives the ratios
\begin{equation}\label{eq:arearatios}
\frac{s}{s^{\mathrm{A}}}=\frac{(4\kappa+1)(28\kappa^2-6\kappa-1)}{(2\kappa-1)(4\kappa-1)},\qquad
\frac{a_1}{a_1^{\mathrm{A}}}=-(16\kappa^2-1).
\end{equation}
For $\kappa>\tfrac12$ the ratio $s/s^{\mathrm A}$ has its minimum $34.779975$ at $\kappa\approx1.090$. It equals $35$ at $\kappa=1$ and $\tfrac{297}{7}\approx42.43$ at $\kappa=2$. The ratio $\abs{a_1/a_1^{\mathrm A}}=16\kappa^2-1$ exceeds $3$. It takes the values $15$ at $\kappa=1$ and $63$ at $\kappa=2$. The non-reciprocity of the area graviton has the opposite sign wherever $I_3\neq0$.
\item \emph{Finite limits as $\kappa\to\tfrac12^+$.} The length coefficients \eqref{eq:coeffs} diverge as $(2\kappa-1)^{-1}$ when the class A triangles become null. The area coefficients \eqref{eq:areacoeffs} have finite limits, $(a_0^{\mathrm A},a_1^{\mathrm A},a_2^{\mathrm A},s^{\mathrm A})\to(\tfrac{49}{288},-\tfrac1{12},\tfrac1{288},\tfrac1{144})$. This is because the positive root of $28\kappa^2-6\kappa-1$ lies at $(3+\sqrt{37})/28\approx0.324<\tfrac12$. However, $\det(W_{\mathrm A}^{\top}K_{\mathrm A,0}W_{\mathrm A})$ vanishes as $(2\kappa-1)^2$. Therefore, the range of $k$ in which the area expansion holds near $\kappa=\tfrac12$ remains open (\cref{sec:limits}).
\item \emph{Reversal of the polarizations at small Euclidean tilt.} The tilted Euclidean hypercubic lattices of \cite{Dittrich2024} correspond to $\kappa=-2t_{\mathrm D}(1+2t_{\mathrm D})$. At $\kappa=0$ both actions have the same coefficients $(a_0,a_1,a_2,s)=(\tfrac1{48},-\tfrac i4,\tfrac1{48},0)$. As $t_{\mathrm D}\to0$, the two face-axis eigenvalues agree between the two actions through $O(t_{\mathrm D})$ when $H_+$ of one action is paired with $H_\times$ of the other. The differences are $c^{\mathrm A}(H_+)-c(H_\times)=-\tfrac{88}{3}t_{\mathrm D}^2+O(t_{\mathrm D}^3)$ and $c^{\mathrm A}(H_\times)-c(H_+)=-8t_{\mathrm D}^2+O(t_{\mathrm D}^3)$. For fixed polarizations, the face-axis splitting has opposite signs for the two actions already at linear order in the tilt:
\begin{equation}\label{eq:tiltswap}
c^{\mathrm A}(H_+)-c^{\mathrm A}(H_\times)=-\tfrac23 t_{\mathrm D}-\tfrac{92}{3}t_{\mathrm D}^2+O(t_{\mathrm D}^3),\qquad
c(H_+)-c(H_\times)=+\tfrac23 t_{\mathrm D}+\tfrac{28}{3}t_{\mathrm D}^2+O(t_{\mathrm D}^3)
\end{equation}
(SI \cref{SI-si:area}).
\end{enumerate}
The closed form was checked against the Bloch Hessian on and off the symmetry axes. The script is \texttt{area\_closed\_form.py} in Online Resource 1.

\section{Gravitational Cherenkov radiation and ultra-high-energy cosmic rays (continuum-vertex model)}\label{sec:cherenkov}

Gravitational-wave observations are discussed in \cref{sec:obsstatus}. In this section we introduce an illustrative model of matter on the same triangulation. We consider a minimally coupled massless scalar field. We prove that this field is faster than both polarizations of both the length and the area Regge gravitons, in every direction and for every $\kappa>\tfrac12$. We derive the tree-level vertex for graviton emission directly from the coupled Regge--scalar action. Within the continuum-vertex model we then obtain two conditional consequences for ultra-high-energy cosmic rays. These are the particles of the highest observed energies that reach the Earth from space. The first consequence is the gravitational Cherenkov radiation that they emit. The second is the change of their interactions with the cosmic microwave background \cite{PenziasWilson1965}. This background is the thermal radiation that fills the universe. For each estimate we state which dispersion it uses. \Cref{tab:status} collects the assumptions. The estimates belong to the classical action. They are evaluated in the rest frame of the lattice (\cref{sec:setting}). A boost of the cosmic ray relative to that frame is not included. Where radiative corrections of dimension four are present, they dominate these estimates (\cref{sec:limits}). The limits in this section are exclusion limits. They do not measure $\lambda$. The finite-element scalar has dimension-six coefficients of order one. If a hadronic constituent propagates with that dispersion, the proton bound below forces $\lambda$ far below the Planck length. Such spacings lie outside the regime in which a classical lattice is a valid description. The observation excludes scalar-like constituents with order-one dimension-six coefficients. The same conclusion has already been drawn from ultra-high-energy cosmic rays \cite{Maccione2009}. There, a dimension-six Lorentz violation with a coefficient of order one was found to have its scale well above the Planck scale. 

\subsection[Matter on the same triangulation]{Matter on the same triangulation} The gravitational action does not determine a model of matter. We consider a minimally coupled massless scalar field $\phi$. Such a field couples to gravity only through the metric. The results of this section are conditional on this choice. Quarks are fermions of spin one half. Gluons are gauge fields, which transmit the forces between quarks. Their discretizations on the same triangulation would have their own coefficients and possibly their own doublers \cite{NielsenNinomiya1981,GattringerLang2010}. Doublers are additional low-frequency modes of a discretized fermion field. The scalar field is discretized by piecewise-linear finite elements on the same triangulation \cite{ChristFriedbergLee1982,Ciarlet2002},
\begin{equation}\label{eq:feaction}
S=\tfrac12\sum_\sigma V_\sigma\,g_\kappa^{-1}(d\phi_\sigma,d\phi_\sigma),
\end{equation}
where $\phi$ is linear on every simplex $\sigma$ and $V_\sigma$ is its volume. As for the quadratic Regge action, the coefficients of this action are functions of the squared edge lengths alone. On the backgrounds $g_\kappa$ the couplings along the double and triple steps cancel exactly. The Fourier symbol per vertex is the factor by which the discretized action multiplies a plane wave of covector $k$. It equals $\sqrt{4\kappa-1}\,P(k)$ with
\begin{equation}\label{eq:ledgerscalar}
P(k)=\sum_a\bigl(2-2\cos k_a\bigr)-b\Bigl(2-2\cos\sum_ak_a\Bigr),\qquad b=\frac{\kappa}{4\kappa-1},
\end{equation}
and $k_a=k\cdot e_a$. The action connects the values of the field only along the four coordinate steps and the main diagonal. The diagonal term has the negative coefficient $-b$. As a result, $P(k)\to k^{\top}g_\kappa^{-1}k$ for small $k$, and the scalar propagates on the light cone of $g_\kappa$ at long wavelength. At order $\abs q^2\lambda^2$ it propagates with 
\begin{equation}\label{eq:scalarshift}
\omega/\abs q=1+c_s\abs q^2\lambda^2,
\end{equation}
where
\begin{equation}\label{eq:scalarcoeffs}
\begin{gathered}
c_s(\hat n)=a_0^s-a_1^s\,I_3+a_2^s\,I_4,\\
a_0^s=\frac{120\kappa^2-40\kappa+1}{48},\qquad a_1^s=-\tfrac14\sqrt{4\kappa-1},\qquad a_2^s=\tfrac1{48}.
\end{gathered}
\end{equation}
We have $\abs{I_3}\le1/(3\sqrt3)$, $a^s_2I_4>0$ and $a^s_0>\abs{a^s_1}/(3\sqrt3)$ for every $\kappa>\tfrac12$. Therefore, $c_s$ is positive in every direction, and at order $\abs q^2\lambda^2$ the scalar travels faster than the cone of $g_\kappa$. The odd coefficient of the scalar has the sign opposite to that of the graviton, $a_1>0>a_1^s$. As a consequence, along the projected coordinate steps the scalar is faster than in the opposite sense, while the graviton is slower.

 At short wavelengths the equation $P(k)=0$ has complex solutions $\omega$. The scalar field then has modes that grow exponentially, at a rate of the order of the inverse spacing. Its propagating branch ends at a band edge, at $\abs q\lambda\approx0.27$ for $\kappa=1$ (SI \cref{SI-si:bands}). Therefore, the scalar is a model of matter only at wave numbers much smaller than that of the band edge. This condition holds in the estimates below.

\subsection[Gravitational waves are slower than the scalar]{Gravitational waves are slower than the scalar} 
\begin{figure*}[t]
\centering
\includegraphics[width=\textwidth]{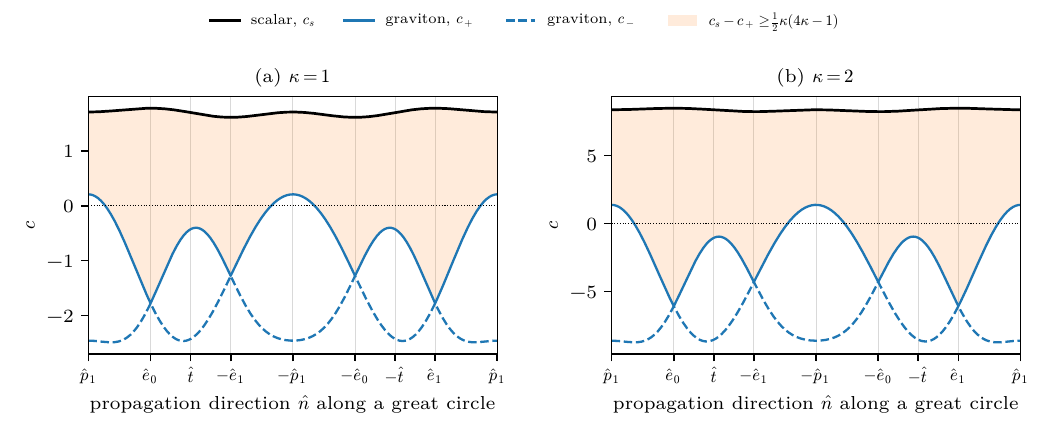}
\caption{Coefficients $c$ of $\omega/\abs q-1=c\,\abs q^2\lambda^2$ at $\kappa=1$ (a) and $\kappa=2$ (b). Shown are the two graviton polarizations, $c_\pm$ of \cref{eq:dispersion}, and the finite-element scalar, $c_s$ of \cref{eq:scalarcoeffs}. The coefficients are plotted along the great circle of propagation directions $\hat n=\cos\theta\,\hp_1+\sin\theta\,\hat t$, with $\hat t=(\hp_2+\hp_3)/\sqrt2$. This circle passes through the face axes $\pm\hp_1$, the twofold axes $\pm\hat t$ and the threefold axes $\pm\hat e_0$ and $\pm\hat e_1$. The scalar is faster than both polarizations in every direction. The gap $c_s-c_+$ (shaded) is smallest along the face axes. There it equals $\tfrac12\kappa(4\kappa-1)$, \cref{eq:gravmatter}. Points above $c=0$ lie outside the light cone of $g_\kappa$}\label{fig:scalar}
\end{figure*}

Over all directions and both polarizations, the largest value of $c_\pm-c_s$ is attained by $H_+$ along the face axes, where it equals
\begin{equation}\label{eq:gravmatter}
\max_{\hat n,\pm}\bigl(c_\pm-c_s\bigr)=-\tfrac12\,\kappa(4\kappa-1)<0.
\end{equation}
The proof is given in SI \cref{SI-app:code}. Therefore, at this order gravitational waves of both polarizations are slower than scalar waves of the same wave number. This holds in every direction and for every $\kappa>\tfrac12$, and the difference is at least $\tfrac12\kappa(4\kappa-1)\abs q^2\lambda^2$. \Cref{fig:scalar} shows the three coefficients along a great circle of directions. The radial group velocities differ by three times this amount, with the same sign. \Cref{eq:gravmatter} refers to the finite-element discretization. \Cref{sec:discdep} examines how it depends on the discretization. In \cref{sec:cherrad} it is used in the rate of gravitational Cherenkov radiation. For the area Regge action we use the closed form \eqref{eq:areadisp}--\eqref{eq:areacoeffs} and the same method. This gives $c^{\mathrm{A}}_+(\hat n)-c_s(\hat n)\le\max(E_1,E_{1/3})<0$ for every $\hat n\in S^2$ and every $\kappa>\tfrac12$ (SI \cref{SI-si:area}). The method bounds the difference by a function linear in $I_4$. This function is then evaluated at the end points $I_4=1$ and $I_4=\tfrac13$. Together with \cref{eq:arealengthgap}, this gives the ordering
\begin{equation}\label{eq:fullchain}
c_-(\hat n)\le c_+(\hat n)<c_-^{\mathrm A}(\hat n)\le c_+^{\mathrm A}(\hat n)<c_s(\hat n),\qquad c_-^{\mathrm A}(\hat n)>0,
\end{equation}
for every direction $\hat n\in S^2$ and every $\kappa>\tfrac12$.

\subsection[Dependence on the discretization]{Dependence on the discretization}\label{sec:discdep} The finite-element scalar is one member of a family of scalars that couple along the edges of the triangulation. This family has two free weights, on the double and triple steps. For $\kappa\ge\tfrac35$ positive weights make the scalar faster and preserve \cref{eq:gravmatter}. Negative weights make it slower. At $\kappa=1$ the ordering \eqref{eq:gravmatter} fails in some direction once either weight falls to about $-\tfrac12$. Once either weight falls to about $-\tfrac23$, the scalar is slower than the cone of $g_\kappa$ in every direction. In that case the limits of this section would have to be derived anew. Among these discretizations the finite-element one contains no free weight. Its couplings are fixed by the volumes and edge lengths of the simplices, in the same way as the coefficients of Regge's action. Therefore, the results of this section hold for the finite-element scalar and for the members of this family with weights in the ranges stated above (SI \cref{SI-si:matter}). They are not established for every local discretization of matter. 

\begin{table}[t]
\caption{Inputs of the limits of \cref{fig:bounds} and their status}\label{tab:status}
\centering\small
\begin{tabular}{@{}>{\raggedright\arraybackslash}p{0.40\textwidth}>{\raggedright\arraybackslash}p{0.54\textwidth}@{}}
\toprule
input & status\\
\midrule
length and area graviton dispersion, \cref{eq:dispersion,eq:coeffs,eq:areadisp,eq:areacoeffs} & derived from the Regge actions, exact in $\mathbb Q(\kappa)[\sigma]$ for every $\kappa>1/2$\\
finite-element scalar dispersion, \cref{eq:scalarcoeffs}, and the ordering in every direction, \eqref{eq:gravmatter}, \eqref{eq:arealengthgap}, \eqref{eq:fullchain} & derived, exact for every $\kappa>1/2$\\
finite-element scalar as the model of the hadronic constituents & assumption\\
bare stress-tensor coupling and continuum-vertex rate \eqref{eq:cherbound}--\eqref{eq:cherrate} & tree level, leading order in $\lambda p$; bare coupling derived from the coupled Regge--scalar action. At the order kept, $\mathcal V_\varepsilon$ is the collinear value and carries no azimuth, so the cross term averages to zero and the lower bound holds at that order (SI \cref{SI-si:cherkin}). The discrete lattice Ward identity is open, so numerical limits are for the continuum-vertex model (\cref{sec:cherrad}, SI \cref{SI-si:cherkin})\\
parton factors $\sum_if_i^3$ and $\sum_if_i^8$ of protons and nuclei & order-of-magnitude estimate\\
energy $E=10^{20}$\,eV and distance $L=1$\,Mpc & reference values of the Cherenkov limit\\
composition of the flux & measured \cite{Auger2022LIV}, or purely protonic \cite{Maccione2009}\\
limits on $\delta_{\mathrm{had},2}$ and $\eta_p$ & external \cite{Auger2022LIV,Maccione2009}. The fit of \cite{Auger2022LIV} has a deviance of about $300$ for $110$ data points and does not describe the spectrum and the depth of shower maximum\\
absence of Lorentz-violating terms of dimension four & assumed. It is not provided by the classical action\\
\botrule
\end{tabular}
\end{table}

\subsection[Gravitational Cherenkov radiation]{Gravitational Cherenkov radiation}\label{sec:cherrad} A particle that is faster than the gravitational waves of the same wave number can emit gravitons. In the same way, a charge faster than light in a medium emits photons \cite{Cherenkov1937}. This emission is called gravitational Cherenkov radiation. It has been used to constrain a speed of gravity below that of light \cite{MooreNelson2001,ElliottMooreStoica2005,KiyotaYamamoto2015,Artola2024}. In those studies the difference of the two speeds is a free parameter. On the lattice this difference is predicted by \cref{eq:gravmatter}, and it grows as the square of the energy. We use units with $c=1$, so that mass and momentum are measured in the same units. We consider a particle of mass $m$ and momentum $p\gg m$ whose dispersion relation is that of the scalar field. Such a particle can emit gravitons of every energy up to its own. Its mass lowers its speed by the relative amount $m^2/(2p^2)$ \cite{LandauLifshitz1975}. This amount falls with the momentum. The lattice raises the speed by an amount that grows as $\lambda^2p^2$. Emission requires that the particle remain faster than the graviton. This condition holds at the energies and spacings of the limits below (SI \cref{SI-si:matter}).

In order to connect the lattice directly to the emission rate, we form the coupled action $S_{\mathrm{phys}}=(8\pi G)^{-1}S_{\mathrm{Regge}}(\ell)-S_\phi(\ell,\phi)$. It is obtained by replacing $g_\kappa$ in \eqref{eq:feaction} with the piecewise-constant metric $g_\sigma(\ell)$ of each simplex. This metric is fixed by the fluctuating squared edge lengths $\ell=\ell^\kappa+u$. The minus sign gives the kinetic terms of both fields the same sign in the signature $(-+++)$ (SI \cref{SI-si:cherkin}). We expand $u=\sqrt{32\pi G}\,V(h)+Wz$ with $V(h)_d=d^{\top}hd$. This expansion gives canonical quadratic forms for both fields. The tree-level emission amplitude $\phi(p)\to\phi(p')+h(k)$, with $p'=p-k$, then has three exact properties. (i) The metric variation of $-S_\phi$ is summed over the $24$ Kuhn simplices of a unit cell. Per unit physical volume it equals $+\tfrac12\sqrt{32\pi G}\,h_{\mu\nu}T^{\mu\nu}_\phi(p,p')$, identically for every $\kappa>\tfrac12$. This is the continuum stress-tensor vertex of linearized general relativity, with amplitude $\sqrt{32\pi G}\,\varepsilon_{ij}p^ip^j$. (ii) Under the simultaneous reversal $(p,p',k)\mapsto(-p,-p',-k)$ the coupled vertex is real and even. Therefore, it has no corrections of odd order in $\lambda p$ and $\lambda k$. (iii) On a physical graviton eigenmode of $K(k)$, Schur elimination gives $Wz=-W(W^{\top}K_0W)^{-1}W^{\top}K_2(k)\sqrt{32\pi G}\,V(h)+O((k\lambda)^4h)$. This term adds to the vertex at order $\sqrt{G}\,\lambda^2 p^4$. The Cherenkov emission angle satisfies $\vartheta^2=O(\lambda^2 p^2)$. Hence the continuum transverse-traceless contraction is $\varepsilon_{ij}p^ip^j=O(p^2\vartheta^2)=O(\lambda^2 p^4)$. As a result, it enters at the same order in $\lambda p$ as the collinear lattice correction. For any smoothly chosen normalized polarization $\varepsilon$ of the outgoing graviton,
\begin{equation}\label{eq:latamp}
\mathcal M_{\mathrm{lat}}(p\to p'+k,\varepsilon)=\sqrt{32\pi G}\,\Bigl[\varepsilon_{ij}p^ip^j+\lambda^2 p^4\,\mathcal V_\varepsilon(x,\hat n)\Bigr]\bigl[1+O(\lambda^2p^2)\bigr],
\end{equation}
where $\mathcal V_\varepsilon(x,\hat n)$ is real and vanishes on the threefold axes (SI \cref{SI-si:cherkin}). The continuum term varies as $\varepsilon_{ij}p^ip^j=\frac{p^2\vartheta_\varepsilon^2}{\sqrt2}\cos2(\varphi-\varphi_\varepsilon)$. At tree level and to leading order in $\lambda p$, the continuum-vertex model gives the rate
\begin{equation}\label{eq:cherbound}
\frac{dE}{dt}=-4\,(\mathcal I+\mathcal I_{\mathcal V})\,G\lambda^4E^8 \le -4\,\mathcal I\,G\lambda^4E^8,
\qquad
\mathcal I_{\mathcal V}=\tfrac12\sum_\varepsilon\int_0^1 x\,\abs{\mathcal V_\varepsilon(x,\hat n)}^2\,dx\ge0,
\end{equation}
where the continuum-vertex coefficient is
\begin{equation}\label{eq:cherrate}
\mathcal I=\frac{3c_s^2}{10}+\frac{3c_s}{70}\bigl\langle c_s-c_\pm\bigr\rangle+\frac1{168}\bigl\langle(c_s-c_\pm)^2\bigr\rangle,
\end{equation}
in units $\hbar=c=1$. Here $\langle\cdot\rangle$ denotes the average over the two polarizations along the direction of the particle. \Cref{eq:cherbound} writes the continuum-vertex rate $-4\,\mathcal I\,G\lambda^4E^8$. The cross term averages to zero at the order kept. The reason is that $\mathcal V_\varepsilon$ is the value of the correction on the collinear ray, where the emission direction is fixed. A smooth azimuthal dependence begins at order $\vartheta=O(\lambda p)$ (SI \cref{SI-si:cherkin}). The scripts do not evaluate $\mathcal V_\varepsilon$ off that ray. An amplitude that does not depend on the choice of gauge representative still requires a proof of the discrete Bianchi or Ward identity for the finite-element vertex, mode by mode (\cref{sec:limits}, SI \cref{SI-si:cherkin}). Therefore, the upper limits on $\lambda$ derived below from \cref{eq:cherrate} are limits for the continuum-vertex model. At $\kappa=1$, $\mathcal I$ lies between $1.03$ and $1.29$, depending on the direction. Most of the rate comes from the scalar alone. Along the face axes at $\kappa=1$, the term $3c_s^2/10$ contributes about $0.87$ of $\mathcal I\approx1.14$. This term does not involve the graviton dispersion. The terms that involve the graviton dispersion contribute the remaining quarter. The minimum of $\mathcal I$ over all directions and all $\kappa>\tfrac12$ is $0.056$, at $\kappa\approx0.55$. The loss grows as $E^8$. As a consequence, a particle that has travelled the distance $L$ arrives with an energy below $(28\,\mathcal I\,G\lambda^4L)^{-1/7}$, whatever its initial energy. Therefore, the observation of a particle of energy $E$ from the distance $L$ requires
\begin{equation}\label{eq:cherlimit}
\Bigl(\frac{\lambda}{\ell_{\mathrm P}}\Bigr)^4<\Bigl[28\,\mathcal I\,\frac{L}{\ell_{\mathrm P}}\Bigl(\frac{E}{E_{\mathrm P}}\Bigr)^7\Bigr]^{-1},\qquad \ell_{\mathrm P}=\sqrt{G\hbar/c^3},\quad E_{\mathrm P}=\sqrt{\hbar c^5/G}.
\end{equation}
We take the conservative reference values $E=10^{20}$\,eV and $L=1$\,Mpc \cite{Auger2017,TA2023}. The observation of an elementary particle with the dispersion relation of the scalar field then requires $\lambda<0.3\,\ell_{\mathrm P}$ at $\kappa=1$. The most permissive upper limit on the family is $\lambda<0.6\,\ell_{\mathrm P}$. It is reached at $\kappa\approx0.55$, where $\mathcal I$ is smallest. The limit depends only weakly on the distance, as $L^{-1/4}$. The kinematics of the emission, the derivation of \cref{eq:cherrate} and its approximations, the units and the normalization of the coupling are given in SI \cref{SI-si:matter}.

\subsection[Protons and nuclei]{Protons and nuclei}\label{sec:protons} Protons and nuclei are composite. Their partons are the quarks and gluons of which they consist \cite{Feynman1969,PDG2024}. If the partons have the dispersion relation of the scalar field, the coefficient $c_s$ of a proton is smaller by the factor $\sum_if_i^3$. Here $f_i$ are the momentum fractions of the partons. This factor equals $\tfrac19$ for three valence quarks, each with one third of the momentum. The valence quarks determine the quantum numbers of the proton. The emission of gravitons is not coherent over the proton. Therefore, each parton radiates as a free particle, and the rate \eqref{eq:cherrate} is multiplied by $\sum_if_i^8$. For three valence quarks this factor is $3^{-7}$. As a result, the limit for protons is weaker by the factor $3^{7/4}\approx7$. It becomes $\lambda<2\,\ell_{\mathrm P}$ at $\kappa=1$ and $\lambda<4\,\ell_{\mathrm P}$ at the most permissive background. For a nucleus of mass number $\mathcal A$ the factor is $(3\mathcal A)^{7/4}$. This gives about $20$ to $50\,\ell_{\mathrm P}$ for helium and about $2400$ to $4700\,\ell_{\mathrm P}$ for iron. The measured composition becomes heavier above about $10^{18.2}$\,eV, where the fitted fraction of protons is largest \cite{Auger2014,Auger2026Xmax}. A hadron is a particle made of quarks and gluons, such as the proton. The treatment of a hadron as the sum of its partons follows \cite{GagnonMoore2004}. The incoherent emission is our estimate. The proton and nuclear limits are order-of-magnitude estimates (SI \cref{SI-si:matter}).

\subsection[Propagation of the cosmic rays themselves]{Propagation of the cosmic rays themselves}\label{sec:cosmicprop} 
\begin{figure}[t]
\centering
\includegraphics[width=0.78\textwidth]{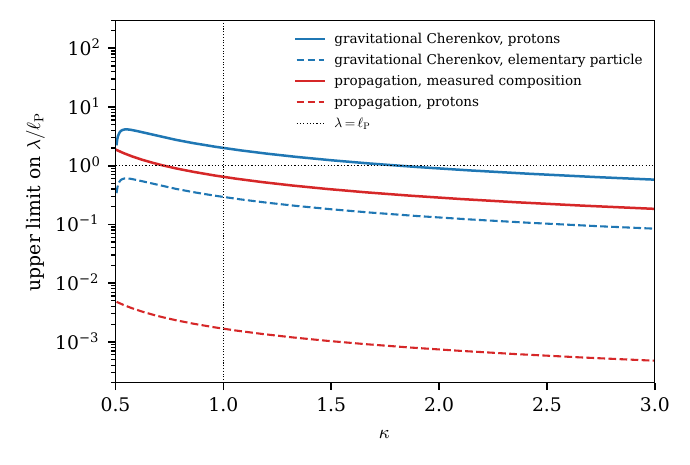}
\caption{Estimates of the spacing $\lambda$, in Planck lengths, as functions of $\kappa$. The hadronic constituents of matter are assumed to have the dispersion relation of the finite-element scalar of \cref{eq:ledgerscalar}. The curves are conditional on \cref{tab:status}. Blue: gravitational Cherenkov radiation, \cref{eq:cherlimit}, for $E=10^{20}$\,eV and $L=1$\,Mpc, for protons (solid) and for an elementary particle (dashed). Red: propagation of the cosmic rays, from the limit on $\delta_{\mathrm{had},2}$ for the measured composition \cite{Auger2022LIV} (solid) and on $\eta_p$ for a purely protonic flux \cite{Maccione2009} (dashed). In each case $c_s$ and $\mathcal I$ take their smallest value over the directions. This choice gives the weakest limit. The curves exclude scalar-like constituents with order-one dimension-six coefficients. They are not a measurement of $\lambda$. Spacings below a curve satisfy the corresponding estimate. The symbol $\lambda$ is the coordinate unit of the lattice}\label{fig:bounds}
\end{figure}

On the lattice the dispersion relation of matter contains the term $c_s\abs q^2\lambda^2$. The interactions of the cosmic rays with the cosmic microwave background depend on this term directly. These are the creation of pions by protons \cite{Greisen1966,ZatsepinKuzmin1966} and the break-up of nuclei by photons \cite{Stecker1969}. This comparison uses the scalar dispersion. The graviton dispersion \cref{eq:dispersion} does not enter. For the measured composition, the Pierre Auger Collaboration gives an estimated upper limit on the coefficient $\delta_{\mathrm{had},2}$ \cite{Auger2022LIV}. This coefficient belongs to a term $\delta_{\mathrm{had},2}E^4$ in the dispersion of a nucleon. The authors note that the fit has a deviance of about $300$ for $110$ data points and $9$ free parameters. Thus, the fitted model does not describe the measured spectrum and composition. The limit on $\delta_{\mathrm{had},2}$ is estimated from the fitted $\delta_{\mathrm{had},0}$ by rigidity scaling with $Z=1$ \cite[Eq.~(6.4)]{Auger2022LIV}. Auger sets $\delta_\pi=2\delta_p$. The parton fractions used here give $\eta_\pi=\tfrac94\eta_p$ (SI \cref{SI-si:propagation}). This replacement changes the limit on $\lambda$ by $\sqrt{9/8}$. On the lattice 
\begin{equation}\label{eq:deltahad}
\delta_{\mathrm{had},2}=2c_s\lambda^2\sum_if_i^3
\end{equation}
is positive. This is the sign that their analysis assumes. The limit then requires $\lambda<0.65\,\ell_{\mathrm P}$ at $\kappa=1$. The most permissive upper limit on the family is $\lambda<2\,\ell_{\mathrm P}$. Bounds that do not rely on the mass composition have also been derived from fluctuations of the number of muons in air showers \cite{Auger2026Muon}. We have not converted them into limits on $\lambda$. For a purely protonic flux we use the limit of \cite{Maccione2009} on the corresponding coefficient. This coefficient is called $\eta_p$ there. The limit requires $\lambda$ below about a six-hundredth of the Planck length at $\kappa=1$. The most permissive upper limit on the family is about a two-hundredth of the Planck length. Thus, the propagation of the cosmic rays gives a smaller upper limit on $\lambda$ than their gravitational Cherenkov radiation. If the particles of the highest energies are protons, it is smaller by a factor of about a thousand. \Cref{fig:bounds} shows these limits as functions of $\kappa$. SI \cref{SI-si:matter} gives the conventions and the conversions. Photons and leptons would require their own discretizations. These are not considered here.

\subsection[Resulting estimates of the spacing]{Resulting estimates of the spacing} The estimates of \cref{sec:cherrad,sec:protons,sec:cosmicprop} are collected in \cref{fig:bounds}, under the assumptions of \cref{tab:status}. At $\kappa=1$ a spacing of one Planck length lies above the propagation estimate and below the Cherenkov estimate for protons. A spacing much smaller than the Planck length lies outside the regime in which a classical lattice is expected to be valid. This is because quantum fluctuations of the geometry are expected to be of the order of the lengths themselves \cite{Hossenfelder2013}. Read this way, \cref{fig:bounds} does not measure $\lambda$. The propagation curve for protons lies below the Planck length for every $\kappa$ in the figure. This is the regime just named. The curve excludes a scalar-like constituent whose dimension-six coefficient is of order one. The emission of gauge bosons such as photons and gluons by the same constituents is expected to give still stronger bounds (SI \cref{SI-si:channels}). Its calculation requires discretizations of fermions and gauge fields. These discretizations are not constructed here.


\section{Discussion}\label{sec:discussion}

In this section we discuss the reach of gravitational-wave observations, including the comparison with light. We also discuss the signature of \cref{eq:dispersion}. Then we separate the features fixed by symmetry from those that are only allowed. Finally, we discuss the relevance for simplicial quantum gravity and list what remains open. The comparison with the area Regge action is given in \cref{sec:area}. The answers are summarized in \cref{sec:conclusions}.

\subsection[Observational status]{Observational status}\label{sec:obsstatus}

The correction of \cref{eq:dispersion} is of relative size $(\omega\lambda)^2$. This is the square of the ratio of the spacing to the reduced wavelength. The reduced wavelength is the wavelength divided by $2\pi$. At $100$\,Hz the reduced wavelength is about $500$\,km. Therefore, a spacing of the order of the Planck length lies beyond existing detectors (\cref{sec:intro}). The GW150914 signal bounds the dimension-six birefringent combination of \cref{eq:sme} \cite[Eq.~(10)]{KosteleckyMewes2016}. On the lattice this combination is at most $s\lambda^2$, with $s=\tfrac43$ at $\kappa=1$. As a result, the bound excludes only spacings larger than about a tenth of a millimetre (SI \cref{SI-si:sme}). In amplitude birefringence one circular polarization is amplified and the other is damped. The lattice has no circular birefringence at this order (\cref{sec:properties}). Therefore, searches for amplitude birefringence \cite{Okounkova2022} do not constrain it. The arrival of GW170817 together with the gamma rays compares the speed of gravity with the speed of light (\cref{sec:intro}). Photons are not discretized. If photons travel on the cone of $g_\kappa$ (\cref{sec:properties}), the two speeds agree to within about the ratio of the two-second window to the travel time of about $130$ million years. This holds up to the unknown delay between the two emissions. The arrival is fixed by the group velocity, whose leading correction is $3c\,\abs q^2\lambda^2$ (\cref{sec:properties}). We consider frequencies near $100$\,Hz, where the reduced wavelength is about $500$\,km. At these frequencies that ratio corresponds to a spacing of the order of a centimetre. A spacing of the order of the Planck length lies far below that scale. The conditional estimates of \cref{sec:cherenkov} are estimates for a scalar model of matter, under \cref{tab:status}. For each estimate, that section states which dispersion it uses.

\subsection[Signature of the lattice]{Signature of the lattice}\label{sec:signature}

The lattice has a signature of its own in the coefficients of the Standard-Model Extension, \cref{eq:sme}. On the backgrounds $g_\kappa$ this triangulation populates the odd harmonic $j=3$ and the birefringent harmonics $j=4$, at the same order. Preferred-frame theories behave differently. These theories have a distinguished state of rest. Examples studied for gravitational waves are Ho\v{r}ava--Lifshitz and Einstein--aether gravity. They are isotropic in their preferred frame and populate only the coefficients with $j=0$ \cite{Horava2009,BlasPujolasSibiryakov2010,JacobsonMattingly2001}. Parity violation is a difference between a process and its mirror image. In the continuum, as in Chern--Simons gravity, parity violation produces circular birefringence \cite{AlexanderYunes2009,Okounkova2022}. It does not produce linear birefringence. The combination produced by this lattice consists of an odd $j=3$ term together with linear $j=4$ birefringence. Therefore, this combination is distinctive among these theories.

\subsection[Generic and specific features]{Generic and specific features}\label{sec:generic}

Two features of \cref{eq:dispersion} are fixed by the symmetries already used in \cref{sec:intro,sec:properties}. They hold on any regular Lorentzian lattice of simplices with those symmetries. First, the reversal of all coordinates puts the first correction at relative order $(k\lambda)^2$. Second, the circular birefringence vanishes when that reversal is a symmetry and the action is real (\cref{sec:properties}). Two further features are allowed by those symmetries and occur on this lattice. The absence of spatial inversion allows a term odd in the direction of propagation. A symmetry that leaves the two polarizations independent allows a linear birefringence. On this lattice the birefringence persists on the less symmetric flat backgrounds (SI \cref{SI-sec:strained}).

The method by which \cref{eq:dispersion} is derived uses only the periodicity of the lattice. It consists of the Bloch Hessian, the elimination of the non-metric directions and the perturbation theory on the light cone (\cref{sec:setting,sec:dispersion}). We carry out these steps here for the Kuhn triangulation, including the less symmetric flat backgrounds of SI \cref{SI-sec:strained}. Their application to another regular triangulation is left for future work. In this paper we compute the coefficients of the Kuhn triangulation.

The coefficients themselves are not fixed by the symmetry. The values in \cref{eq:coeffs} and the harmonics populated in \cref{eq:sme} belong to the backgrounds $g_\kappa$ and to this triangulation. A generic constant metric breaks $T_d$ and populates further coefficients (SI \cref{SI-sec:strained}). One further feature is specific to the hypercubic lattice. There the birefringence vanishes at the Euclidean value $\kappa=0$ (SI \cref{SI-si:euclid}). A wider survey of discrete models and of the observational searches is given in SI \cref{SI-si:related}.

\subsection[Relevance for simplicial quantum gravity]{Relevance for simplicial quantum gravity}\label{sec:sqg}

\Cref{eq:dispersion,eq:coeffs} and \cref{eq:areadisp,eq:areacoeffs} are exact benchmarks, valid in every direction. Numerical studies of the Lorentzian length and area Regge actions can be checked against them. So far, numerical studies of Lorentzian Regge calculus address cosmology \cite{JercherSteinhaus2024} and, in two dimensions, the path sum \cite{Ito2026}. The path sum is the sum over geometries that defines the quantum theory. A comparison with Lorentzian effective spin foams uses the area Regge action. In those spin foams the semiclassical amplitude is determined by the area Regge action \cite{AsanteDittrichPaduaArguelles2021,AsanteDittrichPaduaArguelles2023}. This is the amplitude in the regime in which quantum effects are small. On Euclidean hypercubic lattices the graviton of that action differs from the graviton of the length action beyond the long-wavelength limit \cite{Dittrich2024,DittrichKogios2023,BorissovaDittrich2023}. \Cref{sec:area} gives this comparison in closed form for every direction and every Lorentzian background $\kappa>\tfrac12$. It shows that the area action has no pole at $\kappa=\tfrac12$. It also shows that the face-axis splitting of fixed polarizations has opposite signs for the two actions already at linear order in the Euclidean tilt. The divergence of the length coefficients as the class A triangles become null is discussed in \cref{sec:properties}.

\subsection[Limitations and open problems]{Limitations and open problems}\label{sec:limits}

The analysis has two limits of principle. The first is the expansion. The analysis is classical. The closed forms of \cref{sec:dispersion,sec:area} hold to relative order $(k\lambda)^2$. The second is the quantum theory. Radiative corrections are the loop corrections of the quantum theory. They can turn the Lorentz violation at the cutoff into Lorentz-violating terms of dimension four unless a symmetry forbids them \cite{Collins2004,Polchinski2012,AnberDonoghue2011,BednikPujolasSibiryakov2013}. The cutoff is the shortest wavelength of the lattice. If the interactions respect the reversal $x\mapsto-x$, this reversal excludes the terms of dimension five. However, no symmetry of the Kuhn lattice excludes those of dimension four. Therefore, the equality of the speeds of gravity and matter at long wavelength is a property of the classical action alone. Without a mechanism that suppresses the dimension-four terms, they would dominate the dimension-six effects computed here. In that case the estimates of \cref{sec:cherenkov} would not be the leading constraints. A radiatively generated difference between the two speeds is of dimension four. Hence it is independent of the energy. Wherever it is comparable with the terms of order $\lambda^2p^2$, it suppresses or enhances the emission, depending on its sign and size. Thus, the estimates of $\lambda$ in \cref{sec:cherenkov} hold for the classical lattice.

Several questions remain open on the Kuhn triangulation. The bare tree-level stress-tensor vertex is derived from the coupled Regge--scalar action (\cref{sec:cherrad}). The lower bound \eqref{eq:cherbound} holds at the order kept, by the collinear argument of SI \cref{SI-si:cherkin}. However, an emission amplitude that does not depend on the gauge representative requires the discrete coupled Bianchi or Ward identity $\Gamma_{\phi\phi u}\Gamma(k)\xi=F_\xi(p,p')P(p)-F'_\xi(p,p')P(p')$, mode by mode. Alternatively, the amplitude can be evaluated with all three legs on the lattice shell. The reason is that an uncoupled continuum stress tensor need not be orthogonal to the null space of the lattice Hessian. Until then, the numerical bounds of \cref{sec:cherenkov} are limits for the continuum-vertex model. Discretizations of fermions and gauge fields on the same triangulation also remain to be constructed (SI \cref{SI-si:cherkin,SI-si:channels}). For the area Regge action the coefficients \eqref{eq:areacoeffs} have finite limits as $\kappa\to\tfrac12^+$. The determinant $\det(W_{\mathrm A}^{\top}K_{\mathrm A,0}W_{\mathrm A})$ vanishes there. Therefore, the range of small $k$ in which the area expansion holds near $\kappa=\tfrac12$ is open. At finite wavelength the frequencies are known only numerically, along the face and threefold axes at $\kappa=1$ and $\kappa=2$ (SI \cref{SI-si:bands}). The band edge and the complex frequencies of the finite-element scalar (\cref{sec:cherenkov}) limit the use of the Kuhn lattice as a model of spacetime to wavelengths much longer than the spacing. A systematic analysis of the spectrum over the whole Brillouin zone has not been carried out on the Kuhn triangulation. The same holds for the zone-corner modes at $\kappa=1$ (SI \cref{SI-sec:corners}). The backgrounds $\tfrac14<\kappa\le\tfrac12$ have not been examined in the length Regge formulation. Their hinges include null and spacelike triangles. Finally, the Kuhn field equations admit every background $\kappa>\tfrac12$ and do not select $\kappa$. A separate question for future work is whether four-dimensional lattices of higher symmetry, such as the $24$-cell honeycomb $D_4^*$, remove the birefringence or the zero modes at the corners of the Brillouin zone for a Lorentzian simplicial Regge action.

\section{Conclusions}\label{sec:conclusions}

In this paper we asked what the first correction to the speed of a gravitational wave is, at relative order $(k\lambda)^2$, on a regular Lorentzian simplicial lattice. We also asked whether observations limit its spacing. For Lorentzian Regge calculus on the Kuhn lattice we obtain the following answers.

(i) \emph{Length and area Regge gravitons in closed form.} Both the length and area Regge gravitons propagate on the light cone of $g_\kappa$ at long wavelength. On the face axes the two length-Regge coefficients have opposite signs, $c(H_+)>0$ and $c(H_\times)<0$ (\cref{eq:faceaxis}). Thus, $H_+$ lies outside the cone of $g_\kappa$ and $H_\times$ lies inside it. The first dispersive corrections of both gravitons at relative order $(k\lambda)^2$ are proved symbolically in closed form for every direction and every $\kappa>\tfrac12$ (\cref{eq:dispersion,eq:coeffs,eq:areadisp,eq:areacoeffs}). Both have the four-parameter tetrahedral form that the symmetry of the Weyl tensor requires. The first coefficient ratio is $s/s^{\mathrm{A}}=(4\kappa+1)(28\kappa^2-6\kappa-1)/[(2\kappa-1)(4\kappa-1)]$. It equals $35$ at $\kappa=1$ and has the minimum $\approx34.78$. The second ratio is $a_1/a_1^{\mathrm{A}}=-(16\kappa^2-1)$, which equals $-15$ at $\kappa=1$. The area coefficients stay finite as $\kappa\to\tfrac12^+$, where the length coefficients diverge. The area graviton satisfies $c_-^{\mathrm A}(\hat n)>0$ in every direction. It is faster than the length graviton by at least $2\kappa^2(4\kappa-1)/(4\kappa+1)$. Its face-axis splitting of fixed polarizations has the opposite sign to that of the length action at linear order in the Euclidean tilt.

(ii) \emph{Matter, Cherenkov radiation and observational reach.} In every direction and for every $\kappa>\tfrac12$, the finite-element massless scalar is faster than both gravitons, $c_\pm(\hat n)<c^{\mathrm A}_\pm(\hat n)<c_s(\hat n)$ (\cref{eq:gravmatter,eq:arealengthgap,eq:fullchain}). Variation of the coupled Regge--scalar action directly reproduces the continuum stress-tensor coupling. The discrete Ward identity remains open (\cref{sec:limits}). Therefore, the numerical upper limits on $\lambda$ in \cref{sec:cherenkov} are limits for the continuum-vertex model. Gravitational-wave data alone exclude only macroscopic spacings. The birefringence bound of GW150914 excludes spacings above about $0.1$\,mm. If photons travel on the cone of $g_\kappa$, GW170817 excludes spacings above about $1$\,cm. Under the classical assumptions of \cref{tab:status}, the propagation of ultra-high-energy cosmic rays and gravitational Cherenkov radiation limit the spacing of the Kuhn lattice to about the Planck length. The Auger propagation limit gives $\lambda<0.65\,\ell_{\mathrm P}$ at $\kappa=1$. Radiative corrections of dimension four, where they arise, dominate these dimension-six estimates (\cref{sec:limits}).

The perturbative method of \cref{sec:generic} is carried out here for the Kuhn triangulation. Its application to other regular simplicial triangulations is left for future work. The remaining open questions on the Kuhn lattice are summarized in \cref{sec:limits}.

\backmatter

\bmhead{Supplementary information}
The supplementary information (SI) contains the notation, the hinge classes, the derivations and computational methods, further properties of the lattice graviton, the coupled Regge--scalar Cherenkov derivation, the exact symbolic proof of the area Regge dispersion, and related work. Online Resource 1 (\texttt{ESM\_1.zip}) contains the Python code that reproduces the computer-assisted checks listed in SI \cref{SI-app:code}, together with its output (see SI \cref{SI-app:code}).

\section*{Statements and Declarations}

\paragraph{Funding} No funding was received for conducting this study.

\paragraph{Competing interests} The authors have no competing interests to declare that are relevant to the content of this article.

\paragraph{Ethics approval and consent to participate} Not applicable.

\paragraph{Consent for publication} Not applicable.

\paragraph{Data availability} No external datasets were analysed. The observational limits used in Section~\ref{sec:cherenkov} are taken from the cited publications, and all other numbers reported are derived in the text or computed by the code of Online Resource 1, described in SI \cref{SI-app:code}.

\paragraph{Materials availability} Not applicable.

\paragraph{Code availability} The code is provided as Online Resource 1 with this submission. A README file lists each script, the statement of the article that it checks and its output.

\subsection*{Author Contributions}
\textbf{Jonathan Washburn:} Conceptualization, Methodology, Formal analysis, Software, Investigation, Writing -- original draft, Writing -- review \& editing.
\textbf{Elshad Allahyarov:} Investigation, Validation, Writing -- review \& editing, Project administration (journal correspondence).
Both authors reviewed and approved the final manuscript.



\end{document}


\title[Supplementary information]{Supplementary information for ``Birefringent gravitons in Lorentzian Regge calculus on the Kuhn lattice''}

\author[1]{\fnm{Jonathan} \sur{Washburn}\,\orcidlinkc{0009-0001-8868-7497}}

\author*[1,2,3,4]{\fnm{Elshad} \sur{Allahyarov}\,\orcidlinkc{0000-0001-7212-4713}}\email{elshad.allakhyarov@case.edu}

\affil[1]{\orgname{Recognition Physics Institute}, \orgaddress{\city{Austin}, \state{Texas} \postcode{78701}, \country{USA}}}

\affil[2]{\orgdiv{Department of Physics}, \orgname{Case Western Reserve University}, \orgaddress{\city{Cleveland}, \state{Ohio}, \country{USA}}}

\affil[3]{\orgdiv{Institut f\"ur Theoretische Physik II: Weiche Materie}, \orgname{Heinrich-Heine-Universit\"at D\"usseldorf}, \orgaddress{\street{Universit\"atsstra{\ss}e~1}, \postcode{40225} \city{D\"usseldorf}, \country{Germany}}}

\affil[4]{\orgdiv{Theoretical Department}, \orgname{Joint Institute for High Temperatures, Russian Academy of Sciences (IVTAN)}, \orgaddress{\street{13/19 Izhorskaya Street}, \city{Moscow} \postcode{125412}, \country{Russia}}}

\abstract{This supplementary information (SI) accompanies the article. First, we give the notation and the hinge classes. Second, we discuss technical properties of the lattice and of the perturbation theory, and further properties of the lattice graviton. Third, we derive the emission of gravitons by matter in the coupled Regge and scalar theory, and the limits that follow from it. We also give the exact symbolic proof of the dispersion relation of the area Regge action and of the orderings of the coefficients in every direction. Finally, we describe the computational methods and related work. Sections, equations, figures and tables numbered without the prefix S refer to the article.}

\maketitle

\renewcommand{\thesection}{S\arabic{section}}\renewcommand{\theequation}{S\arabic{equation}}\renewcommand{\thefigure}{S\arabic{figure}}\renewcommand{\thetable}{S\arabic{table}}
\setcounter{section}{0}\setcounter{equation}{0}\setcounter{figure}{0}\setcounter{table}{0}


 \section{Nomenclature}\label{app:nomenclature}

The table lists the symbols of the article and of this supplementary information, with the equation or section in which each is defined.

{\small
\renewcommand{\arraystretch}{1.15}
\begin{longtable}{@{}>{\raggedright\arraybackslash}p{0.2\textwidth}>{\raggedright\arraybackslash}p{0.58\textwidth}>{\raggedright\arraybackslash}p{0.14\textwidth}@{}}
\toprule
Symbol & Meaning & Where\\
\midrule
\endfirsthead
\toprule
Symbol & Meaning & Where\\
\midrule
\endhead
\bottomrule
\endfoot
$d$, $n_d$ & step of an edge, $d\in\{0,1\}^4\setminus\{0\}$; its number of unit steps & \cref{M-sec:setting}\\
$\one$, $e_a$ & $(1,1,1,1)$, time direction; coordinate unit vectors & \eqref{M-eq:flat}\\
$\kappa$, $g_\kappa$, $\ell^\kappa$ & background parameter; flat metric $I-\kappa\one\one^{\top}$; flat squared lengths & \eqref{M-eq:flat}\\
$\lambda$ & lattice spacing & \eqref{M-eq:restframe}\\
$k$, $\omega$, $q$ & covector; frequency in the lattice rest frame; spatial wave covector & \eqref{M-eq:restframe}\\
$\hp_a$, $\hat e_a$ & face frame of $\one^\perp$; projected coordinate steps & \cref{M-sec:setting}\\
$\hat n$, $\hat n_a$ & propagation direction $-\hat q$; its face-frame components & \cref{M-sec:method}\\
$\mathcal G$, $T_d$ & lattice group; tetrahedral group & \cref{M-sec:setting}\\
$\tau$, $\sigma$, $\theta_{\tau,\sigma}$ & hinge (triangle); four-simplex; dihedral angle & \eqref{M-eq:hingeaction}\\
$A_\tau$, $\delta_\tau$, $a_c$ & area; deficit angle; flat area of hinge class $c$ & \eqref{M-eq:hingeaction}\\
$\varphi$, $S_\varphi$, $S_{\mathrm R}$ & hinge weight; hinge action; Regge action & \eqref{M-eq:hingeaction}\\
A, B, C, D & hinge classes of types $(1,1,2)$; $(1,2,3),(2,1,3)$; $(1,3,4),(3,1,4)$; $(2,2,4)$ & \cref{M-sec:setting}\\
$p_{0c}$, $p_{1c}$ & the numbers $\varphi(a_c)/a_c$, $\varphi'(a_c)$ & \eqref{M-eq:second}\\
$u$, $U$, $K(k)$ & edge field; Bloch amplitude; Bloch Hessian & \cref{M-sec:setting}\\
$\Gamma(k)\Xi$ & edge field of a vertex displacement & \cref{M-sec:setting}\\
$V(h)$, $W$ & metric vector of the strain $h$; complement of the metric vectors & \eqref{M-eq:schur}\\
$Q$, $Q_0$, $Q_2$, $Q_4$ & effective form of the metric strains; its terms of degree 0, 2 and 4 in $k$ & \eqref{M-eq:schur}\\
$\FP_{g_\kappa}$ & Fierz--Pauli form of $g_\kappa$ & \eqref{M-eq:leading}\\
$H$, $H_+$, $H_\times$ & symmetric strain, transverse-traceless on the polarizations; face-diagonal and off-diagonal polarizations & \cref{M-sec:properties}\\
$M_{ab}$, $\mu_\pm$ & quartic form on the polarizations; its eigenvalues & \eqref{M-eq:Mmatrix}\\
$c_\pm$ & dispersion coefficients, $\omega_\pm/\abs q=1+c_\pm\abs q^2\lambda^2$ & \eqref{M-eq:shift}\\
$I_3$, $I_4$ & $\hat n_1\hat n_2\hat n_3$; $\sum_a\hat n_a^4$ & \eqref{M-eq:dispersion}\\
$a_0$, $a_1$, $a_2$, $s$ & coefficients of the length Regge dispersion relation & \eqref{M-eq:coeffs}\\
$a_0^{\mathrm{A}}$, $a_1^{\mathrm{A}}$, $a_2^{\mathrm{A}}$, $s^{\mathrm{A}}$ & exact coefficients of the area Regge dispersion relation & \eqref{M-eq:areacoeffs}\\
$K_{\mathrm A}$, $V_{\mathrm A}$, $W_{\mathrm A}$, $M^{\mathrm A}$, $R_{\mathrm A}$ & area Regge Bloch Hessian, metric-area map, complement of dimension $40$, quartic matrix on the polarizations and simplex matrix & \cref{si:area}\\
$\Lambda_j^{\mathrm A}$, $E_1$, $E_{1/3}$ & differences of the area and scalar coefficients; end-point values of the bound linear in $I_4$ & \eqref{eq:area_scalar_bound}\\
$g_\sigma$, $E_\sigma$, $G_\sigma$, $\mathcal V_\varepsilon$, $\mathcal I_{\mathcal V}$ & simplex metric, edge matrix, Gram matrix, collinear vertex correction and nonnegative rate addition & \cref{M-sec:cherrad}, \cref{si:cherkin}\\
$k^{(6)}_{(I)jm}$, $k^{(6)}_{(E)jm}$, $k^{(6)}_{(B)jm}$ & Standard-Model Extension coefficients of dimension six & \eqref{M-eq:sme}\\
$\hat r$, $w_s$, $\varsigma^0,\dots,\varsigma^3$ & direction to the source; spin weight; Standard-Model Extension dispersion functions & \cref{M-sec:sme}\\
$P(k)$, $b$ & symbol of the finite-element scalar; its coupling $\kappa/(4\kappa-1)$ along the diagonal & \eqref{M-eq:ledgerscalar}\\
$\beta_n$ & weight of the steps with $n$ unit steps in an edge-local discretization of the scalar & \eqref{eq:csfamily}\\
$c_s$, $a_0^s$, $a_1^s$, $a_2^s$ & dispersion coefficients of the finite-element scalar & \eqref{M-eq:scalarcoeffs}\\
$\ell_{\mathrm P}$, $E_{\mathrm P}$ & Planck length $\sqrt{G\hbar/c^3}$ and Planck energy $\sqrt{\hbar c^5/G}$ & \eqref{M-eq:cherlimit}\\
$\phi$, $V_\sigma$ & finite-element scalar field; volume of the simplex $\sigma$ & \cref{M-sec:cherenkov}\\
$m$, $p$, $E(p)$ & mass, momentum and energy of a matter particle & \cref{M-sec:cherenkov}\\
$x$, $\vartheta$, $D_\pm$ & momentum fraction and emission angle of a graviton; function of $x$ (in Sections~2 and 3, $x$ is a lattice point) & \eqref{eq:cherangle}\\
$\mathcal I$ & coefficient of the rate of energy loss & \eqref{M-eq:cherrate}\\
$L$, $E_{\max}$ & distance travelled; largest arrival energy & \eqref{eq:Emax}\\
$\mathcal A$ & mass number of a nucleus & \cref{M-sec:cherenkov}\\
$\check q_a$ & components $\hat q\cdot e_a$ of a unit spatial covector & Section~\ref{app:code}\\
$f_i$, $\delta_{\mathrm{had},n}$ & momentum fraction of a parton; coefficient of $E^{2+n}$ in the dispersion of a nucleon & \cref{M-sec:cherenkov}\\
$\Delta_{\mathrm L}$, $t_{\mathrm D}$ & lattice Laplacian $\sum_a(2-2\cos k_a)$ of the hypercubic lattice; tilt parameter of \cite{Dittrich2024}, $\kappa=-2t_{\mathrm D}(1+2t_{\mathrm D})$ & \cref{si:euclid,si:area}\\
$\hp_0$ & time covector $\tfrac12\sqrt{4\kappa-1}\,\one$ of the strain frame & \cref{sec:strained}\\
\end{longtable}}

\setcounter{table}{0}\renewcommand{\theHtable}{S\arabic{table}}
\section{Hinge classes at $\kappa=1$}\label{app:hinges}

In this section we list the triangles of the lattice and their flat angles. They are used in \cref{M-sec:setting} to define the four classes of hinges. Up to translation there are $50$ triangles for every $\kappa$. Each of the $24$ simplices of a cell has ten triangles. This gives $240$ pairs of a simplex and one of its triangles. The $50$ triangles fall into the four symmetry classes A--D. \Cref{tab:hinges} lists them at $\kappa=1$. At this value every coordinate step is null. At $\kappa=1$ the dihedral angles of the flat configuration are multiples of $\pi/6$. Around every hinge they add to $2\pi$.

\begin{table}[h]
\caption{Hinge classes of the flat Kuhn lattice at $\kappa=1$. A translation class is a triangle $x$, $x+a$, $x+a+b$ up to translation. Its type is $(n_a,n_b,n_{a+b})$. The letter gives its symmetry class (\cref{M-sec:setting})}\label{tab:hinges}
\centering\small\setlength{\tabcolsep}{4pt}
\begin{tabular}{@{}lccccc@{}}
\toprule
type & class & translation classes & area & simplices per hinge & flat dihedral angles\\
\midrule
$(1,1,2)$ & A & 12 & $\tfrac12$ & 6 & $\tfrac{\pi}{6},\tfrac{\pi}{6},\tfrac{\pi}{6},\tfrac{\pi}{6},\tfrac{2\pi}{3},\tfrac{2\pi}{3}$\\
$(1,2,3)$, $(2,1,3)$ & B & $12+12$ & $1$ & 4 & $\tfrac{\pi}{2}\times4$\\
$(1,3,4)$, $(3,1,4)$ & C & $4+4$ & $\tfrac32$ & 6 & $\tfrac{\pi}{3}\times6$\\
$(2,2,4)$ & D & 6 & $\sqrt3$ & 4 & $\tfrac{\pi}{2}\times4$\\
\midrule
total & & 50 & & 240 pairs & \\
\botrule
\end{tabular}
\end{table}

\section{The lattice and the perturbation theory}\label{si:lattice}
In this section we prove three statements about the lattice and the perturbation theory of \cref{M-sec:setting,M-sec:method}. First, the backgrounds are inequivalent. Second, the frequencies do not depend on the complement $W$. Third, the perturbation theory is valid.

\subsection{Inequivalence of the backgrounds}\label{si:ineq}
In this subsection we show that the flat lattices of two different values of $\kappa$ are not mapped onto each other by a symmetry of the triangulation combined with a rescaling. This statement is made in \cref{M-sec:setting}. We consider the ratio $\ell^\kappa(\one)/\ell^\kappa(e_a+e_b)=2(4\kappa-1)/(2\kappa-1)$ of two squared edge lengths. It decreases strictly with $\kappa$ for $\kappa>\tfrac12$. The five vectors $e_a$ and $-\one$ sum to zero. The five vertices of every simplex are joined by a closed path whose steps are these five vectors in some order. Therefore, the triangulation is also symmetric under the linear maps that permute these five vectors. Such maps exchange coordinate steps with the diagonal. They keep $g_\kappa$ in the family only if $\ell^\kappa(e_a)=\ell^\kappa(\one)$, that is, $\kappa=\tfrac15$. Hence, for $\kappa>\tfrac12$ no symmetry of the triangulation combined with a rescaling maps $g_\kappa$ to $g_{\kappa'}$ with $\kappa'\neq\kappa$.

\subsection{The Schur complement}\label{si:schur}
In this subsection we show that the frequencies of the graviton do not depend on the choice of the complement $W$ in \cref{M-eq:schur}. The effective form $Q$ of \cref{M-eq:schur} depends on the complement $W$ of the metric directions through the block $W^{\top}KW$. The form $Q$ itself depends on the choice of $W$. However, its nullity does not. The nullity is the number of independent null vectors of the form. Whenever $W^{\top}KW$ is nondegenerate, the nullity of $K$ equals that of $Q$. This is the case for $\kappa>\tfrac12$ and all sufficiently small $k$. The equality follows from the additivity of inertia under Schur complements \cite{HornJohnson2013}. Here the inertia of a matrix is the numbers of its positive, negative and zero eigenvalues. Therefore, the frequencies do not depend on $W$. For every $\kappa>\tfrac12$ the matrix $W^{\top}K(0)W$ has eigenvalues of both signs (\cref{app:code}). The continuum action has the same indefiniteness for the conformal mode \cite{GibbonsHawkingPerry1978}. The conformal mode is the local change of scale of the metric. This indefiniteness does not by itself imply an instability. For sufficiently small $k$ the block $W^{\top}KW$ is nondegenerate. Then the components of an edge field along $W$ are determined by its metric components through linear equations. As a result, the propagating modes are the zero modes of $Q$. We do not examine here whether the negative eigenvalues of $W^{\top}KW$ lead to complex frequencies at $\abs k\lambda$ of order one. At the Euclidean background $\kappa=0$ one eigenvalue of $W^{\top}K(0)W$ vanishes. Since $K(0)V=0$ and $K(0)$ is symmetric, $K(0)$ then has an eleventh zero mode. As a consequence, the Schur complement is undefined. This zero mode is the edge field that is nonzero only on the edges of the hyper-diagonal step $\one$. At $\kappa=0$ every entry of $K(k)$ in its row and column vanishes for all $k$. The block of the four body diagonals $\one-e_a$ is $-\tfrac12$ times the identity. The same holds for the length Regge Hessian of the hypercubic lattice \cite[Sect.~4.2.5]{Dittrich2024}. The leading term $Q_2$ of \cref{M-eq:leading} is derived from $K(0)V=0$ alone. Therefore, it also holds at $\kappa=0$. We evaluate the quartic form $Q_4$ at values $0<\kappa<\tfrac14$ and then take the limit $\kappa\to0$.

\subsection{Perturbation theory on the light cone}\label{si:pert}
In this subsection we justify the perturbation theory of \cref{M-sec:method}. We show that the correction to the frequencies is unchanged when the strain of a vertex displacement is added to a polarization. On the light cone of $g_\kappa$ every transverse-traceless strain is a zero mode of $Q_2$ (\cref{M-sec:method}). Near the cone $\abs q^2-\omega^2$ is of order $\abs q^4$. Therefore, $Q_2$ and $Q_4$ are of the same order on the transverse-traceless strains. On the cone the null space of $Q_2$ consists of the two polarizations and the four strains $k\xi^{\top}+\xi k^{\top}$ of the vertex displacements. On a complement of this null space $Q_2$ is nondegenerate. Let $\Gamma(k)$ be the map of \cref{M-sec:setting} from vertex displacements to edge fields. We decompose the edge field $\Gamma(k)\Xi$ into metric vectors and $W$. Its metric components $v(k)=v_1+v_3+\dots$ are the strains that represent the displacement. Here $v_n$ is homogeneous of degree $n$ in $k$. The metric components satisfy $Q(k)v(k)=0$. This gives $Q_2v_1=0$ and $Q_4v_1=-Q_2v_3$. The contraction of $Q_4v_1$ with a transverse-traceless strain on the light cone vanishes, because $Q_2$ annihilates such strains. Therefore, the quartic form on the two polarizations is unchanged when a displacement strain is added to a polarization. The first correction to a degenerate eigenvalue is given by the eigenvalues of the perturbation restricted to the degenerate subspace \cite{Kato1966}.

\subsection[The Fierz--Pauli form]{The Fierz--Pauli form}\label{si:fpform}
We use the notation of \cref{M-eq:fpform}. Let $g$ be a constant metric with $S=g^{-1}$, and let $k$ be a covector that is not null. We denote by $\Pi=I-Sk\,k^{\top}/(k^{\top}Sk)$ the projector transverse to $k$, and by $h_\perp=\Pi^{\top}h\Pi$ the transverse part of a symmetric strain $h$. Then the Fierz--Pauli form has the spin-projector form $\FP_g(h;k)=(k^{\top}Sk)\bigl[\tr(Sh_\perp Sh_\perp)-(\tr Sh_\perp)^2\bigr]$ \cite{vanNieuwenhuizen1973}. The form vanishes on the strains $k\xi^{\top}+\xi k^{\top}$ of the vertex displacements, because for them $h_\perp=0$. On a transverse-traceless strain $H$ it reduces to $(k^{\top}Sk)\tr(SHSH)$.

\section{Further properties of the lattice graviton}\label{si:graviton}

In this section we collect properties of the lattice graviton that the article states without derivation. First, we discuss the Euclidean continuation of the closed forms and the frequencies at short wavelengths. Second, we give the details of the Standard-Model Extension coefficients and the changes of the coefficients on flat backgrounds other than $g_\kappa$. Finally, we describe the zone-corner modes at $\kappa=1$.

\subsection{Euclidean continuation}\label{si:euclid}
In this subsection we check the closed forms against the known dispersion of the Euclidean hypercubic lattice. The expressions \eqref{M-eq:coeffs} were derived for $\kappa>\tfrac12$. They can be continued analytically in $\kappa$ to the Euclidean range $\kappa<\tfrac14$. The continuation passes the pole at $\kappa=\tfrac12$ and the change of signature at $\kappa=\tfrac14$. In the continuation we set 
\begin{equation}\label{eq:euclidcont}
\sqrt{4\kappa-1}=i\sqrt{1-4\kappa},\qquad k=\tfrac i2\sqrt{1-4\kappa}\,\omega\one+q.
\end{equation}
At $\kappa=0$ the continued values are $a_0=a_2=\tfrac1{48}$, $s=0$ and $a_1=-\tfrac i4$. Then \cref{M-eq:dispersion} becomes
\begin{equation}\label{eq:eucliddisp}
\omega/\abs q=1+\bigl[\tfrac1{48}(1+I_4)+\tfrac i4I_3\bigr]\abs q^2\lambda^2,
\end{equation} whose term odd in $\hat n$ is imaginary. This is the expansion to order $\abs q^2\lambda^2$ of the known dispersion of the hypercubic lattice \cite{RocekWilliams1981,Dittrich2024}. At $\kappa=0$ the row and the column of $K(k)$ of the step $\one$ vanish (\cref{si:schur}). We eliminate the body diagonals. Then the length Regge Hessian of the metric strains is $-\tfrac14\Delta_{\mathrm L}\,(^2\Pi_{\mathrm L}-2\,{}^0\Pi_{\mathrm L})$. Here $\Delta_{\mathrm L}=\sum_a(2-2\cos k_a)$ is the lattice Laplacian. The lattice spin projectors $^2\Pi_{\mathrm L}$ and $^0\Pi_{\mathrm L}$ \cite[Eqs.~(4.8), (4.9)]{Dittrich2024} select the spin-two and spin-zero parts of a strain. Therefore, the frequencies of both polarizations are the solutions of $\Delta_{\mathrm L}(k)=0$. The non-gauge zeros of the Bloch Hessian at $\kappa=0$ lie exactly on this surface. These are the zeros that are not vertex displacements. We also evaluated the quartic forms directly at six values of $\kappa$ from $0.2$ downwards. The three smallest of these values decrease by successive factors of ten. We evaluated them as well on the tilted hypercubic lattices of \cite{Dittrich2024}, with the lattice vectors $\lambda(e_a+t_{\mathrm D}\one)$ and $\kappa<0$ (\cref{si:area}). All these values agree with the continued \cref{M-eq:coeffs} (\cref{app:code}). Therefore, the birefringence vanishes on the Euclidean Kuhn lattice at $\kappa=0$. Near zero the continued $s$ equals $-\kappa/6$ to first order in $\kappa$. Hence the birefringence is nonzero for small $\kappa\neq0$. The continued expression for $s$ also vanishes at $\kappa=\tfrac13$ and at $\kappa=\tfrac15$. At the latter value the triangulation acquires the larger symmetry that permutes the five steps $e_a$ and $-\one$ (\cref{si:ineq}). Neither value lies in the interval $\kappa>\tfrac12$ for which \cref{M-eq:coeffs} was derived. Here we continue in the background parameter $\kappa$, from $\kappa>\tfrac12$ down to $\kappa=0$. This differs from a continuation of the time component of the wave covector in the Euclidean symbol $\Delta_{\mathrm L}(k)$ at fixed $\kappa=0$. We expand $\Delta_{\mathrm L}(k)=0$ along a face axis, where $I_4=1$ and $I_3=0$. This gives the same speed $1+\tfrac1{24}\abs q^2\lambda^2+O(\abs q^4\lambda^4)$ for both polarizations. The expansion shows no trace of the Lorentzian birefringence. At $\kappa=1$ the Lorentzian coefficients of the two polarizations are $\tfrac{5}{24}$ and $-\tfrac{59}{24}$.

\subsection{Short wavelengths}\label{si:bands}
For $\abs q\lambda$ of order one the expansion of \cref{M-sec:dispersion} in powers of $\abs q\lambda$ is not valid. We therefore compute the real frequencies of the finite-element scalar and of the graviton numerically, without this expansion.

\subsubsection[Finite-element scalar]{Finite-element scalar} The zeros of the symbol \eqref{M-eq:ledgerscalar} give the frequencies of the scalar at every wave covector. We set $z=e^{i\omega\lambda\sqrt{4\kappa-1}/2}$. Then $z^4P$ is a polynomial of degree eight in $z$. Therefore, for every spatial covector $q$ the equation $P=0$ has eight solutions $\omega$, defined modulo $4\pi/(\sqrt{4\kappa-1}\,\lambda)$. For small $\abs q$ four of them are real. These are the pair on the light cone and a second pair with $\omega\lambda$ of order one. The other four form two pairs with $\abs z\approx0.38$ and $2.65$ at $\kappa=1$. They are complex frequencies with $\abs{\operatorname{Im}\omega}\lambda\approx1.13$ at $\kappa=1$ and $0.77$ at $\kappa=2$. Along the face and threefold axes these values change by about two per cent for $\abs q\lambda$ up to one. The physical branch is the pair of frequencies that lies on the light cone at small $\abs q$. As $\abs q$ grows, it merges with the second real branch. This happens at $\abs q\lambda\approx0.27$ for $\kappa=1$ and at $0.60$, $0.39$ and $0.12$ for $\kappa=0.55$, $0.75$ and $2$. Over the face, twofold and threefold axes and thirty random directions, these values spread by at most seven per cent. The group velocity of the physical branch diverges at this wave number. At larger $\abs q$ this pair of frequencies is also complex. As a consequence, the finite-element scalar, considered as an evolution problem along $\one$, has solutions that grow exponentially at rates of the order of the inverse spacing. Here the term evolution problem means an equation for the frequency along $\one$, in the sense of \cref{M-sec:setting}. It is not a Cauchy problem on a spacelike slice, because for $\kappa>\tfrac12$ every tetrahedron contains a timelike edge. In the estimates of \cref{M-sec:cherenkov}, $\abs q\lambda$ is of the order of the ratio of the particle energy to the Planck energy. This value lies far below this end of the physical branch. A consistent model of matter on this lattice would also have to remove the growing solutions.
\subsubsection[Graviton]{Graviton} 
\begin{figure*}[t]
\centering
\includegraphics[width=\textwidth]{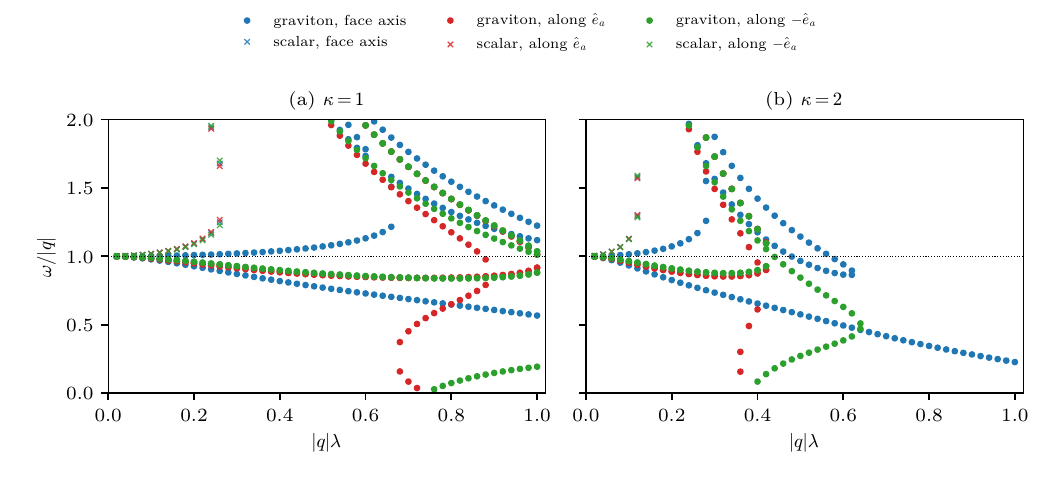}
\caption{Real frequencies $\omega/\abs q<2$ of the full Bloch Hessian of the Regge graviton (dots) and of the finite-element scalar, \cref{M-eq:ledgerscalar} (crosses), against $\abs q\lambda$ in steps of $0.02$. Panel (a) is for $\kappa=1$ and panel (b) for $\kappa=2$. Propagation is along a face axis and along the threefold axes in both senses. The dotted line is the light cone of $g_\kappa$. The branches that tend to the light cone as $\abs q\lambda\to0$ are the two graviton polarizations and the scalar. The branches that first appear at finite $\abs q\lambda$, at the upper or lower edge of the plotted range, are lattice modes. Along the face axes $H_+$ merges with a lattice mode near $\abs q\lambda\approx0.67$ at $\kappa=1$. At $\kappa=2$ the polarization $H_+$ has no real frequency with $\omega<2\abs q$ beyond $\abs q\lambda\approx0.29$. The threefold pair has none beyond $0.43$. The polarization $H_\times$ along the face axes remains real up to $\abs q\lambda=1$. The scalar ends at its band edge, near $0.27$ in (a) and $0.12$ in (b)}\label{fig:bands}
\end{figure*}

For the graviton we located the real frequencies of the full Bloch Hessian from the changes of its inertia. We did so up to $\abs q\lambda=1$ along the face axes and along the threefold axes in both senses, at $\kappa=1$ and $\kappa=2$. At $\kappa=1$ the degenerate pairs along the threefold axes and $H_\times$ along the face axes stay real in this range. The radial group velocity of $H_+$ along the face axes grows from $1$ to about $1.3$ at $\abs q\lambda=0.5$. It diverges at the end of the branch. There $H_+$ merges with a lattice branch at $\abs q\lambda\approx0.67$ and $\omega/\abs q\approx1.2$. A lattice branch is a branch of waves that exist only on the lattice. The scalar shows the same merging at its band edge. At $\kappa=2$ the polarization $H_+$ along the face axes has no real frequency with $\omega<2\abs q$ beyond $\abs q\lambda\approx0.29$. The degenerate pair along the threefold axes has none beyond $\abs q\lambda\approx0.43$. The polarization $H_\times$ along the face axes has a real frequency up to $\abs q\lambda=1$, with $\omega/\abs q$ falling to $0.23$. Further real branches of lattice modes enter the window $\omega<2\abs q$ at $\abs q\lambda\approx0.52$ at $\kappa=1$ and $0.24$ at $\kappa=2$. \Cref{fig:bands} shows these frequencies, computed in steps of $0.02$ in $\abs q\lambda$, together with those of the finite-element scalar.

\subsection{Standard-Model Extension coefficients}\label{si:sme}
In this subsection we give the steps that lead from the dispersion relation to the coefficients of \cref{M-eq:sme}. We also give the observational bound on these coefficients. The coefficients of \cref{M-eq:sme} are obtained as stated in \cref{M-sec:sme}. In \cite{KosteleckyMewes2016} the dispersion relation of a wave with momentum $\mathbf p$ reads
\begin{equation}\label{eq:kmdisp}
\omega=\bigl(1-\varsigma^0\pm\sqrt{(\varsigma^1)^2+(\varsigma^2)^2+(\varsigma^3)^2}\bigr)\abs{\mathbf p},
\end{equation}
with
\begin{equation}\label{eq:kmsigma}
\varsigma^0=\sum_{djm}\omega^{d-4}\,Y_{jm}(\hat{\mathbf r})\,k^{(d)}_{(I)jm},\qquad
\varsigma^1\mp i\varsigma^2=\sum_{djm}\omega^{d-4}\,{}_{\pm4}Y_{jm}(\hat{\mathbf r})\bigl(k^{(d)}_{(E)jm}\pm ik^{(d)}_{(B)jm}\bigr),
\end{equation}
where $Y_{jm}$ are the spherical harmonics and ${}_{\pm4}Y_{jm}$ are the spin-weighted harmonics. The spin-weighted harmonics generalize the spherical harmonics to quantities that change by a phase when the polarization basis is rotated. The vector $\hat{\mathbf r}=-\hat{\mathbf p}$ is the direction towards the source. The sums run over $\abs{w_s}\le j\le d-2$, where $w_s$ is the spin weight. The term $\varsigma^3$ contains the coefficients $k^{(d)}_{(V)jm}$ of odd $d$ \cite{KosteleckyMewes2016,Goldberg1967}. The derivation uses the expansions

\begin{equation}\label{eq:harmexp}
I_3=-i\sqrt{2\pi/105}\,(Y_{32}-Y_{3,-2}),\qquad
I_4-\tfrac35=\tfrac{4\sqrt\pi}{15}\bigl[Y_{40}+\sqrt{5/14}\,(Y_{44}+Y_{4,-4})\bigr].
\end{equation} The birefringent magnitude follows from the identity 
\begin{equation}\label{eq:harmonicidentity}
\bigl|\sum_m b_m\,{}_{4}Y_{4m}\bigr|^2=\tfrac{45}{224\pi}\bigl[(1+I_4)^2-48I_3^2\bigr]
\end{equation}
for $b_0=1$, $b_{\pm4}=\sqrt{5/14}$ \cite{Goldberg1967}. This identity identifies the birefringent coefficients used in the article. The sign of $k^{(6)}_{(E)4m}$ depends on the polarization convention. We fix it by the statement that $H_+$ is the faster polarization along the face axes. The coefficients $k^{(6)}_{(B)4m}$ multiply a combination of harmonics that changes sign under reflections. On a lattice with symmetry $T_d$ they can be nonzero only if some combination of $j=4$ harmonics transforms under $T_d$ as the pseudoscalar representation $A_2$. This representation changes sign under the reflections of $T_d$. The $j=4$ harmonics decompose under $T_d$ into the irreducible representations $A_1\oplus E\oplus T_1\oplus T_2$ \cite{Serre1977}. They contain no $A_2$. Therefore, $k^{(6)}_{(B)4m}=0$. As a check of the normalization, we consider the term $-a_1I_3(\hat n)$ of the polarization average $\bar c=\tfrac12(c_++c_-)$. This term is odd in $\hat n$. With $\hat{\mathbf r}=-\hat n$ it equals $a_1I_3(\hat{\mathbf r})$. Then $\varsigma^0=-\lambda^2\omega^2\bar c$ contains $-a_1\lambda^2\omega^2I_3(\hat{\mathbf r})=i\sqrt{2\pi/105}\;a_1\lambda^2\omega^2\,(Y_{32}-Y_{3,-2})$. Comparison with $\varsigma^0=\omega^2\sum_{jm}Y_{jm}k^{(6)}_{(I)jm}$ gives $k^{(6)}_{(I)3,\pm2}=\pm i\sqrt{2\pi/105}\;a_1\lambda^2$, as in \cref{M-eq:sme}. The expansion of $I_3$ follows from $Y_{3,\pm2}=\tfrac14\sqrt{105/(2\pi)}\,\sin^2\theta\cos\theta\,e^{\pm2i\alpha}$ and $\hat r_1\hat r_2\hat r_3=\tfrac12\sin^2\theta\cos\theta\sin2\alpha$. Here the polar angle $\theta$ is measured from $\hp_3$, and the azimuth $\alpha$ from $\hp_1$ towards $\hp_2$. Measured coefficients are conventionally reported in the Sun-centred frame \cite{KosteleckyRussell2011}. The components in that frame follow by a rotation. If the rest frame of the lattice moves relative to the Sun, they also require a boost. The boost changes the coefficients at first order in the velocity. The rotation and the velocity are undetermined, because the action fixes neither the orientation nor the rest frame of the lattice. The signal GW150914 gives the bound $\bigl|\sum_{jm}{}_{\pm4}Y_{jm}\bigl(k^{(6)}_{(E)jm}\pm ik^{(6)}_{(B)jm}\bigr)\bigr|\lesssim8\times10^{-9}\,\mathrm{m}^2$ in the direction of its source \cite[Eq.~(10)]{KosteleckyMewes2016}. On the lattice this combination is $\tfrac12s\lambda^2\sqrt{(1+I_4)^2-48I_3^2}$. It is at most $s\lambda^2$, which is its value along a face axis. This orientation is the most constraining one. In it the bound requires $\lambda\lesssim\sqrt{8\times10^{-9}\,\mathrm{m}^2/s}$. At $\kappa=1$, where $s=\tfrac43$, this is about $0.08$\,mm. In other orientations the bound is weaker. Along a threefold axis it does not constrain $\lambda$. 

\subsection{Less symmetric flat backgrounds}
\label{sec:strained}

In this subsection we give the leading form $Q_2$ and the changes of the dimension-six coefficients when the flat background is a constant metric other than $g_\kappa$. Every constant metric $g$ defines a flat configuration of the lattice (\cref{M-sec:setting}). We tested constant metrics near $g_\kappa$ at $\kappa=\tfrac34$, $1$ and $2$. For all of them we find $Q_2=-\tfrac14\sqrt{\abs{\det g}}\,\FP_g$. This form is the linearized Einstein--Hilbert action of $g$. Therefore, the graviton propagates on the light cone of $g$ at leading order. We consider a constant strain $h$ with $g=g_\kappa+\eps h$. Under $T_d$ its ten components decompose into two invariants, a doublet and two triplets. These are sets of one, two and three components that the symmetries of the lattice transform among themselves. We describe strains in the covector frame $\hp_0=\tfrac12\sqrt{4\kappa-1}\,\one$, $\hp_a$. The invariant strains keep $g$ in the family $g_\kappa$ up to scale. They change only the values of the coefficients that are nonzero in \cref{M-eq:sme}. The doublet consists of the spatial strains that are diagonal in the face frame and traceless. One triplet consists of the spatial strains off the diagonal. The other triplet consists of the strains that mix $\hp_0$ with $\hp_a$. To first order in $\eps$ the doublet and the triplets give nonzero values to coefficients that vanish on $g_\kappa$. These are $k^{(6)}_{(I)jm}$ with $j=1$ and $j=2$, further components of $k^{(6)}_{(I)3m}$, $k^{(6)}_{(I)4m}$ and $k^{(6)}_{(E)4m}$, and $k^{(6)}_{(B)4m}$. \Cref{tab:strain} gives their size at $\kappa=1$. They are of the same order as the coefficients of \cref{M-eq:sme}. The complete lists are in Online Resource 1. For the strains that mix $\hp_0$ with $\hp_a$ the values depend at first order on the choice of the rest frame. We fix this frame by keeping the time covector along $\one$. Thus, the set of vanishing coefficients of \cref{M-eq:sme} is specific to the backgrounds $g_\kappa$. The action fixes neither $\kappa$ nor the nine shape parameters of a flat configuration. Therefore, it predicts no value of an individual coefficient. It predicts only the relations among the coefficients on each background.

\begin{table}[t]
\caption{First-order changes of the dimension-six coefficients under constant strains $h$ of $g_1$, $g=g_1+\eps h$, in lattice units per unit $\eps$. Each entry is the largest magnitude over $m$ for the given type of coefficient and type of strain, maximized over the members of a multiplet. On $g_\kappa$ the coefficients with $j=1$, $j=2$ and $k^{(6)}_{(B)4m}$ vanish, as do the components of $j=3$ with $m\ne\pm2$. The values are obtained by numerical differentiation. The last digit is uncertain (\cref{app:code})}\label{tab:strain}
\centering\small
\begin{tabular}{@{}lccccccc@{}}
\toprule
strain & $k_{(I)0}$ & $k_{(I)1}$ & $k_{(I)2}$ & $k_{(I)3}$ & $k_{(I)4}$ & $k_{(E)4}$ & $k_{(B)4}$\\
\midrule
invariant, $\hp_0\hp_0$ & 5.58 & -- & -- & 0.48 & 0.38 & 3.46 & --\\
invariant, spatial trace & 0.43 & -- & -- & 0.09 & 0.06 & 0.48 & --\\
doublet, spatial diagonal & -- & -- & 2.90 & -- & 0.45 & 3.74 & 0.47\\
triplet, spatial off-diagonal & -- & 0.63 & 1.39 & 0.41 & 0.09 & 0.79 & 0.72\\
triplet, $\hp_0\hp_a$ & -- & 9.43 & 3.20 & 1.67 & 0.20 & 2.46 & 4.87\\
\botrule
\end{tabular}
\end{table}

\subsection{Zone-corner modes at $\kappa=1$}\label{sec:corners}

In this subsection we describe additional zero modes of the Bloch Hessian. They occur at $\kappa=1$ and at no other background examined. We also explain why they do not affect the results of the article. At $\kappa=1$ the Bloch Hessian of the Regge action has one zero mode besides the vertex displacements at each of the four corners $k=\pi e_a$ of the Brillouin zone. It has none at the other eleven corners. The four modes are gapless lattice excitations. These are waves that exist only on the lattice and whose frequency vanishes at the corner. We find no such mode in exact counts at $\kappa=\tfrac34$, $\tfrac54$ and $2$, or in numerical counts at further values of $\kappa$ between $0.55$ and $3$ (\cref{app:code}). Therefore, among the backgrounds examined, $\kappa=1$ is the least suitable for a continuum interpretation. The results stated for general $\kappa$ do not depend on it. 

\section{Matter}\label{si:matter}

In this section we derive the limits of \cref{M-sec:cherenkov}. First, we discuss the kinematics of the emission of gravitons and its rate, and the treatment of protons and nuclei. Second, we give the conventions of the limits from the propagation of the cosmic rays. Finally, we discuss the dependence on the discretization of the scalar and further channels of energy loss.

\subsection[Kinematics and rate of the emission]{Kinematics and rate of the emission}\label{si:cherkin}

\subsubsection[Kinematics]{Kinematics} We use units $\hbar=c=1$. In these units masses and momenta are measured in the same units. We consider a particle of mass $m$ whose dispersion at momentum $p\gg m$ is that of the scalar field. Along its direction $\hat n$ it has the energy
\begin{equation}\label{eq:kinE}
E(p)=p\,(1+c_s\,p^2\lambda^2)+m^2/(2p),
\end{equation}
and a graviton with the fraction $x$ of this momentum has the frequency
\begin{equation}\label{eq:kinomega}
\omega=xp\,(1+c_\pm x^2p^2\lambda^2)
\end{equation}
Conservation of energy and momentum in the emission of such a graviton at the angle $\vartheta$ to $\hat n$ requires
\begin{equation}\label{eq:cherangle}
\vartheta^2=\frac{2(1-x)}{x}\,\lambda^2p^2\,D_\pm(x),\qquad D_\pm(x)=3c_s\,x(1-x)+(c_s-c_\pm)\,x^3,
\end{equation}
up to corrections of relative order $m^2/(\lambda^2p^4)$. These corrections are negligible for protons of $10^{20}$\,eV and for their constituents if $\lambda$ lies within an order of magnitude of the Planck length. For every $\kappa>\tfrac12$ and every direction we have $c_s>0$ and $c_s>c_\pm$ (\cref{M-eq:gravmatter}). Therefore, $D_\pm$ is positive for $0<x<1$. As a result, gravitons of every energy up to that of the particle can be emitted, within the angle $\vartheta\sim\lambda p$. The ordering \eqref{M-eq:gravmatter} allows the emission of hard gravitons with $x\to1$. The positive $c_s$ allows the emission of soft gravitons with $x\to0$.

\subsubsection[Derivation of the coupled vertex and the continuum-vertex rate]{Derivation of the coupled vertex and the continuum-vertex rate} We replace the flat metric $g_\kappa$ in the finite-element scalar action \eqref{M-eq:feaction} by the piecewise-constant metric $g_\sigma(\ell)$ of each simplex. This metric is determined by the fluctuating squared edge lengths $\ell=\ell^\kappa+u$. The result is the coupled simplicial action in the signature $(-+++)$,
\begin{equation}\label{eq:coupledphys}
S_{\mathrm{phys}}(\ell,\phi)=\frac{1}{8\pi G}\,S_{\mathrm{Regge}}(\ell)-S_\phi(\ell,\phi),\qquad
S_\phi(\ell,\phi)=\tfrac12\sum_{x}\sum_{\sigma=1}^{24} V_\sigma(\ell)\,g_\sigma^{-1}(\ell)(d\phi_\sigma,d\phi_\sigma),
\end{equation}
where physical areas carry $\lambda^2$ and $V_\sigma(\ell)=\tfrac1{24}\lambda^4\sqrt{\abs{\det g_\sigma(\ell)}}$. Here $d\phi_\sigma=E_\sigma^{-\top}(\phi(x+v_m)-\phi(x))_{m=1}^4$ is the gradient on each of the $24$ Kuhn simplices $\sigma$ of the cell at $x$. The minus sign in \eqref{eq:coupledphys} gives the kinetic terms of both fields the same sign. We write $g=g_\kappa+\sqrt{32\pi G}\,h$. We use the real-wave convention $\phi(x)=\operatorname{Re}(\Phi e^{ip\cdot x})$, $u(x,d)=\operatorname{Re}(U_d e^{ik\cdot(x+d/2)})$. Per coordinate unit cell this gives the canonical quadratic actions
\begin{equation}\label{eq:canquad}
-\tfrac14\sqrt{4\kappa-1}\,p_g^2\abs{\Phi}^2,\qquad -\tfrac14\sqrt{4\kappa-1}\,k_g^2\,h_{ij}^*h_{ij}
\end{equation}
on transverse-traceless (TT) strains. These actions require no extra rescaling of the fields by $\sqrt2$. The physical four-volume $\lambda^4\sqrt{4\kappa-1}$ of a cell cancels between the kinetic and the interaction terms. We derive the tree-level emission amplitude $\phi(p)\to\phi(p')+h(k)$ with $p'=p-k$ in three steps.

\emph{(i) Exact leading metric-strain coupling.} We keep the unit-strain vector $V(h)_d=d^{\top}hd$ (\cref{M-sec:strains}). We decompose the $15$ edge-length perturbations per cell as $u=\sqrt{32\pi G}\,V(h)+Wz$. For an affine scalar of covector $p$, each of the $24$ simplex gradients equals $p$. Each simplex has coordinate-unit volume $\sqrt{4\kappa-1}/24$. Differentiating the positive stiffness functional $S_\phi$ with respect to the simplex metrics gives
\begin{equation}\label{eq:dSphi_metric}
\delta S_\phi = \frac{\sqrt{4\kappa-1}}{48}\sum_{\sigma=1}^{24}\tr\!\Bigl(\bigl[\tfrac12(p^{\top}g_\kappa^{-1}p)g_\kappa^{-1}-(g_\kappa^{-1}p)(g_\kappa^{-1}p)^{\top}\bigr]\delta g_\sigma\Bigr),
\end{equation}
where $\delta g_\sigma=E_\sigma^{-\top}\delta G_\sigma E_\sigma^{-1}$ and $(\delta G_\sigma)_{mn}=\tfrac12(\delta\ell_{0m}+\delta\ell_{0n}-\delta\ell_{mn})$. On the metric-strain subspace $\delta\ell=\sqrt{32\pi G}\,V(h)$ every simplex has the same shift $\delta g_\sigma=\sqrt{32\pi G}\,h$. The sum over the $24$ simplices cancels the factor $1/24$. With the sign of $-S_\phi$ in \eqref{eq:coupledphys} we obtain, per unit coordinate cell,
\begin{equation}\label{eq:dSphi_GR}
-\delta S_\phi[\sqrt{32\pi G}\,V(h)] = +\tfrac12\sqrt{32\pi G}\sqrt{4\kappa-1}\,h_{\mu\nu}T^{\mu\nu}_\phi(p,p),
\end{equation}
where the polarized two-momentum stress tensor is $T^{\mu\nu}_\phi(p,p')=(g_\kappa^{-1}p)^\mu(g_\kappa^{-1}p')^\nu+(g_\kappa^{-1}p')^\mu(g_\kappa^{-1}p)^\nu-g_\kappa^{\mu\nu}(p^{\top}g_\kappa^{-1}p')$. We divide by the cell Jacobian $\sqrt{4\kappa-1}$. Then we contract with a normalized TT polarization, $\varepsilon_{ij}\varepsilon_{ij}=1$. This cancels the factor $\tfrac12$. The result is the exact continuum amplitude $\sqrt{32\pi G}\,\varepsilon_{ij}p^ip^j$, identically in $\kappa>\tfrac12$.

\emph{(ii) Evenness under simultaneous reversal and additive collinear correction.} The scalar field sits at the vertices. The phases of the edges are taken at their midpoints. Then the reversal $x\mapsto-x$ pairs each simplex with its reversed partner. The two simplices give complex-conjugate contributions. Therefore, the coupled vertex is real and even under the simultaneous reversal $(p,p',k)\mapsto(-p,-p',-k)$. Its Taylor expansion in $\lambda p$ and $\lambda k$ has no odd orders. On a physical graviton eigenmode of $K(k)$ we eliminate the non-metric variables. This gives $Wz=-W(W^{\top}K_0W)^{-1}W^{\top}K_2(k)\sqrt{32\pi G}\,V(h)+O((k\lambda)^4h)$. The scalar couples to $W$ at $O(p^2)$. Two further effects enter at the same order. First, the expansion of the bare metric vertex at finite momentum has terms of order $\lambda^2p^2$. Second, the metric eigenvector rotates out of its leading TT plane by an amount of order $(k\lambda)^2$. Together these give an \emph{additive} correction of order $\sqrt{G}\,\lambda^2p^4$. On the dimension-six Cherenkov emission shell \eqref{eq:cherangle} we have $\vartheta^2=O(\lambda^2p^2)$. Hence the continuum term is $\varepsilon_{ij}p^ip^j=O(p^2\vartheta^2)=O(\lambda^2p^4)$. Thus, it enters at the same power of $\lambda p$ as the additive lattice correction. Evaluating the smooth local correction along the collinear ray yields \cref{M-eq:latamp}:
\begin{equation}\label{eq:derivedvertex}
\mathcal M_{\mathrm{lat}}(p\to p'+k,\varepsilon)=\sqrt{32\pi G}\,\Bigl[\frac{p^2\vartheta_\varepsilon^2}{\sqrt2}\cos2(\varphi-\varphi_\varepsilon)+\lambda^2p^4\,\mathcal V_\varepsilon(x,\hat n)\Bigr]\bigl[1+O(\lambda^2p^2)\bigr],
\end{equation}
where $\mathcal V_\varepsilon(x,\hat n)$ is real. It vanishes on the threefold axes because of the symmetry under rotations by $2\pi/3$. The scripts do not evaluate $\mathcal V_\varepsilon$ off the collinear ray. The script \texttt{cherenkov\_rate\_check} integrates the continuum matrix element only. In \eqref{eq:derivedvertex}, $\mathcal V_\varepsilon(x,\hat n)$ is the value of the local correction on that ray. The ray fixes the emission direction. Therefore, this value has no azimuth $\varphi$. Where the correction is smooth in the emission direction, the first azimuthal dependence is proportional to the angle $\vartheta$ between the graviton and $\hat n$. On the shell \eqref{eq:cherangle} we have $\vartheta=O(\lambda p)$. Hence this piece changes $\abs{\mathcal M}^2$ only at relative order $\lambda p$, which we do not keep in this section. At the order kept, the cross term between the continuum piece and $\mathcal V_\varepsilon$ averages to zero over $\varphi$. The remainder $\mathcal I_{\mathcal V}$ is nonnegative.

\emph{(iii) Azimuthal average and the discrete Ward identity.} We square \eqref{eq:derivedvertex} and integrate over $\varphi$. At the order kept, the cross term vanishes by the argument above. At that order we obtain the identity
\begin{equation}\label{eq:azimbound}
\int_0^{2\pi}\frac{d\varphi}{2\pi}\sum_\varepsilon\abs{\mathcal M_{\mathrm{lat}}(\varepsilon)}^2
=16\pi G\Bigl[p^4\langle\vartheta^4\rangle+2\lambda^4p^8\sum_\varepsilon\abs{\mathcal V_\varepsilon(x,\hat n)}^2\Bigr]\bigl[1+O(\lambda^2p^2)\bigr],
\end{equation}
 \Cref{M-eq:cherbound} records that lower bound at the order kept. We consider the lattice scalar shell $p^2=-2c_s\lambda^2\abs q^4$. We contract the linearized coupled vertex with a vertex-displacement vector $\Gamma(k)\xi$ at arbitrary insertion momentum. The contraction leaves a defect of order $\lambda^2p^4$. This defect is present already in the continuum piece as a term proportional to $\sqrt{4\kappa-1}[p'^2(\xi\cdot p)-p^2(\xi\cdot p')]$. Therefore, an S-matrix that does not depend on the choice of representative requires a proof, mode by mode, of the coupled discrete Bianchi or Ward identity $\Gamma_{\phi\phi u}\Gamma(k)\xi=F_\xi(p,p')P(p)-F'_\xi(p,p')P(p')$. Alternatively, the contraction can be evaluated with all three legs on the lattice shell and with the coupled constraints imposed. An uncoupled continuum stress tensor need not be orthogonal to the null space of the lattice Hessian. Until that discrete identity is verified for the finite-element vertex, the numerical upper limits on $\lambda$ in \cref{M-sec:cherenkov} should be read as limits for the continuum-vertex model. In the next subsubsection we derive the continuum-vertex rate $\mathcal I$ from \eqref{eq:azimbound}. The units, the normalization of the coupling and the limits taken from the literature are given in \cref{si:propagation}.

\subsubsection[Rate of gravitational Cherenkov emission]{Rate of gravitational Cherenkov emission} For a particle of momentum $p$ along $\hat n$ that emits a graviton of momentum fraction $x$ at the angle $\vartheta$, the rate is
\begin{equation}\label{eq:rateintegral}
\Gamma=(2E)^{-1}\int d^3k\,[(2\pi)^32\omega]^{-1}(2E')^{-1}\,2\pi\,\delta(E-E'-\omega)\,\abs{\mathcal M}^2,
\end{equation}
where $\abs{\mathcal M}^2$ is the squared matrix element of the emission and the final momentum is fixed by momentum conservation \cite{PeskinSchroeder1995}. For $\vartheta\ll1$ the energy of the final particle depends on $\vartheta$ through $xp\,\vartheta^2/[2(1-x)]$. Therefore, the energy delta function fixes $\vartheta^2$ at \eqref{eq:cherangle}, with the Jacobian $2(1-x)/(xp)$. With $E\simeq p$, $E'\simeq(1-x)p$ and $\omega\simeq xp$, the rate per unit $x$ is $\abs{\mathcal M}^2/(16\pi p)$. For each eigenpolarization, the average of $\abs{\varepsilon_{ij}p^ip^j}^2$ over the azimuth of $p$ about the graviton momentum is $p^4\vartheta^4/4$. Each of the two eigenpolarizations has its own angle $\vartheta_\pm$. With the continuum vertex the sum over them is $16\pi Gp^4\langle\vartheta^4\rangle$. Hence
\begin{equation}\label{eq:ratedx}
\frac{d\Gamma}{dx}=Gp^3\langle\vartheta^4\rangle,\qquad
\frac{dE}{dt}=-Gp^4\int_0^1x\,\langle\vartheta^4\rangle\,dx.
\end{equation}
With \eqref{eq:cherangle},
\begin{equation}\label{eq:thetax}
x\vartheta^4=4\lambda^4p^4(1-x)^2D_\pm^2/x,
\end{equation}
and the integrals
\begin{equation}\label{eq:betaintegrals}
\int_0^1x(1-x)^4dx=\tfrac1{30},\qquad
\int_0^1x^3(1-x)^3dx=\tfrac1{140},\qquad
\int_0^1x^5(1-x)^2dx=\tfrac1{168}
\end{equation}
give \eqref{M-eq:cherrate}. We make the following approximations. First, the angle satisfies $\vartheta\ll1$, since it is of order $\lambda p$. Only the leading order in $\lambda p$ is kept. Second, the initial and final particles are on shell. This means that their energies and momenta satisfy their dispersion relations. Third, we neglect the direction dependence of $c_s$ for the recoiling particle and of $c_\pm$ away from $\hat n$. Both are of relative order $\vartheta$. Fourth, the nonnegative addition in \eqref{eq:azimbound} is the collinear value of $\mathcal V_\varepsilon$. Its azimuthal correction is of relative order $\lambda p$ and is not kept. Fifth, the matrix element is that of the scalar. For soft gravitons with $x\to0$ the emission amplitude is universal. It is fixed by the energy of the emitter whatever its spin \cite{Weinberg1965}. Therefore, for soft gravitons the matrix element of a spin-$\tfrac12$ parton agrees with that of the scalar. At finite $x$ the squared matrix element of a parton of spin one half may differ from that of the scalar by a factor of order one. A similar difference occurs in the emission of a photon by an electron in quantum electrodynamics \cite{PeskinSchroeder1995}. Such a factor would change $\mathcal I$ by a factor of order one. It would change the limit \eqref{M-eq:cherlimit} on $\lambda$ only by its fourth root. The script \texttt{cherenkov\_rate\_check} of Online Resource~1 compares \eqref{M-eq:cherrate} with the exact kinematics without the small-angle approximation. The two agree to within $0.2$ per cent for $\lambda p\le0.01$.

\subsubsection[Maximum energy after a distance \texorpdfstring{$L$}{L}]{Maximum energy after a distance $L$} Integrating \eqref{eq:ratedx} gives the greatest energy with which a particle arrives after the distance $L$,
\begin{equation}\label{eq:Emax}
E_{\max}=\bigl(28\,\mathcal I\,G\lambda^4L\bigr)^{-1/7},
\end{equation}
which is the bound \cref{M-eq:cherlimit} of the article. For $E=10^{20}$\,eV and $L=1$\,Mpc the product $(L/\ell_{\mathrm P})(E/E_{\mathrm P})^7$ is about $4.7$, which is of order one. The limit on $\lambda$ scales as $L^{-1/4}$. Therefore, it depends only weakly on the assumed distance. A source ten times closer would raise the limits by less than a factor of two. The bound involves the seventh power of the energy. As a consequence, the limit on $\lambda$ from cosmic rays of $10^{20}$\,eV is of the order of the Planck length, although their energy is much smaller than the Planck energy. The reference values $E=10^{20}$\,eV and $L=1$\,Mpc are conservative. The large-scale anisotropy of cosmic rays above $8\times10^{18}$\,eV indicates an extragalactic origin \cite{Auger2017}. The Telescope Array has recorded a particle of about $2.4\times10^{20}$\,eV \cite{TA2023}. All limits of \cref{M-sec:cherenkov} are stated for the coordinate unit $\lambda$. The coordinate-independent length is $(4\kappa-1)^{1/8}\lambda$. It is the fourth root of the four-volume of a cell. For this length the limits are multiplied by $(4\kappa-1)^{1/8}$, which is $1.15$ at $\kappa=1$.

\subsection[Protons and nuclei]{Protons and nuclei}\label{si:protons}

In this subsection we derive the parton factors used for protons and nuclei in \cref{M-sec:cherenkov}. We take a proton of momentum $p$ to consist of partons with momentum fractions $f_i$, where $\sum_if_i=1$. Each parton has the dispersion relation of the scalar field. The energy of the proton is then $\sum_if_ip\,(1+c_sf_i^2p^2\lambda^2)$. Therefore, the coefficient of $p^3\lambda^2$ is the single-particle coefficient multiplied by $\sum_if_i^3$. In the next subsubsection we show that the emission from the separate partons adds. The rate of a parton of momentum $f_ip$ then contributes a factor $f_i^8$ to \eqref{M-eq:cherrate}. We do not treat binding, the recoil of the emitting parton and its recombination into hadrons, the direction dependence of $c_s$ for partons that are not collinear, or the evolution of the parton distributions. We make no convolution with measured parton distributions.

\subsubsection[Incoherent emission by the constituents of a proton]{Incoherent emission by the constituents of a proton} The limits of \cref{M-sec:cherenkov} for protons assume that each parton radiates as a free particle. A graviton that carries a fraction of order one of the energy has a wavelength much shorter than the size of the proton. The formation length of the emission is of order $1/(c_s\lambda^2f_i^3p^3)$. It is the distance over which the emission takes place \cite{Klein1999}. The dilated hadronic length is $(E/m_p)\times1$\,fm. It is the scale of the internal motion of the proton, lengthened by time dilation. For $\lambda$ of the order of the Planck length, at $10^{20}$\,eV, $\kappa=1$ and $f_i=\tfrac13$, the formation length is shorter than the dilated hadronic length by a factor of about $10^5$. The formation length falls with the cube of the momentum. The dilated length grows only linearly. Sea quarks are the short-lived quark pairs inside the proton. Gluons and sea quarks carry about half of the momentum \cite{PDG2024}. They lower $\sum_if_i^8$ further and weaken the limit.

\subsection[Propagation of the cosmic rays]{Propagation of the cosmic rays}\label{si:propagation}

In this subsection we convert the external limits used in \cref{M-sec:cherenkov} into limits on $\lambda$. The Pierre Auger Collaboration writes the dispersion of a particle as
\begin{equation}\label{eq:augerdisp}
E^2-p^2=m^2+\delta_nE^{2+n}
\end{equation}
\cite[Eq.~(2.2)]{Auger2022LIV}, so that the composite nucleon of the lattice has
\begin{equation}\label{eq:deltahadSI}
\delta_{\mathrm{had},2}=2c_s\lambda^2\sum_if_i^3>0
\end{equation}
in every direction. The published fit scales this coefficient with the mass number of a nucleus \cite[Eq.~(6.3)]{Auger2022LIV}. Auger sets $\delta_\pi=2\delta_p$. The parton fractions of this paper give $\eta_\pi=\tfrac94\eta_p$ in \eqref{eq:etap}. These two factors differ by $9/8$. Therefore, the limit on $\lambda$ changes by $\sqrt{9/8}$. The limit on $\delta_{\mathrm{had},2}$ is estimated from the fitted $\delta_{\mathrm{had},0}$ by rigidity scaling with $Z=1$. This estimated limit is at $5\sigma$ \cite[Eq.~(6.4)]{Auger2022LIV}. We do not convert the muon-number bounds of \cite{Auger2026Muon}. For a purely protonic flux, Maccione et al.\ write
\begin{equation}\label{eq:maccione}
E_p^2=p^2+m_p^2+\eta_pp^4/M_{\mathrm{Pl}}^2,
\end{equation}
where $M_{\mathrm{Pl}}=1.22\times10^{19}$\,GeV is the inverse of $\ell_{\mathrm P}$ \cite[Eq.~(2.5)]{Maccione2009}. At $99\%$ confidence they find an allowed interval of $\eta_p$ about zero. Its positive end is much closer to zero than its negative end \cite[Eq.~(6.2)]{Maccione2009}. Here
\begin{equation}\label{eq:etap}
\eta_p=2c_s(\lambda/\ell_{\mathrm P})^2\sum_if_i^3,\qquad \eta_\pi=\tfrac94\eta_p.
\end{equation}
In the next subsubsection we turn these published limits into the limits on $\lambda$ stated in the article.

\subsubsection[Units, external limits and \texorpdfstring{\cref{M-fig:bounds}}{Fig.~7}]{Units, external limits and \cref{M-fig:bounds}} We use $\hbar=c=1$ and $G=\ell_{\mathrm P}^2=E_{\mathrm P}^{-2}$. Here $E_{\mathrm P}=1.22\times10^{28}$\,eV is the Planck energy \cite{PDG2024}. As a result, \cref{M-eq:cherrate,M-eq:cherlimit} contain the spacing only through $\lambda/\ell_{\mathrm P}$. In a frame in which the background metric is $\eta$, the graviton field is defined by
\begin{equation}\label{eq:fielddef}
g_{\mu\nu}=\eta_{\mu\nu}+\sqrt{32\pi G}\,h_{\mu\nu},
\end{equation}
which gives $h_{\mu\nu}$ its canonical quadratic action \cite{Donoghue1994}. The transverse-traceless polarizations are normalized to $\varepsilon_{ij}\varepsilon_{ij}=1$. The vertex $-\tfrac12\sqrt{32\pi G}\,h_{\mu\nu}T^{\mu\nu}$, with
\begin{equation}\label{eq:Tmatrixelement}
\varepsilon_{ij}\langle p'|T^{ij}|p\rangle=2\varepsilon_{ij}p^ip^j
\end{equation}
for the scalar, gives the amplitude $\sqrt{32\pi G}\,\varepsilon_{ij}p^ip^j$ used in \cref{si:cherkin}. For \cref{M-fig:bounds}, $c_s$ takes at each $\kappa$ its smallest value $a_0^s-\abs{a_1^s}/(3\sqrt3)+a_2^s/3$. This minimum lies along the threefold axes in the sense in which $I_3=-1/(3\sqrt3)$. This follows from $a_1^s<0<a_2^s$, $I_4\ge\tfrac13$ and $\abs{I_3}\le1/(3\sqrt3)$. Both bounds are attained there. The coefficient $\mathcal I$ is minimized over $2\times10^5$ random directions. The parameter $\kappa$ runs over a grid from $0.505$ to $3$. The Cherenkov curves are \eqref{M-eq:cherlimit} with this minimum of $\mathcal I$, for $E=10^{20}$\,eV and $L=1$\,Mpc. For protons they are weakened by $3^{7/4}$. The limit on $\delta_{\mathrm{had},2}$ at $5\sigma$ \cite[Eq.~(6.4)]{Auger2022LIV} reads $E_{\mathrm P}^2\,\delta_{\mathrm{had},2}<0.15$. With $\delta_{\mathrm{had},2}=2c_s\lambda^2\sum_if_i^3$ and $\sum_if_i^3=\tfrac19$ it gives $(\lambda/\ell_{\mathrm P})^2<0.67/c_s$. For a purely protonic flux we use the allowed interval of $\eta_p$ at $99\%$ confidence \cite[Eq.~(6.2)]{Maccione2009}. On the positive side it ends where the scale $M_{\mathrm{Pl}}/\sqrt{\eta_p}$ of the quartic term equals $10^3M_{\mathrm{Pl}}$. With $\eta_p=2c_s(\lambda/\ell_{\mathrm P})^2\sum_if_i^3$ it gives $\ell_{\mathrm P}/\lambda>10^3\sqrt{2c_s}/3$. The script \texttt{t10\_figures} of Online Resource~1 evaluates these limits.

\subsection[Other discretizations of the scalar]{Other discretizations of the scalar}\label{si:otherdisc}

The finite-element scalar is one member of a two-parameter family of discretizations. A scalar action that is invariant under $\mathcal G$ and connects the values of $\phi$ only along edges of the triangulation has the symbol
\begin{equation}\label{eq:familysymbol}
P_{\beta}(k)=\sum_d\beta_{n_d}(2-2\cos k\cdot d),
\end{equation}
with one weight for each number $n_d$ of unit steps. Propagation on the light cone of $g_\kappa$ at long wavelength, with the normalization of \cref{M-eq:ledgerscalar}, fixes
\begin{equation}\label{eq:betafix}
\beta_1=1-2\beta_2-\beta_3,\qquad \beta_4=-b-\beta_2-2\beta_3
\end{equation}
and leaves the weights $\beta_2$ and $\beta_3$ of the double and triple steps free. The finite-element scalar has $\beta_2=\beta_3=0$. For these weights $P_{\beta}$ is the symbol $P$ of \cref{M-eq:ledgerscalar}. The coefficient $c_s(\beta)$ of the family is linear in the free weights,
\begin{equation}\label{eq:csfamily}
c_s(\beta)=c_s+\beta_2\Bigl[\frac{56\kappa^2-40\kappa+7}{8}-\frac{\sqrt{4\kappa-1}}{2}\,I_3-\frac{I_4}{8}\Bigr]+\beta_3\Bigl[(2\kappa-1)(4\kappa-1)-\sqrt{4\kappa-1}\,I_3\Bigr],
\end{equation}
with $c_s$ from \cref{M-eq:scalarcoeffs}. For $\kappa\ge\tfrac35$ both brackets are positive in every direction. Then positive weights on the double and triple steps increase $c_s(\beta)$ in every direction. As a result, \cref{M-eq:gravmatter} continues to hold. For $\tfrac12<\kappa<\tfrac35$ the brackets are not positive in every direction. Along the threefold axes in the sense $I_3=1/(3\sqrt3)$, the second bracket is negative for $\kappa$ below about $0.58$. The first bracket is negative there for $\kappa$ below about $0.51$. For these $\kappa$ a positive weight lowers $c_s(\beta)$ in these directions (\cref{app:code}). For $\kappa\ge\tfrac35$ negative weights lower $c_s(\beta)$ in every direction. The values of the weights at which \eqref{M-eq:gravmatter} fails are those stated in the article. Below the lower of them $D_\pm(x)<0$ for $x\to0$ in \cref{eq:cherangle}. Then soft gravitons can no longer be emitted, and the limits of the article would have to be derived anew. 

\subsection[Further channels of energy loss]{Further channels of energy loss}\label{si:channels}

A constituent with $c_s>0$ can emit every massless quantum to which it couples and which propagates more slowly than it does. Suppose that quarks have the dispersion relation of the scalar. Then they emit gluons and photons at rates set by the strong coupling constant $\alpha_s$ or by the fine-structure constant $\alpha$ in place of $G$. Charged particles then undergo vacuum Cherenkov radiation \cite{ColemanGlashow1999}. This is the emission of photons by a charge that moves faster than light in vacuum. We consider photons that propagate on the light cone of $g_\kappa$. For such photons the ratio of the gravitational to the electromagnetic rate is of order $(\lambda/\ell_{\mathrm P})^2(E/E_{\mathrm P})^4/\alpha$. For $\lambda$ near the Planck length this ratio is suppressed by the fourth power of the ratio of the particle energy to the Planck energy. Therefore, at the energies of cosmic rays the electromagnetic channel dominates by many orders of magnitude. The threshold reactions of \cref{M-sec:cherenkov} are photopion production and photodisintegration. These reactions and the processes above are the basis of the established bounds on Lorentz violation of dimension six \cite{MyersPospelov2003,GagnonMoore2004,Mattingly2005,JacobsonLiberatiMattingly2006,LiberatiMaccione2009,Maccione2009}. For hadrons and coefficients of order one, these bounds place the scale of Lorentz violation above the Planck scale (\cref{M-sec:cherenkov}). The rates of these processes depend on the dispersion of the gauge bosons. Therefore, they depend on a discretization of gauge fields on the triangulation, which we do not construct. 

\section{The area Regge action}\label{si:area}
In this section we prove the first dispersive coefficient of the Lorentzian area Regge action in every direction (\cref{M-eq:areadisp,M-eq:areacoeffs,M-eq:areaface}). The proof uses exact symbolic arithmetic in $\mathbb Q(\kappa)[\sigma]$. Then we prove that $c_-^{\mathrm A}>0$ and that the strict chain $c_\pm<c_\pm^{\mathrm A}<c_s$ holds. We also give a sharp lower bound on the gap between the area and length coefficients. Finally, we compare the area and length actions exactly on the Euclidean lattices of \cite{Dittrich2024} at small tilt.

\subsection[Exact symbolic proof in \texorpdfstring{$\mathbb Q(\kappa)[\sigma]$}{Q(k)[sigma]}]{Exact symbolic proof in $\mathbb Q(\kappa)[\sigma]$}
The variables are the $50$ triangle areas per vertex. As for the length action, Schl\"afli's identity gives the second variation of the area Regge action as $\sum_\tau dA_\tau\,d\delta_\tau$. It is assembled from the phases of the triangle centroids and from the symmetric $10\times10$ matrix $R_{\mathrm A}=(\partial\theta/\partial\ell)(\partial A/\partial\ell)^{-1}$ of a simplex. Here $\partial A/\partial\ell$ is the matrix of the derivatives of the areas with respect to the squared edge lengths. The proof of \cref{M-eq:areadisp,M-eq:areacoeffs} consists of five exact algebraic steps. It uses no numerical interpolation.
\begin{enumerate}
\item \emph{Invertibility of the simplex matrix for all $\kappa>\tfrac12$.} We pass to the squared-area variables $y_\tau=\tfrac12 d(A_\tau^2)=a_\tau\,dA_\tau$ and rescale $K_{\mathrm A}$ by $\sqrt{4\kappa-1}$. This removes every radical from the simplex matrix. As a result, all $100$ entries of $\sqrt{4\kappa-1}\,R_y$ lie in $\mathbb Q(\kappa)$. We order the $10$ edges and $10$ triangles of the reference simplex lexicographically. The Jacobian $B=8\,\partial A^2/\partial\ell$ has the entries $B_{te}=2\ell_e-\sum_{j=1}^3\ell_j$ on the three edges of triangle $t$. On $\ell_{ij}=(j-i)-\kappa(j-i)^2$ its determinant is
\begin{equation}\label{eq:detB}
\det B=-16384\,\kappa(3\kappa-1)^2(4\kappa-1)^2,
\end{equation}
Therefore, the simplex matrix is invertible for every $\kappa>\tfrac12$. It is singular at the Euclidean point $\kappa=0$.
\item \emph{A complement of dimension $40$ that is invariant under reversal.} Under $x\mapsto-x$ the triangle class $(d_1,d_2)$ is exchanged with $(d_2-d_1,d_2)$. The $50$ classes form $25$ such pairs. No class is fixed. Hence $K_{\mathrm A}(-k)=P K_{\mathrm A}(k)P^{\top}$, where $P$ is the permutation matrix of the exchange. The area strains $V_{\mathrm A}$ induced by the metric are even under $P$. By \eqref{eq:detB} they have rank $10$. We choose the complement $W_{\mathrm A}=W_+\oplus E_-$. It consists of all $25$ combinations odd under $P$ and of $15$ even combinations that complete $V_{\mathrm A}$. This complement is invariant under the reversal. The Schur complement $Q_{\mathrm A}(k)=V_{\mathrm A}^{\dagger}K_{\mathrm A}V_{\mathrm A}-V_{\mathrm A}^{\dagger}K_{\mathrm A}W_{\mathrm A}(W_{\mathrm A}^{\dagger}K_{\mathrm A}W_{\mathrm A})^{-1}W_{\mathrm A}^{\dagger}K_{\mathrm A}V_{\mathrm A}$ then satisfies $Q_{\mathrm A}(-k)=Q_{\mathrm A}(k)$ identically. Its odd terms $Q_{\mathrm A,1}$ and $Q_{\mathrm A,3}$ vanish. The eigenpolarizations are linear.
\item \emph{Nondegeneracy of $S_0=W_{\mathrm A}^{\top}K_{\mathrm A,0}W_{\mathrm A}$ for every $\kappa>\tfrac12$.} We use this rational basis and the rescaling of the first step. Exact symbolic evaluation then gives
\begin{equation}\label{eq:detS0}
\det S_0=C\,\frac{(2\kappa-1)^2(4\kappa+1)^2(28\kappa^2-6\kappa-1)^3}{\kappa^{23}(3\kappa-1)^{36}(4\kappa-1)},
\end{equation}
where $C$ is a positive integer independent of $\kappa$. Only its sign is used. The positive root of $28\kappa^2-6\kappa-1$ is $(3+\sqrt{37})/28\approx0.324<\tfrac12$. Thus, $S_0$ is invertible for all $\kappa>\tfrac12$. As a consequence, the branches of all radicals are fixed by continuity on this connected interval. Here $\det S_0$ vanishes as $(2\kappa-1)^2$. Therefore, the range of $k$ in which the area expansion holds as $\kappa$ approaches $\tfrac12$ remains open.
\item \emph{Leading kinetic normalization $Q_{\mathrm A,2}=Q_2$.} For area variables we have $K_{\mathrm A,1}\neq0$. Therefore, the term of second order of the Schur complement has a second piece, $Q_{\mathrm A,2}=V_{\mathrm A}^{\dagger}K_{\mathrm A,2}V_{\mathrm A}-(W_{\mathrm A}^{\dagger}K_{\mathrm A,1}V_{\mathrm A})^{\dagger}S_0^{-1}(W_{\mathrm A}^{\dagger}K_{\mathrm A,1}V_{\mathrm A})$. Let $J(k)$ be the map from the $15$ edge variations to the area variations. On a flat background the chain rule gives $J(k)^{\dagger}K_{\mathrm A}(k)J(k)=K_{\mathrm L}(k)$ on all compatible edge variations. Every affine metric perturbation is locally the symmetrized gradient of a quadratic vertex displacement. Such a perturbation has zero linearized deficit angles. Therefore, its residual in the area variables starts at order $k^2$. Its relaxation through $S_0^{-1}$ changes the quadratic action only at order $k^4$. This proves $Q_{\mathrm A,2}=Q_2=-\tfrac14\sqrt{4\kappa-1}\,\FP_{g_\kappa}$ identically in $\kappa>\tfrac12$. We checked the orders in this step at $\kappa=1$ with \texttt{t13\_fd\_action.py}. The check uses the ten-dimensional image of the metric strains in the fifty area amplitudes and a vector orthogonal to that image. \begin{center}\begin{tabular}{@{}ll@{}}\toprule block of $K_{\mathrm A}$ & order in $k$\\ \midrule metric--metric & $2$\\ metric--complement & $2$\\ complement--complement & $0$\\ \bottomrule\end{tabular}\end{center} Therefore, the Schur correction built from the metric--complement block begins at order $k^4$. It does not enter $Q_{\mathrm A,2}$. On the metric strains, $T^{\dagger}K_{\mathrm A}T$ and the length Hessian agree to about $2\times10^{-11}$ at the covector used in that script. These orders illustrate the step at $\kappa=1$. The proof for every $\kappa>\tfrac12$ is the chain-rule argument above. The count of five Weyl invariants in the next step fixes the number of coefficients. It does not replace the evaluation on the twenty directions.
\item \emph{Symmetry lemma for the Weyl tensor, and determination by twenty directions in $\mathbb Q(\kappa)[\sigma]$.} We consider a quadratic lattice action at dimension six that is invariant under the group $\mathcal G$ of order $48$ and under vertex displacements. Such an action corresponds to a $\mathcal G$-invariant quadratic form on the ten components of the Weyl tensor $C_{abcd}$. The reversal $x\mapsto -x$ acts trivially on tensors of rank four, since $(-1)^4=1$. Therefore, the group $\mathcal G$ acts on the Weyl tensors only through the tetrahedral group $T_d$ of order $24$. This group acts on the spatial slice $\one^\perp$. In the rest frame of $\one$ the Weyl tensor splits into its electric part $E_{ij}=C_{0i0j}$ and its magnetic part $B_{ij}=\tfrac12\epsilon_{ikl}C_{0j}{}^{kl}$. Both are traceless symmetric $3\times3$ tensors with five components. The magnetic part $B$ is a pseudotensor. It transforms with an extra factor $\det R=\pm1$. Under $T_d$ the space $\operatorname{Sym}^2_0(\R^3)$ decomposes as $\mathbf{E}\oplus\mathbf{T}_2$, with dimensions $2$ and $3$. Thus, $E\cong\mathbf{E}\oplus\mathbf{T}_2$. Since $\mathbf{E}\otimes A_2\cong\mathbf{E}$ and $\mathbf{T}_2\otimes A_2\cong\mathbf{T}_1$, the magnetic part decomposes as $B\cong\mathbf{E}\oplus\mathbf{T}_1$. All four irreducible summands are real. Therefore, by Schur's lemma the space $\operatorname{Sym}^2(E\oplus B)^{T_d}$ of invariant quadratic forms has the dimension $\dim\operatorname{Sym}^2(E)^{T_d}+\dim\operatorname{Sym}^2(B)^{T_d}+\dim\operatorname{Hom}_{T_d}(E,B)=2+2+1=5$. There are two invariants in $E$, two in $B$, and one parity-odd invariant that pairs $\mathbf{E}\subset E$ with $\mathbf{E}\subset B$. The Lorentz-invariant scalar $C^2=8(\tr E^2-\tr B^2)$ vanishes for linearized plane waves on shell in four dimensions. Removing it leaves four independent parameters on shell. They match $(a_0,a_1,a_2,s)$ in \eqref{M-eq:dispersion}. The parity-odd invariant gives the non-reciprocity term $a_1 I_3$. Separately, $\tr M^{\mathrm A}$ and $\det M^{\mathrm A}$ are $T_d$-invariant polynomials in $I_3$ and $I_4$ of degrees at most $8$ and $16$. They belong to spaces of dimensions $6$ and $17$. We evaluated both components of $\tr M^{\mathrm A}$ and $\det M^{\mathrm A}$ symbolically at $20$ integer directions. Here the two components are taken along $1$ and along $\sigma$, with $\sigma^2=(4\kappa-1)\abs v^2$. At these directions the evaluation matrices have the exact ranks $6$ and $17$. The residuals vanish identically in $\kappa$ at all $20$ directions. The face-axis matrix elements \eqref{M-eq:areaface} fix the labels of the polarizations. Here $H_+$ is the faster polarization and $H_\times$ the slower one.
\end{enumerate}
\Cref{M-tab:values} collects the numerical values at $\kappa=1$ and $\kappa=2$ and the Standard-Model Extension coefficients of dimension six. At $\kappa=2$, the exact face-axis coefficients $\tfrac{547}{72}\approx7.5972$ and $\tfrac{18611}{2376}\approx7.8329$ agree with the finite-$\abs q$ extrapolations ($7.56$--$7.79$).

\subsection[Positivity and strict full-sphere ordering]{Positivity and strict full-sphere ordering}
\emph{Strict positivity $c_-^{\mathrm A}(\hat n)>0$.} We write $D=(4\kappa+1)(28\kappa^2-6\kappa-1)$ and $y=2\kappa-1>0$. Then $\abs{a_1^{\mathrm A}}=\sqrt{4\kappa-1}/[4(4\kappa+1)]\le1/(8\sqrt2)<\tfrac14$ and $\abs{I_3}\le1/(3\sqrt3)<\tfrac15$. Hence $\abs{a_1^{\mathrm A}I_3}\le1/(24\sqrt6)<\tfrac1{20}$. Together with $R\le2$ this gives
\begin{equation}\label{eq:areapos_cert}
c_-^{\mathrm A}(\hat n)\ge a_0^{\mathrm A}-\abs{a_2^{\mathrm A}}-s^{\mathrm A}-\tfrac1{20}.
\end{equation}
In ascending powers of $y$, the polynomials $7680\,D\,(a_0^{\mathrm A}\pm a_2^{\mathrm A}-s^{\mathrm A}-\tfrac1{20})$ have the positive integer coefficients $(8064,79104,270528,401344,269120,67200)$ for the upper sign and $(7584,79264,278368,413024,273920,67200)$ for the lower sign. Since $D>0$, this proves $c_-^{\mathrm A}(\hat n)>0$ for every $\hat n\in S^2$ and every $\kappa>\tfrac12$.

\emph{Sharp length--area gap \eqref{M-eq:arealengthgap}.} We write $c_-^{\mathrm A}-c_+=(a_0^{\mathrm A}-a_0)+(a_1-a_1^{\mathrm A})I_3+(a_2^{\mathrm A}-a_2)I_4-\tfrac12(s^{\mathrm A}+s)R$. Here $a_1-a_1^{\mathrm A}=4\kappa^2\sqrt{4\kappa-1}/(4\kappa+1)>0$. The inequalities $R\le1+I_4$ and $\abs{I_3}\le(1-I_4)/(2\sqrt3)$ bound $c_-^{\mathrm A}-c_+$ from below by a linear function of $I_4\in[\tfrac13,1]$. Its value at $I_4=1$ is $c^{\mathrm A}(H_\times)-c(H_+)=2\kappa^2(4\kappa-1)/(4\kappa+1)\equiv\Delta_{\mathrm{AL}}$. At $I_4=\tfrac13$, the excess over $\Delta_{\mathrm{AL}}$ splits as $F_{\mathrm{rat}}-F_{\mathrm{rad}}$ with
\begin{equation}\label{eq:al_gap_proof}
F_{\mathrm{rat}}=\frac{2\kappa^2(280\kappa^4-138\kappa^3-24\kappa^2+22\kappa-3)}{3(2\kappa-1)(4\kappa+1)(28\kappa^2-6\kappa-1)}>0,\qquad
F_{\mathrm{rad}}=\frac{4\kappa^2\sqrt{4\kappa-1}}{3\sqrt3\,(4\kappa+1)},
\end{equation}
and $[12(2\kappa-1)(4\kappa+1)(28\kappa^2-6\kappa-1)]^2(F_{\mathrm{rat}}^2-F_{\mathrm{rad}}^2)$ is a degree-$12$ polynomial in $y=2\kappa-1$ with all $13$ coefficients strictly positive. This was verified symbolically in Online Resource~1. Hence $c_-^{\mathrm A}(\hat n)-c_+(\hat n)\ge2\kappa^2(4\kappa-1)/(4\kappa+1)>0$ everywhere on $S^2$. The bound is attained only on the face axes.

\emph{Area--scalar ordering.} We write $c^{\mathrm{A}}_+(\hat n)-c_s(\hat n)=\Lambda_0^{\mathrm{A}}-\Lambda_1^{\mathrm{A}}I_3+\Lambda_2^{\mathrm{A}}I_4+\tfrac12 s^{\mathrm{A}}R$. Here $\Lambda_j^{\mathrm{A}}=a_j^{\mathrm{A}}-a_j^s$ and $R=\sqrt{(1+I_4)^2-48I_3^2}\le1+I_4$. From \cref{M-eq:scalarcoeffs,M-eq:areacoeffs}, $\Lambda_1^{\mathrm{A}}=\kappa\sqrt{4\kappa-1}/(4\kappa+1)>0$ for every $\kappa>\tfrac12$. The same two inequalities (\cref{app:code}) bound $c^{\mathrm{A}}_+-c_s$ from above by a linear function of $I_4\in[\tfrac13,1]$:
\begin{equation}\label{eq:area_scalar_bound}
c^{\mathrm{A}}_+-c_s \le \Lambda_0^{\mathrm{A}}+\tfrac12 s^{\mathrm{A}}+\frac{\Lambda_1^{\mathrm{A}}}{2\sqrt3}+\Bigl(\Lambda_2^{\mathrm{A}}+\tfrac12 s^{\mathrm{A}}-\frac{\Lambda_1^{\mathrm{A}}}{2\sqrt3}\Bigr)I_4 \le \max(E_1,E_{1/3}),
\end{equation}
where $E_1=\Lambda_0^{\mathrm{A}}+\Lambda_2^{\mathrm{A}}+s^{\mathrm{A}}$ (attained at $I_4=1$) and $E_{1/3}=E_{1/3,\mathrm{rat}}+E_{1/3,\mathrm{rad}}$ with $E_{1/3,\mathrm{rat}}=\Lambda_0^{\mathrm{A}}+\tfrac13\Lambda_2^{\mathrm{A}}+\tfrac23 s^{\mathrm{A}}$ and $E_{1/3,\mathrm{rad}}=\Lambda_1^{\mathrm{A}}/(3\sqrt3)$ (at $I_4=\tfrac13$). We set $\kappa=\tfrac12+\varrho$ with $\varrho>0$ and obtain
\begin{equation}\label{eq:area_scalar_pos}
\begin{gathered}
E_1=-\frac{(2\varrho+1)(4\varrho+1)(108\varrho^2+104\varrho+15)}{24(4\varrho+3)(28\varrho^2+22\varrho+3)}<0,\\
E_{1/3,\mathrm{rat}}=-\frac{(2\varrho+1)(1296\varrho^3+1516\varrho^2+448\varrho+39)}{72(4\varrho+3)(28\varrho^2+22\varrho+3)}<0,
\end{gathered}
\end{equation}
and the difference $E_{1/3,\mathrm{rat}}^2-E_{1/3,\mathrm{rad}}^2=(2\varrho+1)^2(6\varrho+1)(279936\varrho^5+583168\varrho^4+433688\varrho^3+140236\varrho^2+20346\varrho+1089)/[5184(4\varrho+3)^2(28\varrho^2+22\varrho+3)^2]>0$ for every $\varrho>0$. This proves that $E_{1/3}<0$ as well. Hence $c_s(\hat n)-c^{\mathrm{A}}_+(\hat n)\ge\min(-E_1,-E_{1/3})>0$ in every direction $\hat n\in S^2$ and for every $\kappa>\tfrac12$. This completes the proof of the strict chain \eqref{M-eq:fullchain}.

\subsection[Small-tilt Euclidean comparison]{Small-tilt Euclidean comparison}
On the Euclidean side the area computation is directly comparable with the tilted hypercubic lattices $\lambda(e_a+t_{\mathrm D}\one)$ of \cite{Dittrich2024}. These lattices correspond to our backgrounds with
\begin{equation}\label{eq:tiltmap}
\kappa=-2t_{\mathrm D}(1+2t_{\mathrm D}).
\end{equation}
At $t_{\mathrm D}=0$ ($\kappa=0$) the Jacobian $\partial A/\partial\ell$ of every simplex has rank nine, with the hyper-diagonal as null vector \cite[Eq.~(4.3)]{Dittrich2024}. Therefore, areas do not determine edge lengths to first order. On the branch $\sqrt{-1}=i$ both actions have the same continued coefficients $(\tfrac1{48},-\tfrac i4,\tfrac1{48},0)$ at $\kappa=0$. Expanding the difference of \cref{M-eq:areacoeffs} and \cref{M-eq:coeffs} about $\kappa=0$ gives
\begin{equation}\label{eq:smallkappa_area}
a_0^{\mathrm{A}}-a_0=-\tfrac{19}{3}\kappa^2+O(\kappa^3),\qquad
a_2^{\mathrm{A}}-a_2=\tfrac{5}{3}\kappa^2+O(\kappa^3),\qquad
\frac{a_1^{\mathrm{A}}-a_1}{\sqrt{4\kappa-1}}=-4\kappa^2+O(\kappa^3),
\end{equation}
together with $s^{\mathrm{A}}(\kappa)=\tfrac16\kappa-\tfrac{11}{3}\kappa^2+O(\kappa^3)$ and $s(\kappa)=-\tfrac16\kappa+\kappa^2+O(\kappa^3)$. We verified these expansions directly against the continued Euclidean Bloch Hessian at $t_{\mathrm D}=10^{-3}$, $5\times10^{-3}$ and $10^{-2}$. We substitute \eqref{eq:tiltmap} into the face-axis splitting $2s$ in the fixed frame. This gives the expansions \eqref{M-eq:tiltswap}, $2s^{\mathrm A}=-\tfrac23 t_{\mathrm D}-\tfrac{92}{3}t_{\mathrm D}^2+O(t_{\mathrm D}^3)$ and $2s=\tfrac23 t_{\mathrm D}+\tfrac{28}{3}t_{\mathrm D}^2+O(t_{\mathrm D}^3)$. Therefore, along a face axis at small tilt $t_{\mathrm D}>0$ the two actions have the same \emph{unordered} pair of eigenvalues through order $t_{\mathrm D}$. The cross-matched differences are $c^{\mathrm{A}}(H_+)-c(H_\times)=-\tfrac{88}{3}t_{\mathrm D}^2+O(t_{\mathrm D}^3)$ and $c^{\mathrm{A}}(H_\times)-c(H_+)=-8t_{\mathrm D}^2+O(t_{\mathrm D}^3)$. This is consistent with the convergence at order $t_{\mathrm D}^2$ and with the agreement at $\kappa=0$ found in \cite[Eq.~(5.6)]{Dittrich2024}. The \emph{signed} splitting of a fixed polarization reverses sign already at linear order in the tilt. The authors of \cite{Dittrich2024} noted that the tilt might contain a correction of lower order in $\lambda$. This linear term is that correction. In the zero-tilt limit the same reference gives a correction of relative order $\lambda^4$. This correction is quadratic in the curvature and does not shift the frequencies to first order. The Lorentzian backgrounds $\kappa>\tfrac12$ lie far from $\kappa=0$. On them the difference between the two actions is of order one. 

\section{Computational methods}\label{app:code}

In this section we describe how the statements of the article and of this supplementary information were computed and checked. The code is provided as Online Resource~1 (\texttt{ESM\_1.zip}). Its README lists each script, the statement that it checks and its output. The README also states the versions of Python and of its libraries with which all outputs were produced. The file \texttt{SHA256SUMS.txt} gives the SHA-256 checksum of every file of the archive.

\subsection[Status of the results]{Status of the results} The statements fall into three classes. The first class is exact for every $\kappa>\tfrac12$. In these statements $\kappa$ is kept as a symbol, or the result is proved analytically. This class contains the leading-order form \eqref{M-eq:leading}, the length Regge dispersion relation \eqref{M-eq:dispersion} with the coefficients \eqref{M-eq:coeffs} and its special cases \eqref{M-eq:faceaxis} and \eqref{M-eq:nonrecip}, the area Regge dispersion relation \eqref{M-eq:areadisp} with the exact closed-form coefficients \eqref{M-eq:areacoeffs} and \eqref{M-eq:areaface} (proved symbolically in $\mathbb Q(\kappa)[\sigma]$ at the $20$ directions of \cref{si:area}, together with \eqref{eq:detB} and \eqref{eq:detS0}), the coefficients \eqref{M-eq:scalarcoeffs} of the finite-element scalar, the strict positivity $c_-^{\mathrm A}>0$ and full-sphere chain \eqref{M-eq:gravmatter}, \eqref{M-eq:arealengthgap}, \eqref{M-eq:fullchain}, and the coupling \eqref{eq:dSphi_GR} of the scalar to the metric strains. The azimuthal lower bound \eqref{M-eq:cherbound} does not belong to this exact class. At the order kept the cross term drops because $\mathcal V_\varepsilon$ is the collinear value. The archive does not sample its azimuth. The discrete Ward identity remains open. The second class is exact at $\kappa=\tfrac34$, $1$, $\tfrac54$ and $2$. It contains the numbers of zero modes at the corners of the Brillouin zone. The third class is numerical. It contains the frequencies at finite wave number, the smallest non-gauge eigenvalue at a zone corner, the direct checks on Euclidean lattices of finite tilt, the coefficients on strained backgrounds (\cref{tab:strain}), the thresholds of the scalar weights after \eqref{eq:csfamily}, and the range and minimum of $\mathcal I$.

On the backgrounds $g_\kappa$ all $24$ simplices of a cell are isometric. This is because the permutations of the axes map them onto each other and preserve $g_\kappa$. The edge $(i,j)$ of every simplex contains $j-i$ unit steps. Therefore, the areas and dihedral angles are evaluated once. They are evaluated as functions of the ten squared edge lengths of a reference simplex. The areas follow from the Gram matrices of the edge vectors. These are the matrices of the scalar products of the edge vectors. The dihedral angles follow from the barycentric gradients \cite{Hartle1985}. These are the gradients of the affine functions that equal one at one corner of a simplex and zero at the others.

\subsection[Symbolic computation in \texorpdfstring{$\kappa$}{k}]{Symbolic computation in $\kappa$} We computed the first derivatives of the areas and dihedral angles in closed form, with $\kappa$ kept as a symbol. Each derivative is a rational function of $\kappa$ times a product of the radicals $\sqrt2$, $\sqrt3$, $\sqrt{2\kappa-1}$, $\sqrt{3\kappa-1}$ and $\sqrt{4\kappa-1}$. Therefore, all subsequent algebra was carried out exactly in the field generated by these radicals over the rational functions of $\kappa$. For Regge's weight the Bloch Hessian is 
\begin{equation}\label{eq:Kstructure}
K=\tfrac12\sum_\tau\bigl(\bar\psi_\tau\phi_\tau^{\top}+\bar\phi_\tau\psi_\tau^{\top}\bigr),
\end{equation}
where the sum runs over the $50$ translation classes $\tau$ of hinges. The vectors $\phi_\tau(k),\psi_\tau(k)\in\mathbb C^{15}$ are defined by
\begin{equation}\label{eq:phipsi}
dA_{\tau+x}[u]=\operatorname{Re}\bigl(e^{ik\cdot x}\phi_\tau^{\top}U\bigr),\qquad
d\delta_{\tau+x}[u]=\operatorname{Re}\bigl(e^{ik\cdot x}\psi_\tau^{\top}U\bigr)
\end{equation}
for the edge field of Section~\ref{M-sec:setting}. The Taylor coefficients of $K$ follow from the exact expansion of the phases. In this form we verified that $V^{\top}K_2V$ equals \eqref{M-eq:leading} on the ten-dimensional space of strains for a symbolic covector $k$. We also verified that $K_0$ is $\sqrt{4\kappa-1}$ times a rational matrix. Therefore, the Schur complement \eqref{M-eq:schur} is obtained exactly with a rational complement $W$. The complement $W$ used in the computations spans the orthogonal complement of the metric vectors in $\mathbb R^{15}$. It is rational and independent of $\kappa$. With this complement, $W^{\top}K(0)\,W$ splits under $T_d$ into a three-dimensional and a two-dimensional block. The three-dimensional block is a multiple of the identity with the eigenvalue $-2(2\kappa-1)/\sqrt{4\kappa-1}$. This eigenvalue vanishes at $\kappa=\tfrac12$. Therefore, $W^{\top}K(0)W$ loses rank three at this point. The two-dimensional block has the eigenvalues $\bigl[8-23\kappa\pm(1585\kappa^2-632\kappa+64)^{1/2}\bigr]/(2\sqrt{4\kappa-1})$. Their product is $-66\kappa$. Hence one non-metric direction is a zero mode of $K(0)$ on the Euclidean background $\kappa=0$. We then computed the quartic matrix \eqref{M-eq:Mmatrix} with $\kappa$ symbolic along the face, twofold and threefold axes. These axes give \eqref{M-eq:faceaxis}, \eqref{M-eq:nonrecip} and the four functions \eqref{M-eq:coeffs}. We also computed it along rational unit directions. At each of them its trace and determinant agree with \eqref{M-eq:dispersion} identically in $\kappa$. On the sphere the trace is a $T_d$-invariant polynomial of degree at most eight. The determinant is such a polynomial of degree at most sixteen. As polynomials in $I_3$ and $I_4$ they belong to spaces of dimensions six and seventeen. We used twenty rational directions at which the values of a polynomial from either space determine the polynomial. At these directions the evaluation matrices of the two spaces have the ranks six and seventeen. This was verified in exact arithmetic. The agreement at these directions is the proof of \cref{M-eq:dispersion} given in \cref{M-sec:closedform}. The evaluation matrices of the two polynomial spaces at these directions contain no $\kappa$. Therefore, the rank condition holds for every $\kappa$. As a further check, we obtained the frequencies as the zeros of the full Bloch Hessian at finite $\abs q$ and extrapolated them to $\abs q\to0$. The displacement zero modes were removed by adding a positive multiple of $\Gamma\Gamma^{\dagger}$.

\subsection[Euclidean check and zone-corner modes]{Euclidean check and zone-corner modes} The program that gives \eqref{M-eq:leading} for $\kappa>\tfrac12$ also gives $Q_2=-\tfrac14\sqrt{\abs{\det g_\kappa}}\,\FP_{g_\kappa}$ for $0\le\kappa<\tfrac14$. At $\kappa=0$ this is the result of \cite{RocekWilliams1981}. We counted the zero modes at the fifteen corners $k=\pi d$, $d\in\{0,1\}^4\setminus\{0\}$, in exact arithmetic. Their number is the nullity of the Bloch Hessian minus the rank of the displacement fields. At $\kappa=1$ we counted them at all corners. At $\kappa=\tfrac34$, $\tfrac54$ and $2$ we counted them at the corners $\pi e_0$, $\pi(e_2+e_3)$, $\pi(\one-e_0)$ and $\pi\one$. There is one such corner in each class under $\mathcal G$. The phases at a corner are fourth roots of unity. Therefore, the Hessian lies in the field generated by the five radicals and $i$. We computed the smallest non-gauge eigenvalue at the corner $\pi e_0$ numerically at twelve values of $\kappa$ between $0.55$ and $3$, including $\kappa=1$. At $\kappa=1$ it grows quadratically with the distance from the corner along random directions.

\subsection[Finite wavelength]{Finite wavelength} \Cref{M-fig:finitek} shows the frequencies of the full Bloch Hessian at $\kappa=1$ along the face axis and along a threefold axis in both senses. At fixed $q$ they are located as the values of $\omega$ at which the number of negative eigenvalues of the Hessian changes. The coefficients $(\omega/\abs q-1)/\abs q^2$ approach the coefficients of \cref{M-eq:dispersion,M-eq:faceaxis} as $\abs q\to0$. The frequencies in the two senses of the threefold axis differ at every wave number shown. The differences between the symbols and the lines at the largest wave numbers shown are of the next order in $\abs q^2\lambda^2$.

\subsection[Strained backgrounds, scalar field and Euclidean limit]{Strained backgrounds, scalar field and Euclidean limit}
On a constant metric $g$ the $24$ simplices of a cell are not isometric. In this case the Bloch Hessian is assembled from the areas, dihedral angles and their first and second derivatives of each simplex. We consider nine random strains of size $0.05$ about $g_\kappa$ at $\kappa=\tfrac34$, $1$ and $2$. For these strains $Q_2=-\tfrac14\sqrt{\abs{\det g}}\,\FP_g$ holds to machine precision. The quartic matrix on the cone of $g$ is evaluated in a covector frame that is orthonormal for $g^{-1}$. The time covector of this frame is along $\one$. The spatial covectors are obtained from the projected face covectors by symmetric orthonormalization \cite{Lowdin1950}. The first-order changes of \cref{sec:strained} are obtained by numerical differentiation (\cref{tab:strain}). Their projections on $Y_{jm}$ and ${}_{\pm4}Y_{jm}$ use a Gauss--Legendre grid of $14\times28$ directions \cite{StoerBulirsch2002}. This grid integrates products of harmonics with $j\le8$ exactly. The same projection at $\eps=0$ reproduces all coefficients of \cref{M-eq:sme}. The finite-element symbol of the scalar was obtained with $\kappa$ symbolic from the barycentric gradients of the $24$ simplices. For the Euclidean limit we evaluated the Taylor coefficients of $K(k)$ as polynomials in a complex covector. This was done at three values of $\kappa$ that approach zero by successive factors of ten. They are evaluated on complex null covectors $k=\tfrac i2\,\omega\one+q$, because $W^{\top}K(0)W$ is singular at $\kappa=0$. The two eigenvalues of the quartic form approach each other linearly in $\kappa$. Along one direction their difference shrinks by about a factor of ten when $\kappa$ does. These values agree to five digits with \cref{M-eq:dispersion,M-eq:coeffs} continued with $\sqrt{4\kappa-1}=i\sqrt{1-4\kappa}$. The same holds for further values of $\kappa$ up to $0.2$ along the face axis and along the threefold axis in both senses.

\subsection[Proof of \texorpdfstring{\cref{M-eq:gravmatter}}{Eq.~(40)}]{Proof of \cref{M-eq:gravmatter}} We write $c_\pm-c_s=\Lambda_0-\Lambda_1I_3+\Lambda_2I_4\pm\tfrac12sR$. Here $\Lambda_0=a_0-a_0^s$, $\Lambda_1=a_1-a_1^s=\kappa\sqrt{4\kappa-1}$, $\Lambda_2=a_2-a_2^s$ and $R=\sqrt{(1+I_4)^2-48I_3^2}\le1+I_4$. We denote $z_a=\hat n_a^2$. Then the elementary symmetric functions are $\Sigma_1=1$, $\Sigma_2=\tfrac12(1-I_4)$ and $\Sigma_3=I_3^2$. The identity $\Sigma_2^2-3\Sigma_1\Sigma_3=\tfrac12\bigl[(z_1z_2-z_2z_3)^2+(z_2z_3-z_3z_1)^2+(z_3z_1-z_1z_2)^2\bigr]\ge0$ gives $I_4\le1-2\sqrt3\,\abs{I_3}$. Since $\Lambda_2+\tfrac12s=\kappa(10\kappa^2-6\kappa+1)/[4(2\kappa-1)]>0$,
\begin{equation}\label{eq:gmproof}
c_\pm-c_s\le \Lambda_0+\tfrac12s+\bigl(\Lambda_2+\tfrac12s\bigr)I_4+\Lambda_1\abs{I_3}\le \Lambda_0+\Lambda_2+s-\bigl[2\sqrt3\bigl(\Lambda_2+\tfrac12s\bigr)-\Lambda_1\bigr]\abs{I_3}.
\end{equation}
The bracket $2\sqrt3\bigl(\Lambda_2+\tfrac12s\bigr)-\Lambda_1$ is positive for every $\kappa>\tfrac12$. Since $\Lambda_2+\tfrac12s$ and $\Lambda_1$ are positive, the bracket is positive if $12(\Lambda_2+\tfrac12s)^2-\Lambda_1^2$ is. We set $\kappa=\tfrac12+\varrho$. Then this difference is a polynomial in $\varrho$ with positive coefficients divided by $256\varrho^2$. Hence $c_\pm-c_s\le \Lambda_0+\Lambda_2+s=-\tfrac12\kappa(4\kappa-1)$. Equality holds only for $I_3=0$, $I_4=1$ and the upper sign, that is, for $H_+$ along the face axes. This proves \eqref{M-eq:gravmatter}.

\subsection[Area Regge action]{Area Regge action} The Bloch Hessian of the area Regge action is assembled from the symmetric matrix $R=(\partial\theta/\partial\ell)(\partial A/\partial\ell)^{-1}$ of a reference simplex and from the phases of the $50$ area variables. These variables are attached to the centroids of the triangle classes. As for the length action, a positive multiple of $\Gamma\Gamma^{\dagger}$ is added to the Hessian to remove the zero modes of the vertex displacements. The frequencies near the light cone are located from the changes of the inertia of this matrix at $\abs q\lambda=0.02$, $0.03$, $0.045$, $0.06$ and $0.08$. The ratio $(\omega/\abs q-1)/\abs q^2$ is then extrapolated linearly in $\abs q^2$. \subsection[Short wavelengths and zone corners]{Short wavelengths and zone corners} The band edge and the complex frequencies of the scalar follow from its symbol written as a polynomial of degree eight in $z$. The real frequencies of the graviton at finite $\abs q$ are located from the inertia of the full Bloch Hessian in the window $0.02<\omega/\abs q<2$. At the corner $k=\pi e_0$ the null vector is computed on the complement of the displacement directions. Its dispersion follows from the smallest non-gauge eigenvalue at nearby covectors. These computations use the code of Online Resource~1. There the derivatives of areas and angles are obtained by the complex-step method \cite{SquireTrapp1998}. This numerical differentiation uses a small imaginary increment and avoids the rounding error of differences. In a separate check we take finite differences of the action $S=\sum_h A_h\delta_h$ itself. The areas and the dihedral angles are taken from the Gram matrix. The second derivative along a variation $u$ of the fifteen squared edge lengths is the central difference $(S(h)+S(-h)-2S(0))/h^2$ with $h=10^{-4}$. We use three random variations at $\kappa=\tfrac34$, $1$ and $2$. On them this derivative equals $u^{\top}K(0)u$ with a relative difference of at most $3\times10^{-4}$ (\texttt{t13\_fd\_action.py}). The two calculations share the Gram geometry. They do not share the derivative assembly of $K$. The archive has not been deposited. It has no repository DOI. With these derivatives the code reproduces \cref{M-eq:faceaxis,M-eq:nonrecip} to the rounding accuracy of double-precision arithmetic.

\subsection[Comparison with the hypercubic lattice]{Comparison with the hypercubic lattice} At $\kappa=0$ and random real $k$, the entries of $K(k)$ in the row and column of the hyper-diagonal step vanish. The block of the body diagonals equals $-\tfrac12$ times the identity. Both statements hold to the rounding accuracy of the computation. For complex covectors the phases $e^{\pm ik\cdot y}$ of the Bloch amplitudes are continued as two independent analytic functions of $k$. They are not treated as complex conjugates of each other. This gives the analytic continuation of $K(k)$. We add a positive multiple of $\Gamma\Gamma^{\dagger}$ to the Hessian and delete the row and column of the step $\one$. At covectors $k=\tfrac i2\omega\one+q$ on $\Delta_{\mathrm L}(k)=0$, with $\abs q=0.1$, $0.4$ and $1$, this matrix has two singular values that vanish to machine precision. On the continuum cone $\sum_ak_a^2=0$ at $\abs q=1$ none of its singular values vanishes. The smallest one lies far above the rounding level. Therefore, the zero modes lie on the surface $\Delta_{\mathrm L}(k)=0$ and off the continuum cone. The lattice vectors $\lambda(e_a+t_{\mathrm D}\one)$ of \cite[Eq.~(4.1)]{Dittrich2024} have the Gram matrix $\lambda^2[I+(2t_{\mathrm D}+4t_{\mathrm D}^2)\one\one^{\top}]$. This matrix is $g_\kappa$ with $\kappa=-2t_{\mathrm D}(1+2t_{\mathrm D})$. The simplices of the tilted lattice are the Kuhn simplices. At $\kappa=0$ the Jacobian $\partial A/\partial\ell$ of each simplex has rank nine, with the hyper-diagonal as null vector, as in \cite[Eq.~(4.3)]{Dittrich2024}. We took a sequence of tilted lattices whose tilt $t_{\mathrm D}$ decreases toward zero over three decades. On each of them the quartic coefficients follow from the exact Taylor series in $\abs q$ of the continued Bloch Hessians, of the map from lengths to areas, and of the Schur complement over a fixed complement of the metric directions. The series are evaluated on the transverse-traceless pair at complex null covectors. The length action reproduces \cref{M-eq:coeffs} continued to the same $\kappa$ to all printed digits. The area coefficients are smaller than the length ones by an amount that decreases as the square of the tilt over the whole sequence. The larger of the two differences is approximately $29\,t_{\mathrm D}^2$, $30\,t_{\mathrm D}^2$ and $23\,t_{\mathrm D}^2$ along the face, twofold and threefold axes. Along the threefold axes the difference also has an imaginary part about eight times smaller. The same series at $\kappa=1$ reproduces \cref{M-eq:faceaxis,M-eq:nonrecip} and the area Regge coefficients of \cref{M-sec:area}.

\subsection[Other discretizations of the scalar]{Other discretizations of the scalar} We consider the edge-local scalars of \cref{M-sec:cherenkov}. For them we verified symbolically in $\kappa$, $\beta_2$ and $\beta_3$ that the term of second degree in $k$ of the symbol is $\abs q^2-\omega^2$. On the light cone we have $k\cdot e_a=\tfrac12\sqrt{4\kappa-1}+\check q_a$. There the coefficient is $c_s(\beta)=-\tfrac1{24}\sum_d\beta_{n_d}(k\cdot d)^4$, as for the finite-element scalar. Its derivatives with respect to $\beta_2$ and $\beta_3$ were obtained in the form $A_0+A_1I_3+A_2I_4$ exactly at three rational directions. They were confirmed at four more directions. The member $\beta_2=\beta_3=0$ reproduces \cref{M-eq:scalarcoeffs}. Since $I_4\le1-2\sqrt3\,\abs{I_3}$ and $I_4\ge\tfrac13$, the attainable values of $(I_3,I_4)$ lie in the triangle with the vertices $(0,1)$ and $(\pm1/(3\sqrt3),\tfrac13)$. These vertices correspond to the face and threefold axes. The brackets of \cref{eq:csfamily} are linear in $I_3$ and $I_4$. Therefore, they take their smallest values on these axes. On these axes we write them as polynomials in $\sqrt{4\kappa-1}$. They are positive at $\kappa=\tfrac35$ and have no real zero for $\kappa>\tfrac35$. Below $\kappa=\tfrac35$ the values on the threefold axes with $I_3=1/(3\sqrt3)$ change sign. The sign change occurs at $\kappa\approx0.507$ for the first bracket and at $\kappa\approx0.583$ for the second. Below these values they are negative. We found the thresholds at $\kappa=1$ by scanning each weight in steps of $0.005$ over the face and threefold axes and $20\,000$ random directions. The script \texttt{t12\_scalar\_family} of Online Resource~1 performs these computations.

\subsection[Standard-Model Extension coefficients]{Standard-Model Extension coefficients} The expansions of $1$, $I_3$ and $I_4$ in spherical harmonics used in \eqref{M-eq:sme} were obtained by exact integration. The identity for the spin-weight-four harmonics quoted in \cref{si:sme} was verified with the explicit spin-weighted harmonics of \cite{Goldberg1967}. It does not depend on their phase convention.

\subsection[Finite-element scalar checks]{Finite-element scalar checks} The coefficients \eqref{M-eq:scalarcoeffs} of the finite-element scalar follow from the quartic term of \eqref{M-eq:ledgerscalar} on the light cone. We denote by $\check q_a=\hat q\cdot e_a$, $a=0,\dots,3$, the components of a unit spatial covector. Its face-frame components are $\hat q_1,\hat q_2,\hat q_3$. The computation uses the identities $\sum_a\check q_a^3=3\,\hat q_1\hat q_2\hat q_3$ and $\sum_a\check q_a^4=\tfrac14\bigl(3-2\sum_b\hat q_b^4\bigr)$. These identities were confirmed against the zeros of $P$ at small $\abs q$ for random directions.

\section{A second naming of the same lattice}\label{si:ledger}

The lattice of the article can be named in a second way. A record is a vertex $x\in\Z^4$. A counter is a coordinate axis. A posting is a forward step $e_a$, and a credit is the backward step $-e_a$. A tick advances all four counters together and is the main diagonal $\one$. A single step is one posting, a double step is two postings, a triple step $\one-e_a$ is a tick together with one credit, and the main diagonal is a tick. The sum over the triangles of area times deficit angle is the Regge action of the article (\cref{M-eq:hingeaction}) under either naming. \Cref{tab:names} records the correspondence. Each line is a name for an object already defined in the article. The second naming is not a second action, and the dispersion relations and the estimates do not use it.\footnote{A form of this naming is used for public exposition on the web page \url{https://recognitionphysics.org/gravity/} (accessed 27 November 2026). The definitions there are not identical to those of \cref{tab:names}; this supplement uses the table.}

\begin{table}[t]
\caption{Names for the objects of the Kuhn lattice. Each entry is a name, not a result of the article.}\label{tab:names}
\centering\small
\begin{tabular}{@{}p{0.42\textwidth}p{0.48\textwidth}@{}}
\toprule
Second name & Object in the article\\
\midrule
record & vertex $x\in\Z^4$\\
counter & coordinate axis\\
posting & forward step $e_a$\\
credit & backward step $-e_a$\\
tick & main diagonal $\one$\\
twenty-four orders of the counters & twenty-four Kuhn simplices of a cell\\
hinge sum & Regge's action\\
\bottomrule
\end{tabular}
\end{table}

\section{Related work}\label{si:related}
Gravitational-wave astronomy tests the propagation of spacetime perturbations over cosmological distances (\cref{M-sec:intro}). Pulsar-timing arrays detect gravitational waves through the arrival times of the pulses of many pulsars. They extend these tests to nanohertz frequencies \cite{Yunes2025,Allahyari2026}. In the gravitational sector of the Standard-Model Extension, deviations from propagation on the light cone are classified by the mass dimension $d$ of the Lorentz-violating operators. At $d=4$ the speed is shifted. For $d\ge5$ the waves are dispersive. Circular birefringence appears from $d=5$, and linear birefringence from $d=6$. The angular dependence of these effects is described by spin-weighted spherical harmonics \cite{Goldberg1967,KosteleckyMewes2016,KosteleckyMewes2018,Mewes2019}. The propagation effects of these operators on the waveform have been calculated \cite{Wang2025,AraujoFilho2026}. Searches for birefringence in the catalogues have placed limits on the corresponding coefficients \cite{KosteleckyMewes2016,Shao2020,Wang2022,Haegel2023}. Amplitude birefringence has been constrained separately \cite{Okounkova2022}.

On Euclidean hypercubic lattices, linearized Regge calculus and the area Regge action reproduce linearized gravity at leading order in the lattice spacing \cite{RocekWilliams1981,Dittrich2024,DittrichKogios2023}. The approach of Regge calculus on a lattice to the continuum limit and the convergence of linearized Regge solutions have been analysed \cite{Feinberg1984,BarrettWilliams1988}. Higher-derivative curvature terms have been formulated directly on simplicial lattices \cite{HamberWilliams1984}. Adding area-metric degrees of freedom to the lengths modifies the graviton dynamics \cite{BorissovaDittrich2023}. On flat backgrounds the linearized Regge action is invariant under the vertex displacements. This invariance does not hold on curved backgrounds \cite{DittrichFreidelSpeziale2007,BahrDittrich2009a}. On the centrally subdivided hypercubic lattice the leading correction of the area Regge action is itself of order $\lambda^2$ \cite[Eq.~(3.22)]{DittrichKogios2023}. This correction is quadratic in the Weyl curvature. It is contracted with a tensor that is invariant only under the hypercubic symmetries. Its effect on the graviton frequencies is not evaluated there. Continuum actions for area metrics built on the area Regge action give a non-local, ghost-free version of Einstein--Weyl gravity for the length metric \cite{BorissovaDittrich2023}.

A preferred time direction also appears in Ho\v{r}ava--Lifshitz gravity. There it is given by a foliation. A foliation is a slicing of spacetime into spaces of equal time. This theory is related to causal dynamical triangulations \cite{Horava2009,BlasPujolasSibiryakov2010,AmbjornGorlichJordanJurkiewiczLoll2010}. In Einstein--aether theory the preferred direction is a unit timelike vector field \cite{JacobsonMattingly2001}. This field changes the propagation and the polarization content of gravitational waves \cite{Streibert2025,Dong2026}. Modified dispersion has also been proposed in other discrete descriptions of spacetime. In loop quantum gravity it has been proposed that the speed of light depends on the polarization \cite{GambiniPullin1999}. In a quantization of gravity on a regular cubic lattice of space, the dispersion of gravitational waves is modified by an amount controlled by the lattice spacing \cite{DaporLiegener2020}. A regular lattice selects a frame. Discreteness without a preferred frame requires a random structure \cite{BombelliHensonSorkin2009}.

